\documentclass[twoside,11pt]{article}
\usepackage[preprint]{jmlr2e}
\usepackage{etoolbox}
\usepackage{newtxtext,newtxmath}
\usepackage{amsmath,amssymb,amsfonts,mathtools,bm,mathrsfs}
\usepackage{booktabs,tabularx,array,multirow,longtable}
\usepackage{microtype}
\usepackage{enumitem}
\usepackage{placeins}
\usepackage{pdflscape}
\usepackage{graphicx}
\usepackage[ruled,vlined,linesnumbered]{algorithm2e}
\usepackage[nameinlink,noabbrev,capitalise]{cleveref}
\usepackage{url}
\RequirePackage{silence}
\usepackage[font=small]{subfig}
\AddToHook{cmd/appendix/before}{%
  \crefalias{chapter}{appendix}%
  \crefalias{section}{appendix}%
  \crefalias{subsection}{appendix}%
  \crefalias{subsubsection}{appendix}%
}

\makeatletter
\newif\if@qedplaced
\renewenvironment{proof}[1][Proof]{%
  \par\noindent{\bfseries #1\ }\global\@qedplacedfalse}{%
  \if@qedplaced\par\vspace{2mm}\else\hfill\BlackBox\\[2mm]\fi}
\newcommand{\qedhere}{\global\@qedplacedtrue\tag*{\BlackBox}}
\makeatother

\crefname{proposition}{Proposition}{Propositions}
\Crefname{proposition}{Proposition}{Propositions}

\crefname{section}{Section}{Sections}
\Crefname{section}{Section}{Sections}

\crefname{appendix}{Appendix}{Appendices}
\Crefname{appendix}{Appendix}{Appendices}
\crefname{subappendix}{Appendix}{Appendices}
\Crefname{subappendix}{Appendix}{Appendices}
\crefname{subsubappendix}{Appendix}{Appendices}
\Crefname{subsubappendix}{Appendix}{Appendices}

\crefname{theorem}{Theorem}{Theorems}
\Crefname{theorem}{Theorem}{Theorems}

\crefname{lemma}{Lemma}{Lemmas}
\Crefname{lemma}{Lemma}{Lemmas}

\crefname{remark}{Remark}{Remarks}
\Crefname{remark}{Remark}{Remarks}

\crefname{example}{Example}{Examples}
\Crefname{example}{Example}{Examples}

\crefname{equation}{Equation}{Equations}
\Crefname{equation}{Equation}{Equations}

\crefname{figure}{Figure}{Figures}
\Crefname{figure}{Figure}{Figures}

\definecolor{linkblue}{RGB}{35,85,140}
\definecolor{citeblue}{RGB}{35,100,125}
\definecolor{urlblue}{RGB}{45,95,145}

\graphicspath{{figures/}}
\hypersetup{colorlinks=true,linkcolor=linkblue,citecolor=citeblue,urlcolor=urlblue}

\newtheorem{assumption}[theorem]{Assumption}

\newcommand{\proselabel}[1]{\par\emph{#1}\ }

\DeclareMathOperator*{\argmin}{arg\,min}

\newcommand{\R}{\mathbb R}

\newcommand{\Fcal}{\mathcal F}

\newcommand{\E}{\mathbb E}
\newcommand{\Var}{\operatorname{Var}}
\newcommand{\Cov}{\operatorname{Cov}}
\newcommand{\KL}{\operatorname{KL}}

\newcommand{\tr}{\operatorname{tr}}
\newcommand{\diag}{\operatorname{diag}}

\newcommand{\Id}{\mathrm I}
\newcommand{\dd}{\mathrm d}
\newcommand{\e}{\mathrm e}

\newcommand{\norm}[1]{\left\lVert #1\right\rVert}
\newcommand{\abs}[1]{\left\lvert #1\right\rvert}
\newcommand{\ConnPGD}{\textsc{Conn-PGD}}

\newcommand{\sPGD}{\textsc{s-PGD}}
\newcommand{\PGD}{\textsc{PGD}}

\newcommand{\bars}{\bar s}
\newcommand{\eps}{\varepsilon}
\newcommand{\thetaopt}{\theta^{\star}}

\jmlrheading{}{2026}{}{}{}{}{Louis Sharrock and {\"Omer} Deniz Akyildiz}
\ShortHeadings{Posterior Connections}{Sharrock and Akyildiz}
\firstpageno{1}

\begin{document}
\title{Posterior Connections: A Geometric Framework for Maximum Marginal Likelihood Estimation}

\author{\name Louis Sharrock \email l.sharrock@ucl.ac.uk\\
\addr Department of Statistical Science\\
University College London
\AND
\name {\"O}mer Deniz Akyildiz \email deniz.akyildiz@imperial.ac.uk\\
\addr Department of Mathematics \\
Imperial College London
}

\editor{}
\maketitle

\begin{abstract}
The free-energy formulation of maximum marginal likelihood estimation in latent variable models casts parameter learning and posterior inference as optimisation of a single free energy functional over a joint space of parameters and measures.
Recent particle-based methods perform a form of gradient descent on this objective, simultaneously updating the model parameters and approximating a latent posterior that changes with those parameters.
This presents a fundamental challenge: changes in model parameters can shift the latent posterior, causing particles to lag behind the evolving target and potentially biasing the resulting parameter updates. 
To resolve this, we introduce a new geometric framework for maximum marginal likelihood estimation based on \emph{posterior connections}, matrix-valued fields which describe how latent states should move as parameters change.
We derive the gradient flow of the free energy under the resulting non-product geometry, and discretise this flow to obtain a new particle-based algorithm: posterior-connection particle gradient descent (\ConnPGD).
We characterise the convergence properties of the population flow and, under suitable assumptions, obtain finite-particle and discretisation bounds.
Numerical experiments demonstrate significantly improved parameter accuracy over existing methods at matched computational cost.
\end{abstract}

\section{Introduction}
\label{sec:introduction}
Latent variable models are widely used in statistics and machine learning to represent structure that cannot be observed directly.
They underpin applications ranging from representation learning for images, speech, and text \citep{bishop2006pattern}, to the measurement of latent psychological traits \citep{bollen2002latent}, and analysis of climate fields \citep{christensen2012latent}.
In each case, introducing latent variables allows complex dependence in the observations to be expressed through a simpler underlying probabilistic structure.

A latent variable model is typically specified through a joint density $p_\theta(x,y)$, where $y$ denotes the observed data, $x\in\mathsf{X}\subseteq \R^{d_x}$ the latent variables, and $\theta\in\Theta\subseteq\R^{d_\theta}$ the model parameters.
Given such a model, one is typically interested in two related tasks.
The first is \emph{inference}, which amounts to estimating the latent variables given the observed data, typically via computation of the conditional distribution $\pi_\theta(x) = p_\theta(x\mid y)$.
The second is \emph{learning}, which involves estimating the parameter $\theta$ from the observed data.
A classical approach to the latter problem is maximum marginal likelihood estimation (MMLE), which seeks to optimise the likelihood obtained after integrating out the latent variables \citep{dempster1977maximum,neal1998view}.
Equivalently: find $\theta^\star\in\argmin_{\theta\in\Theta}f(\theta)$, where $f(\theta)= -\log Z_\theta$ and $Z_\theta=p_\theta(y)=\int_{\R^{d_x}} p_\theta(x,y)\,\dd x$.

The principal difficulty is that the marginal likelihood $Z_\theta$ is typically unavailable in closed form, even when $p_\theta(x,y)$ is straightforward to evaluate and differentiate.
The same is true for the marginal gradient: under standard regularity conditions, 
$
\smash{
    \nabla_\theta f(\theta)
    =
    -\nabla_{\theta}\log Z_{\theta}
    = -
    \int_{\R^{d_x}} s_\theta(x)\,\pi_\theta(x)\,\dd x,
}
$
where $s_\theta(x)=\nabla_\theta\log p_\theta(x,y)$ is sometimes referred to as the complete-data parameter score.
Thus, evaluating the gradient requires computing an expectation with respect to the posterior $\pi_\theta$.
This posterior is parameter-dependent, and therefore changes throughout the optimisation procedure.
In this sense, learning and inference are intrinsically coupled: parameter optimisation requires posterior inference, while the target of that inference evolves with the parameter.

The expectation--maximisation (EM) algorithm provides the classical approach to managing this coupling \citep{dempster1977maximum}.
Given a current parameter value, EM alternates between computing expectations with respect to the corresponding posterior and updating the parameters using the resulting expected complete-data log likelihood.
The algorithm admits numerous extensions when either of these steps is unavailable in closed form, including Monte Carlo EM \citep{wei1990monte,fort2003convergence}, stochastic-approximation EM \citep{delyon1999convergence,kuhn2004coupling}, 
and online variants \citep{cappe2009online}.
Langevin-based stochastic optimisation provides another route to approximating marginal-likelihood gradients \citep{debortoli2021efficient}.

A complementary perspective, originating from the variational interpretation of EM \citep{neal1998view}, is to treat latent variable inference and parameter learning as components of a single optimisation problem.
For any probability density $q$ on the latent space, suppose we define the free energy as
\begin{equation*}
    \Fcal(\theta,q)
    =
    \int_{\R^{d_x}} q(x)\log\frac{q(x)}{p_\theta(x,y)}\,\dd x.
\end{equation*}
It is straightforward to verify \citep[e.g.,][]{neal1998view,kuntz2023particle} that $\inf_q \Fcal(\theta,q)=f(\theta)$, with unique minimiser given by $q=\pi_\theta$.
Thus, MMLE can be expressed as the joint optimisation problem
\begin{equation}
\smash{
    \inf_{\theta\in\Theta,\;q\in\mathcal{P}(\R^{d_x})}
    \Fcal(\theta,q).
}
    \label{eq:intro-joint-optimisation}
\end{equation}
Under this formulation, the classical EM algorithm can be interpreted as a coordinate-descent procedure on $\Fcal$ \citep{neal1998view}.
More recently, this viewpoint has motivated algorithms which update the parameter and latent distribution simultaneously, including particle gradient descent and related gradient-flow methods \citep{kuntz2023particle}, interacting particle Langevin algorithms \citep{akyildiz2025interacting}, Stein variational gradient methods \citep{sharrock2024tuning}, and proximal extensions \citep{corderoencinar2025proximal}.

\begin{figure}[t!]
\vspace{-5mm}
  \centering
  \captionsetup[subfloat]{
  justification=centering,
  singlelinecheck=false,
  aboveskip=-5mm, belowskip=-1pt
  }
  \subfloat[Product geometry\label{fig:posterior-connection-product}]{%
    \includegraphics[width=0.45\linewidth,
  trim={0 2 0 0},
  clip]{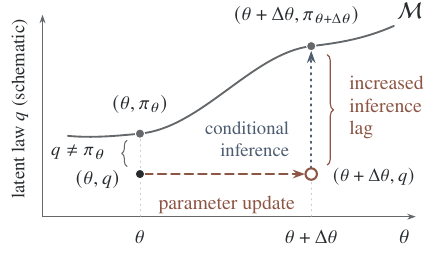}%
}
  \hfill
  \subfloat[Posterior-connection geometry\label{fig:posterior-connection-coupled}]{%
    \includegraphics[width=0.45\linewidth,
  trim={0 2 0 0},
  clip]{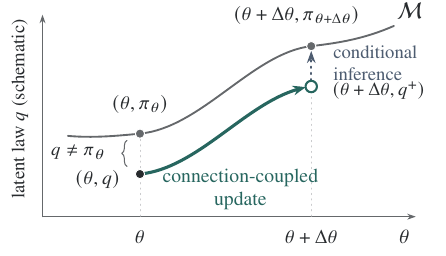}%
  }
  \caption{Two choices of geometry on the joint space $\Theta\times \mathcal{P}(\mathsf{X})$.
  Both panels show the posterior manifold $\mathcal M=\{(\theta,\pi_\theta):\theta\in\Theta\}$, and start from the same state $(\theta,q)$ with $q\ne\pi_\theta$.
  (a) In product geometry, a parameter update leaves $q$ unchanged (dashed arrow) while the posterior moves.
  (b) In the posterior-connection geometry, $q$ is transported with the changing posterior (solid arrow), yielding $q^+$. 
  The transport carries existing disequilibrium; inference at the new parameter is needed in both cases to move towards $\pi_{\theta+\Delta\theta}$ (dotted arrows).
  }
  \vspace{-3mm}
  \label{fig:posterior-connection-geometry}
\end{figure}

In general, defining an optimisation algorithm to solve \eqref{eq:intro-joint-optimisation} requires choosing a geometry on the joint space $\Theta\times\mathcal{P}(\R^{d_x})$.
This determines how changes in the parameter and the latent distribution are measured and, consequently, the direction of steepest descent of the free energy.
The standard approach combines Euclidean geometry on the parameter space with Wasserstein geometry on the latent distribution, resulting in the population gradient flow \citep[e.g.,][]{kuntz2023particle}
\begin{equation*}
    \dot\theta_t
    =
     \int s_{\theta_t}(x)q_t(x)\mathrm{d}x,
    \qquad
    \partial_t q_t
    =
    \nabla_x\cdot\big(
        q_t
        \nabla_x\log\frac{q_t}{\pi_{\theta_t}}
    \big).
\end{equation*}
Whilst this product geometry is a natural choice, it is not necessarily an optimal one.
In particular, the product geometry treats parameter motion and latent transport as orthogonal, even though the posterior can change with the parameter.
To illustrate this point, suppose that the current latent distribution coincides with the posterior associated with the current parameter: $q_t=\pi_{\theta_t}$.
The right-hand side of the measure-valued gradient flow then vanishes, so $q_{t+\delta t}$ initially remains fixed. 
On the other hand, if $\dot\theta_t$ is non-zero, the subsequent parameter update changes the target from $\pi_{\theta_t}$ to $\pi_{\theta_{t+\delta t}}$.
Thus, parameter motion can move the current latent distribution further from posterior equilibrium.
Subsequent parameter updates are then computed using a particle distribution which is itself trying to catch up with a continuously changing target.
We refer to this discrepancy, illustrated schematically in \hyperref[fig:posterior-connection-product]{\Cref*{fig:posterior-connection-geometry}(a)}, as \emph{inference lag}.

The central idea of this paper is to incorporate this {posterior motion} directly into the geometry of the joint optimisation problem.
Rather than treating parameter and latent motion as independent, we introduce a \emph{posterior connection} which describes how the latent distribution should move in response to an infinitesimal change in the parameter.
This leads to a non-product geometry in which latent motion is measured relative to the motion of the posterior itself; see \hyperref[fig:posterior-connection-coupled]{\Cref*{fig:posterior-connection-geometry}(b)}.
The resulting gradient flow both transports the latent approximation with the changing target, and modifies the parameter update through a connection-corrected score.

\subsection{Contributions}
Our main contributions can be summarised as follows.
\begin{itemize}[leftmargin=*]
\item We develop a non-product geometry for joint free-energy minimisation based on \emph{connections}, matrix-valued fields which assign a latent velocity field to each parameter velocity. 
We derive the gradient flow of the free energy under this geometry, and establish its dissipation identity.
\item We introduce \emph{posterior connections}, connections whose induced transport follows the posterior family $\{\pi_{\theta}\}_{\theta\in\Theta}$ exactly.
We show further that this condition is equivalent to the connection-corrected score agreeing pointwise with the marginal score.
\item We characterise a canonical minimum-energy connection through a weighted Poisson equation, and obtain closed-form expressions for the posterior connection in the Gaussian case.
We also show that a posterior connection can remove parameter--latent coupling that persists under separate preconditioning.
\item We translate this geometric construction into a practical particle-based algorithm: \emph{posterior-connection particle gradient descent} (\ConnPGD). 
This algorithm combines posterior transport with a connection-corrected parameter update, using either analytic connections or connections estimated from the current particle system. 
\item We establish quantitative convergence guarantees for this algorithm.
For exact connections, parameter learning follows the gradient flow of the marginal likelihood independently of posterior relaxation and the particle locations.
For approximate connections, we bound score bias and posterior-tracking error by the connection approximation error and establish exponential population convergence with an explicit rate degradation.
For parameter-dependent translations, we prove contraction and uniform-in-time finite-particle bounds, together with discrete-time bounds separating optimisation, particle, and discretisation errors.
\item We investigate when posterior connections provide practical computational gains.
Numerical experiments across a range of latent variable models %
demonstrate improvements over existing stochastic particle methods under matched computational budgets. 
\end{itemize}

\section{Related Work}
\label{sec:related}

Our approach builds on several existing papers which develop particle-based methods for inference and learning in latent variable models.
This line of work was initiated by \citet{kuntz2023particle}, who introduced particle gradient descent (PGD) as a space-time discretisation of the free-energy gradient flow.
Non-asymptotic guarantees for PGD were subsequently obtained by \citet{caprio2025error}.
Related approaches inject additional noise in the parameter update \citep{akyildiz2025interacting}, use momentum \citep{lim2024momentum}, Stein variational updates \citep{sharrock2024tuning}, proximal steps \citep{corderoencinar2025proximal}, or time-scale separation that ensures the latent sampler is close to the current posterior \citep{akyildiz2026multiscale}.
Other approaches couple parameter learning with sequential Monte Carlo (SMC), through recursively weighted Langevin dynamics \citep{cuin2025jala} or mirror descent \citep{crucinio2025mirror}.
Rather than accelerating the optimiser, separating time scales, or reweighting particles, we model the motion of the posterior itself and build it into the geometry of the optimisation problem.

This description of posterior motion uses the same continuity equation as pathwise differentiation, where a velocity field represents changes in a parameterised distribution \citep[e.g.,][]{figurnov2018implicit,jankowiak2018pathwise}.
Related constructions transport particles along prescribed distributional paths, using weighted Poisson equations \citep{reich2011dynamical,maurais2024sampling} or, closer to our fitted connections, Stein transport, which fits velocity fields along a tempering path \citep{nusken2024stein}.
Perhaps closest in spirit are escorted free-energy methods from nonequilibrium statistical mechanics, which use transport fields to reduce lag along a prescribed parameter path \citep{vaikuntanathan2008escorted}, and counterdiabatic methods, which seek exact tracking of the instantaneous equilibrium distribution \citep{patra2017shortcuts,cranganore2026counterdiabatic}.
As with posterior connections, in these methods a parameter-dependent field moves states to follow a changing target.
In our setting, however, the path is not prescribed: the connection enters the joint free-energy metric, so the same gradient flow determines both the parameter path and the latent transport.

\section{Posterior Connections}
\label{sec:geometry}

We now formalise the geometric framework outlined in \Cref{sec:introduction}.
We first review the product geometry underlying existing particle methods.
We then introduce \emph{connections}, matrix-valued fields which couple parameter motion and latent transport, and derive the gradient flow of the free energy under the resulting metric.
Finally, we identify \emph{posterior connections}, which transport the latent distribution with the posterior as the parameter changes.

\subsection{Notation}
\label{sec:setup}

Let $\Theta\subseteq\R^{d_\theta}$ denote the open parameter space, $\mathsf X=\R^{d_x}$ the latent space, and fix the observations $y$.
We write $\mathcal P_2(\mathsf X)$ for the space of Borel probability measures on $\mathsf X$ with finite second moment and, in a slight abuse of notation, identify an absolutely continuous measure with its density.
Expectations with respect to $q$ are denoted by $\E_q$.
For the unnormalised latent density, marginal likelihood, posterior, and marginal objective, we write
\begin{equation*}
    \rho_\theta(x)
    =
    p_\theta(x,y),
    \qquad
    Z_\theta
    =
    \int_{\mathsf X}\rho_\theta(x)\,\dd x,
    \qquad
    \pi_\theta(x)
    =
    \frac{\rho_\theta(x)}{Z_\theta},
    \qquad
    f(\theta)
    =
    -\log Z_\theta.
\end{equation*}
We also write $U(\theta,x)=-\log\rho_\theta(x)$ for the potential of the latent density.
For parameter and latent scores, we write 
$
    s_\theta(x)
    =
    \nabla_\theta\log\rho_\theta(x)
$
and
$
    r_\theta(x)
    =
    \nabla_x\log\rho_\theta(x)
    =
    \nabla_x\log\pi_\theta(x).
$
The marginal score is
$
    \bars_\theta
    :=
    \E_{\pi_\theta}[s_\theta]
    =
    \nabla_\theta\log Z_\theta
    =
    -\nabla f(\theta).
$
We later also write $f^\star=\inf_{\theta\in\Theta}f(\theta)$.

To describe the geometry of parameter and latent motion, we fix symmetric positive-definite matrices $M\in\R^{d_\theta\times d_\theta}$ and $A\in\R^{d_x\times d_x}$.
For $a\in\R^{d_\theta}$ and a vector field $w:\mathsf X\to\R^{d_x}$, we write $\norm{a}_M^2=a^\top Ma$ and $\norm{w}_{q,A^{-1}}^2=\E_q[w^\top A^{-1}w]$.
We then write $L^2(q;A^{-1})$ for the corresponding space of vector fields with finite $\norm{\cdot}_{q,A^{-1}}$ norm, and $\|\cdot\|_{\rm op}$ for the Euclidean operator norm.

Finally, the discrepancy between $q$ and $\pi_\theta$ will be measured through the relative score
$
    \xi_{\theta,q}(x)
    =
    \nabla_x\log\frac{q(x)}{\pi_\theta(x)},
$  
and the weighted relative Fisher information
$
    I_A(q\|\pi_\theta)
    =
    \E_q[
        \xi_{\theta,q}^\top A\xi_{\theta,q}
    ].
$

\subsection{Standing Assumptions}
Throughout, we impose the following standing regularity conditions, which ensure that the differentiations and integrations by parts used below are well defined.

\begin{assumption}
\label[assumption]{ass:regularity}
The map $(\theta,x)\mapsto\rho_\theta(x)$ is strictly positive and $C^3$ on $\Theta\times\mathsf X$, with $0<Z_\theta<\infty$ and $\pi_\theta\in\mathcal P_2(\mathsf X)$ for every $\theta\in\Theta$.
Differentiation and integration may be interchanged in the identities below.
The scores and their required derivatives have finite moments wherever they appear.
Whenever the free energy or relative Fisher information is differentiated, the corresponding density $q$ is sufficiently smooth and strictly positive, and the relevant quantities are finite.
Solutions of the continuity equation are smooth and decay sufficiently rapidly to justify integrations by parts.
\end{assumption}

\subsection{Product Geometry and Inference Lag}
\label{sec:product-geometry}

We are interested in minimising $(\theta,q)\mapsto \Fcal(\theta,q)$ over $\Theta\times\mathcal P_2(\mathsf X)$.
To define a gradient flow on this space, we must first specify how infinitesimal changes in each component are measured.
For the parameter $\theta\in\Theta$, an infinitesimal change can be described by a velocity $a\in\R^{d_\theta}$, whose size is measured by the norm $\norm{a}_M$ induced by the symmetric positive-definite matrix $M$.
Meanwhile, for the distribution $q\in\mathcal{P}_2(\mathsf X)$, we can use the weighted Wasserstein geometry associated with $A$.

For this, we will require some additional notation.
Let
$
\mathsf{T}_{q,A} = \operatorname{cl}_{L^2(q;A^{-1})} \{ A\nabla\varphi : \varphi\in C_c^\infty(\mathsf{X}) \}
$
denote the weighted Wasserstein tangent space at $q\in\mathcal{P}_2(\mathsf{X})$, where $C_c^\infty(\mathsf X)$ denotes the space of smooth compactly supported functions on $\mathsf X$, and the closure is taken with respect to the weighted norm $\norm{\cdot}_{q,A^{-1}}$ defined above.
For $A=I$, this is the standard Wasserstein tangent-space construction, while positive-definite $A$ gives the corresponding weighted geometry \citep[e.g.,][]{otto2001geometry,ambrosio2008gradient}.
At $q\in\mathcal P_2(\mathsf X)$, a Wasserstein tangent $\sigma$ can be represented by a velocity field $u\in L^2(q;A^{-1})$ satisfying the continuity equation
\begin{equation}
    \sigma
    +
    \nabla_x\cdot(qu)
    =
    0.
    \label{eq:density-tangent}
\end{equation}
This representation is not unique; in the weighted Wasserstein geometry we select the unique minimum-norm representative $u\in\mathsf T_{q,A}$.

Returning to the joint space, the infinitesimal motion of $(\theta,q)$ can now be represented by a pair $(a,\sigma)$, where $a\in\R^{d_\theta}$ is a parameter direction and $\sigma$ is a distributional tangent with minimum-norm velocity representation $u\in\mathsf T_{q,A}$.
The standard product geometry treats these two components independently.
In particular, suppose we have two joint tangents $(a,\sigma)$ and $(b,\tau)$ at $(\theta,q)$, with corresponding minimum-norm Wasserstein velocity representations $u,v\in\mathsf T_{q,A}$ as in \eqref{eq:density-tangent}.
The product metric is then defined by
\begin{equation}
    g^{\mathrm{prod}}_{(\theta,q)}
    \bigl(
        (a,\sigma),(b,\tau)
    \bigr)
    =
    a^\top Mb
    +
    \E_q\!\left[
        u^\top A^{-1}v
    \right].
    \label{eq:product-metric}
\end{equation}
Thus, the squared norm of a joint tangent is simply the sum of the costs associated with parameter motion and latent transport.
The corresponding gradient flow of $(\theta,q)\mapsto\Fcal(\theta,q)$ is given by \citep[e.g.,][]{kuntz2023particle}
\begin{equation}
    \dot\theta_t
    =
    M^{-1}\E_{q_t}[s_{\theta_t}],
    \qquad
    \partial_t q_t
    =
    \nabla_x\cdot\left(
        q_tA\xi_{\theta_t,q_t}
    \right).
    \label{eq:product-flow}
\end{equation}
The first equation updates the parameter using expectations under the current latent distribution, while the second is the weighted Wasserstein gradient flow which drives $q_t$ towards the posterior $\pi_{\theta_t}$ associated with the current parameter.

As noted in \Cref{sec:introduction}, the joint dynamics of the product flow suffer from an inherent difficulty.
Suppose that, at a given time, the latent distribution is exactly at posterior equilibrium: $q_t=\pi_{\theta_t}$.
Then $\xi_{\theta_t,q_t}=0$, and the right-hand side of the measure-valued flow in \eqref{eq:product-flow} vanishes.
On the other hand, if 
\begin{equation*}
\left.\frac{\mathrm{d}}{\mathrm{d}s} (q_s-\pi_{\theta_s})\right|_{s=t} = - D_\theta\pi_{\theta_t}[\dot\theta_t]
\end{equation*}
is non-zero, then the posterior target $\pi_{\theta_t}$ changes to first order.
The latent distribution then ceases to coincide with the posterior, despite having just been exactly at equilibrium.
We refer to the discrepancy created in this way
as \emph{inference lag}.
This phenomenon also affects parameter optimisation: the parameter direction corresponding to the exact marginal score is $M^{-1}\bars_{\theta_t}:= M^{-1}\E_{\pi_{\theta_t}}[s_{\theta_t}]$, while the product flow uses $M^{-1}\E_{q_t}[s_{\theta_t}]$.
These two directions coincide at posterior equilibrium, but will generally differ away from it.

\subsection{The Connection Metric and Its Gradient Flow}
\label{sec:connection-metric}
The product geometry treats parameter motion and latent transport independently, even though a change in the parameter generally induces a corresponding motion of the posterior.
We now account for this dependence by identifying the part of the latent motion induced by a change in the parameter, and measuring only the remaining motion relative to this transport.

\subsubsection{The Connection Metric}
Let $B_\theta(x)\in\R^{d_x\times d_\theta}$ be a matrix-valued field which associates a parameter velocity $a\in\R^{d_\theta}$ with a latent velocity field $x\mapsto B_\theta(x)a$.
We will refer to this field as a \emph{connection}.
Consider a joint tangent at $(\theta,q)$ consisting of the pair $(a,\sigma)$, where $a\in\mathbb{R}^{d_\theta}$ is a parameter velocity and $\sigma$ is a Wasserstein tangent at $q$.
In the product geometry, $\sigma$ would be represented directly by its minimum-norm Wasserstein velocity.
In the \emph{connection geometry}, we first attribute the velocity $B_\theta a$ to the parameter motion, before measuring the remaining motion of the latent distribution relative to this transport.

\begin{definition}[Connection metric]
\label[definition]{def:metric}
Consider two joint tangent directions $(a,\sigma)$ and $(b,\tau)$ at $(\theta,q)$.
Let $w,z\in\mathsf T_{q,A}$ denote the minimum-norm residual velocities defined by
\begin{equation}
    \sigma
    +
    \nabla_x\cdot\left(
        q(B_\theta a+w)
    \right)
    =
    0,
    \qquad
    \tau
    +
    \nabla_x\cdot\left(
        q(B_\theta b+z)
    \right)
    =
    0.
    \label{eq:min-norm-resid}
\end{equation}
We then define the connection metric by
\begin{equation}
    g^B_{(\theta,q)}
    \bigl(
        (a,\sigma),(b,\tau)
    \bigr)
    =
    a^\top Mb
    +
    \E_q[
        w^\top A^{-1}z
    ].
    \label{eq:connection-metric}
\end{equation}
\end{definition}

\begin{figure}[b!]
  \centering
  \includegraphics[width=\linewidth]{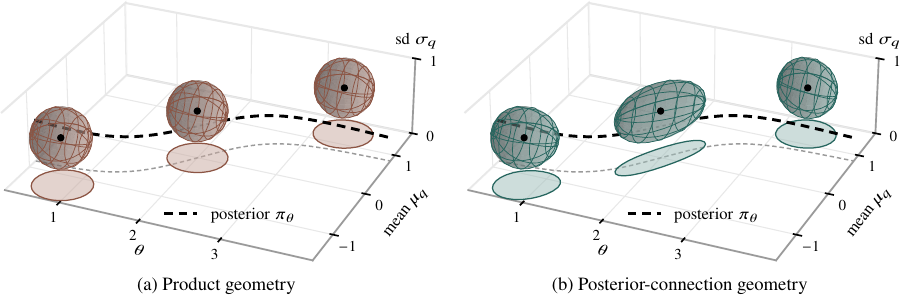}
  \caption{Metric balls of equal radius on the joint space of parameters and one-dimensional Gaussian laws.
    The curve in each panel shows the posterior family $\mathcal M=\{(\theta,\pi_\theta):\theta\in\Theta\}$.
    (a) In product geometry, parameter and latent motion are measured independently, giving round balls in the plotted coordinates.
    (b) The connection measures latent motion relative to the transport induced by a parameter change, so the balls tilt in the direction of posterior motion.}
  \label{fig:coupled-geometry}
\end{figure}

The connection metric retains a product form, but measures latent motion relative to the transport prescribed by $B_\theta$.
Indeed, let $u=B_\theta a+w$ and $v=B_\theta b+z$ denote the total latent velocities corresponding to $a$ and $b$. 
By \eqref{eq:min-norm-resid}, these velocities satisfy $\sigma + \nabla_{x}\cdot(q u)=0$ and $\tau + \nabla_{x}\cdot(q v)=0$, respectively.
Meanwhile, substituting into \eqref{eq:connection-metric}, the connection metric can be written as
\begin{equation}
    g^B_{(\theta,q)}
    \bigl(
        (a,u),(b,v)
    \bigr)
    =
    a^\top Mb
    +
    \E_q\!\left[
        (u-B_\theta a)^\top
        A^{-1}
        (v-B_\theta b)
    \right].
    \label{eq:connection-metric-velocity}
\end{equation}
Thus, the connection metric has the usual product structure, but measures latent motion only after subtracting the transports $B_\theta a$ and $B_\theta b$ associated with the parameter velocities.
When the connection vanishes ($B_\theta=0$), the connection metric \eqref{eq:connection-metric-velocity} naturally reverts to the usual product metric \eqref{eq:product-metric}.
The difference between these two geometries is visualised in \Cref{fig:coupled-geometry}.

\subsubsection{The Connected Gradient Flow}
We now turn from the connection geometry itself to the dynamics it induces.
The following result establishes the gradient flow of the free energy under the connection metric, and characterises its dissipation.
\begin{theorem}
\label[theorem]{thm:connected-flow}
Under \Cref{ass:regularity}, let $B_\theta$ be a sufficiently smooth connection for which the metric, expectations, and integrations by parts below are well defined.
Then the negative gradient flow of $\Fcal$ under the connection metric \eqref{eq:connection-metric} satisfies
\begin{align}
    \dot\theta_t
    =
    M^{-1}
    \E_{q_t}\!\left[
        s_{\theta_t}
        -
        B_{\theta_t}^\top\xi_{\theta_t,q_t}
    \right], \qquad
    \partial_t q_t
    =
    -
    \nabla_x\cdot\left(
        q_tB_{\theta_t}\dot\theta_t
    \right)
    +
    \nabla_x\cdot\left(
        q_tA\xi_{\theta_t,q_t}
    \right).
    \label{eq:connected-theta-q}
\end{align}
Moreover, every sufficiently regular solution of this gradient flow satisfies the dissipation identity
\begin{equation}
    \frac{\dd}{\dd t}
    \Fcal(\theta_t,q_t)
    =
    -
    \norm{\dot\theta_t}_M^2
    -
    I_A(q_t\|\pi_{\theta_t}).
    \label{eq:dissipation}
\end{equation}
\end{theorem}

\begin{figure}[b!]
    \centering
    \includegraphics[width=\linewidth]{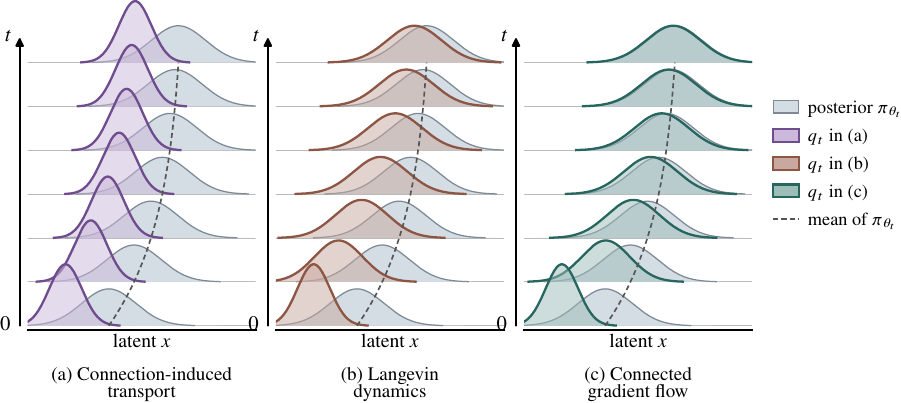}
    \caption{Latent dynamics of the connected gradient flow of \Cref{thm:connected-flow} for a Gaussian posterior family $\{(\theta,\pi_\theta):\theta\in\Theta\}$, using an exact \emph{posterior connection}; see \Cref{sec:exact}.
    Each row shows the posterior $\pi_{\theta_t}$ (shaded; dashed: its mean) and the latent distribution $q_t$ (coloured, outlined) at one time, as $\theta_t$ follows the marginal gradient flow.
    (a) The connection-induced transport ($B_{\theta_t}\dot\theta_t$) carries $q_t$ along with the posterior, but on its own does not reduce the initial lag.
    (b) Under the usual Langevin dynamics ($-A\xi_{\theta_t,q_t}$) alone, $q_t$ lags behind the moving posterior.
    (c) Under the connected gradient flow, which combines both terms, $q_t$ settles onto the moving posterior, with the KL divergence dissipating as it would for a fixed target; see \Cref{thm:decoupling}.}
    \label{fig:connected-flow-parts}
\end{figure}

This result makes the coupling induced by the connection explicit.
In the parameter dynamics, the connection modifies the parameter direction.
In the latent dynamics, it adds a transport term, which moves $q_t$ in response to parameter motion, alongside the usual Langevin term, which drives $q_t$ towards the current posterior.
These two components of the latent dynamics are illustrated in \Cref{fig:connected-flow-parts}.

The distribution-valued dynamics above are easily identified as the Fokker--Planck equation associated with a McKean--Vlasov SDE.
We can thus rewrite \eqref{eq:connected-theta-q} in the form 
\begin{align}
    \dot\theta_t
    =
    M^{-1}
    \E_{q_t}\big[
        s_{\theta_t}
        -
        B_{\theta_t}^\top\xi_{\theta_t,q_t}
    \big],
    \qquad
    \dd X_t
    =
    \big[
        B_{\theta_t}(X_t)\dot\theta_t
        +
        A r_{\theta_t}(X_t)
    \big]
    \dd t
    +
    \sqrt{2A}\,\dd W_t,
    \label{eq:theta-ode-x-sde}
\end{align}
where $(W_t)_{t\geq 0}$ is a standard $d_x$-dimensional Brownian motion.
At first glance, the parameter update in \eqref{eq:theta-ode-x-sde}  appears to depend on the relative score $\xi_{\theta,q}$ and hence on $\nabla_x\log q$, which is unavailable when $q$ is represented only through particles.
Fortunately, this dependence can be removed using integration by parts.
In particular, it is simple to show that 
$
\smash{
    \E_q[
        B_\theta^\top\xi_{\theta,q}
    ]
    =
    -
    \E_q[
        \nabla_x\cdot B_\theta
        +
        B_\theta^\top r_\theta
    ]
}
$.
The parameter update can thus be written in the simplified form
\begin{equation}
\label{eq:simplified-param-ode}
    \dot\theta_t
    =
    M^{-1}
    \E_{q_t}\!\left[
        h_B(\theta_t,X)
    \right],  
    \qquad h_B(\theta,x)
    :=
    s_\theta(x)
    +
    B_\theta(x)^\top r_\theta(x)
    +
    \nabla_x\cdot B_\theta(x).
\end{equation}
We will refer to $h_{B}$, which modifies the usual complete-data score by accounting for the latent transport induced by the connection, as the \emph{connection-corrected score}.
Unlike \eqref{eq:theta-ode-x-sde}, the dynamics in \eqref{eq:simplified-param-ode} require only derivatives of the joint density and the connection field.
They can thus be approximated directly using particles.
Interestingly, the correction to the score in \eqref{eq:simplified-param-ode} has mean zero under $\pi_\theta$ for every admissible connection, and can thus be viewed as a Stein control variate \citep{dellaportas2012control,oates2017control,south2023regularized}.

\subsection{Posterior Connections, Exact Scores, and Posterior Tracking}
\label{sec:exact}

The connection metric and the gradient flow above are well defined for any sufficiently regular field $B_\theta$.
We now identify the additional condition under which the connection exactly represents the motion of the posterior family $\pi_{\theta}$.
In this case, we will refer to it as a \emph{posterior connection}.

\begin{definition}[Posterior connection]
\label[definition]{def:posterior-connection}
Let $B_{\theta,j}$ denote the $j$th column of $B_\theta$.
We say that $B_\theta$ is a \emph{posterior connection} if
\begin{equation}
    \partial_{\theta_j}\pi_\theta
    +
    \nabla_x\cdot\left(
        \pi_\theta B_{\theta,j}
    \right)
    =
    0,
    \qquad
    j=1,\ldots,d_\theta.
    \label{eq:posterior-connection}
\end{equation}
\end{definition}

This is recognisable as the continuity equation for the posterior family $\pi_{\theta}$, as the parameter varies.
If the parameter moves in the $j$th coordinate direction, then $B_{\theta,j}$ yields a velocity field which transports $\pi_\theta$ with the corresponding infinitesimal change in the posterior.
In addition to describing posterior transport, posterior connectivity has an important consequence for the parameter update: it means the connection-corrected score is equal to the marginal score pointwise.

\begin{proposition}
\label[proposition]{prop:pointwise}
Let $B_\theta$ be sufficiently smooth.
Then $B_\theta$ is a posterior connection if and only if
$
    h_B(\theta,x)
    =
    \bars_\theta
$
for every $x\in\mathsf X$.
\end{proposition}

Thus, posterior connectivity has consequences for both components of the connected gradient flow: the posterior is transported consistently with the parameter motion, while the corrected score becomes independent of the latent state.
This is the subject of the following result.

\begin{theorem}
\label[theorem]{thm:decoupling}
Let $B_\theta$ be a sufficiently smooth posterior connection.
Then, for every probability distribution $q$ for which the following expectation exists,
$
\smash{
    \E_q[
        h_B(\theta,X)
    ]
    =
    \bars_\theta.
}
$
Moreover, every sufficiently regular solution of the connected gradient flow satisfies
\begin{equation}
    \dot\theta_t
    =
    M^{-1}\bars_{\theta_t}
    =
    -
    M^{-1}\nabla f(\theta_t),
    \qquad
    \frac{\dd}{\dd t}
    \KL(q_t\|\pi_{\theta_t})
    =
    -
    I_A(q_t\|\pi_{\theta_t}).
    \label{eq:exact-kl-and-marginal-flow}
\end{equation}
Consequently, the posterior family is invariant under the connected flow: if the latent distribution is initially at posterior equilibrium, $q_0=\pi_{\theta_0}$, then
$
q_t=\pi_{\theta_t}
$
for every $t$.%
\end{theorem}

The first equation in \eqref{eq:exact-kl-and-marginal-flow} shows that, given a posterior connection, the parameter evolution is \emph{autonomous}.
That is, it follows the exact marginal gradient independently of the current latent distribution.
The second shows that the discrepancy between $q_t$ and $\pi_{\theta_t}$ dissipates at the same rate as the corresponding fixed-target Wasserstein gradient flow.
The latent dynamics nonetheless remain tied to the evolution of the parameter, since their instantaneous target $\pi_{\theta_t}$ changes along the path of the parameter.

\subsection{A Canonical Minimum-Energy Connection}
\label{sec:canonical-connection}
The posterior connectivity condition above does not uniquely determine a connection.
Indeed, if $C_{\theta,j}$ satisfies $\nabla_x\cdot\left(\pi_\theta C_{\theta,j}\right)=0$, then $B_{\theta,j}+C_{\theta,j}$ satisfies the same posterior connection equation as $B_{\theta,j}$.
To select a canonical representative, we can minimise the transport energy
$
    \E_{\pi_\theta}\!\left[
        v^\top A^{-1}v
    \right]
$
over all velocity fields $v$ satisfying the posterior connection equation.
The resulting constrained quadratic problem has a gradient-form solution $v=A\nabla_x\psi$, where the potential $\psi$ acts as a Lagrange multiplier for the posterior connectivity constraint.
Substituting this back into the constraint yields a weighted Poisson equation, which can be used to characterise the canonical connection.

\begin{theorem}
\label[theorem]{thm:existence}
Fix $\theta\in\Theta$ and $j\in\{1,\ldots,d_\theta\}$, and suppose $s_{\theta,j}\in L^2(\pi_\theta)$.
Assume further that $\pi_\theta$ satisfies the weighted Poincar\'e inequality
$\smash{
    \Var_{\pi_\theta}(\varphi)
    \leq
    \lambda_P^{-1}
    \E_{\pi_\theta}\!\left[
        \nabla_x\varphi^\top
        A
        \nabla_x\varphi
    \right]
}
$
for some $\lambda_P>0$ and all admissible $\varphi$.
Then there exists a unique mean-zero weak solution $\psi_{\theta,j}$ of
\begin{equation}
    -
    \nabla_x\cdot\left(
        \pi_\theta A\nabla_x\psi_{\theta,j}
    \right)
    =
    \pi_\theta
    \left(
        s_{\theta,j}
        -
        \bars_{\theta,j}
    \right).
    \label{eq:poisson-connection}
\end{equation}
The field
$
B^\star_{\theta,j}=A\nabla_x\psi_{\theta,j}
$
satisfies the posterior connection equation in the weak sense, and uniquely minimises
$
\E_{\pi_\theta}[v^\top A^{-1}v]
$
over all finite-energy weak posterior connections.
\end{theorem}

Under additional regularity, this field satisfies the posterior connection equation \eqref{eq:posterior-connection} pointwise; see \Cref{app:canonical-connection} for further details.
In principle, solving the Poisson equation in \eqref{eq:poisson-connection} independently for $j=1,\ldots,d_\theta$ defines the canonical connection
$
B^\star_\theta
=
[B^\star_{\theta,1},\ldots,B^\star_{\theta,d_\theta}].
$
In practice, this Poisson equation generally cannot be solved exactly, and we thus require approximations more amenable to implementation. 
We tackle this in the following section.

\section{Posterior-Connection Particle Gradient Descent}
\label{sec:method}

We now discretise the posterior-connection gradient flow to obtain a practical particle-based algorithm.
The resulting \emph{posterior-connection particle gradient descent} (\ConnPGD) combines a corrected parameter update, connection-based particle transport, and an inference step targeting the updated posterior.
For $B_\theta\equiv0$, \ConnPGD{} reduces to a sequential particle discretisation of the product-geometry flow.

\subsection{Core Particle Iteration}
\label{sec:particle-iteration}

Let $X_k^{1:N}=(X_k^1,\ldots,X_k^N)$ denote the particle approximation of the latent distribution at iteration $k$, and $B_k$ the connection field used at the current parameter $\theta_k$.
This field may be available analytically or estimated from the particles; see \Cref{sec:connection-constructions} for further details.
We construct the particle algorithm via a sequential discretisation of the parameter and latent dynamics in \eqref{eq:theta-ode-x-sde}.

We begin by discretising the parameter dynamics in \eqref{eq:theta-ode-x-sde} using the empirical connection-corrected score.
Specifically, we update
\begin{equation}
    \theta_{k+1}
    =
    \theta_k+\Delta\theta_k,
    \qquad
    \Delta\theta_k
    =
    \eta_kM^{-1}\widehat s_k,
    \qquad
    \widehat s_k
    =
    \tfrac{1}{N}
    \textstyle\sum_{i=1}^N
    h_{B_k}(\theta_k,X_k^i),
    \label{eq:algorithm-theta}
\end{equation}
where $\eta_k>0$ is the parameter step size.
We next consider the particle dynamics in \eqref{eq:theta-ode-x-sde}, which separate naturally into connection-induced transport and Langevin dynamics.
First, an explicit Euler discretisation of the connection term gives
\begin{equation}
    X_{k+1/2}^i
    =
    X_k^i
    +
    B_k(X_k^i)\Delta\theta_k,
    \qquad
    i=1,\ldots,N.
    \label{eq:algorithm-euler-predictor}
\end{equation}
More generally, higher-order integration can be used to approximate the connection-induced transport, or this step can be replaced by an exact finite transport map when this is available.
Second, an Euler--Maruyama discretisation with step size $\delta_k>0$ gives an unadjusted Langevin (ULA) update
\postdisplaypenalty=10000 %
\begin{equation}
    X_{k+1}^i
    =
    X_{k+1/2}^i
    +
    \delta_k A r_{\theta_{k+1}}(X_{k+1/2}^i)
    +
    \sqrt{2\delta_k A}\,\varepsilon_k^i,
    \qquad
    \varepsilon_k^i
    \sim
    N(0,I_{d_x}).
    \label{eq:algorithm-ula-step}
\end{equation}
More broadly, we may instead apply one or more inference updates targeting $\pi_{\theta_{k+1}}$, e.g., MALA \citep{roberts1996exponential}, HMC \citep{neal2011mcmc}, 
or SVGD \citep{liu2016stein}.

\begin{figure}[!b]
    \centering
    \includegraphics[width=\linewidth]{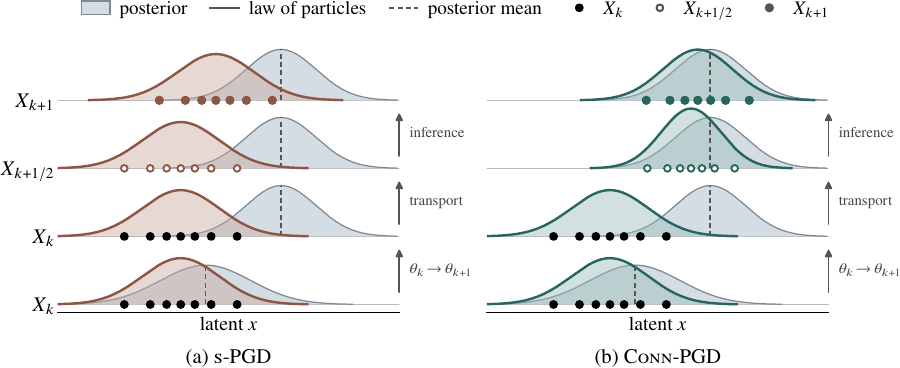}
    \caption{One iteration of (a) \sPGD{} and (b) \ConnPGD{} for a Gaussian posterior.
    Each row compares the distribution of the particles (outlined; dots: particles at its quantiles) with the current posterior (shaded; dashed: its mean).
    From bottom to top: the parameter step \eqref{eq:algorithm-theta} moves the posterior (grey, shaded) to $\pi_{\theta_{k+1}}$ and increases the lag; transport \eqref{eq:algorithm-euler-predictor} leaves the particles unchanged in (a) but moves them with the posterior in (b), here using the exact transport map; the inference step \eqref{eq:algorithm-ula-step} leaves $X_{k+1}$ still far from $\pi_{\theta_{k+1}}$ in (a) but much closer to it in (b).}
    \label{fig:conn-pgd-iteration}
\end{figure}

Thus, \ConnPGD{} applies the coupled dynamics sequentially: the parameter update \eqref{eq:algorithm-theta} is followed by connection-induced transport \eqref{eq:algorithm-euler-predictor} and then by an inference step \eqref{eq:algorithm-ula-step} at the updated parameter.
For $B_k\equiv0$, the transport step disappears, yielding a sequential product-geometry scheme; we will refer to this as sequential particle gradient descent (\sPGD{}).
\Cref{fig:conn-pgd-iteration} provides a schematic illustration of these two schemes.

\subsection{Constructing and Fitting the Connection}
\label{sec:connection-constructions}

The iteration described above requires a connection field $B_k$, together with its divergence.
We now describe several ways to construct such a field.

\subsubsection{Exact Constructions}
\label{sec:exact-constructions}

\proselabel{Transport-map constructions.}
Suppose $z\sim\mu$ for a fixed reference distribution $\mu$, and that a differentiable family of invertible maps $T_\theta$ satisfies $(T_\theta)_\#\mu=\pi_\theta$.
Keeping $z$ fixed while varying $\theta_j$ induces the latent velocity $\partial_{\theta_j}T_\theta(z)$.
Expressing this as a function of $x=T_\theta(z)$ gives the connection
$
    B_{\theta,j}(x)
    =
    (\partial_{\theta_j}T_\theta)
    (T_\theta^{-1}(x))
$.
This field satisfies the posterior connection equation \eqref{eq:posterior-connection}; see \Cref{app:transport-map-posterior-connection} for full details.
The same construction gives the exact transport $T_{\theta'}\circ T_\theta^{-1}$ from $\pi_\theta$ to $\pi_{\theta'}$, which can replace the first-order transport \eqref{eq:algorithm-euler-predictor} if available.

\proselabel{Gaussian posteriors.}
Suppose that $\pi_\theta=N(m_\theta,C_\theta)$, where $m_\theta$ and $C_\theta\succ0$ are differentiable.
For $A=I$, the canonical posterior connection is given by
\begin{equation}
    B^\star_{\theta,j}(x)
    =
    \partial_{\theta_j}m_\theta
    +
    S_{\theta,j}(x-m_\theta),
    \label{eq:main-gaussian-canonical}
\end{equation}
where $S_{\theta,j}$ is the unique symmetric solution of $S_{\theta,j}C_\theta+C_\theta S_{\theta,j}=\partial_{\theta_j}C_\theta$, with 
$
\nabla_x\cdot B^\star_{\theta,j}
=
\tr(S_{\theta,j}).
$
Since this affine field is the gradient of a quadratic potential, \Cref{thm:existence} identifies it as the canonical minimum-energy posterior connection.
Further details and an alternative transport-map construction are given in \Cref{app:gaussian-connections}.
A worked Gaussian hierarchy example is given in \Cref{app:gaussian-hierarchy}.

\subsubsection{Approximate Constructions}
When exact posterior transport is unavailable, the connection must instead be approximated.
We consider two approaches: local Gaussian approximations and direct fitting from the particles.

\proselabel{Local Gaussian approximations.}
For non-Gaussian posteriors, one approach is to apply the construction above to a local Laplace approximation.
Let $U_\theta(x)=-\log\rho_\theta(x)$, and $\bar x_\theta$ a posterior mode at which $\nabla_x^2U_\theta(\bar x_\theta)\succ 0$.
Differentiating $\nabla_xU_\theta(\bar x_\theta)=0$ gives $\partial_\theta\bar x_\theta=-\{\nabla_x^2U_\theta(\bar x_\theta)\}^{-1}\nabla_{x\theta}^2U_\theta(\bar x_\theta)$.
This provides a constant connection tracking changes in the posterior mode.
Applying the Gaussian construction above also to the Laplace covariance $\{\nabla_x^2U_\theta(\bar x_\theta)\}^{-1}$ yields an affine approximation accounting for changes in posterior scale and dependence.
Naturally, these constructions use only local posterior information, and may be inaccurate for strongly non-Gaussian distributions.

\proselabel{Stein regression.}
The local Gaussian constructions above require derivatives of the posterior.
Alternatively, we can fit the connection directly from the current particles.
Recall from \Cref{prop:pointwise} that, for a posterior connection, the corrected score satisfies $h_{B}(\theta,x) = \bars_\theta$ for all $x\in\mathsf X$.
This suggests learning a connection that makes the corrected score vary as little as possible across the particles.
For a connection $B_\omega$, parameterised by $\omega$, and a positive-definite weight matrix $W$, consider
\begin{equation}
    (\widehat\omega,\widehat m)
    \in
    \arg\min_{\omega,m}
    \left\{
        \tfrac{1}{|T|}
        \textstyle \sum_{i\in T}
        \|
            h_{B_\omega}(\theta,X^i)-m
        \|_W^2
        +
        \lambda_B\mathcal J(\omega)
    \right\},
    \label{eq:stein-regression}
\end{equation}
where $T$ is the training set, $m\in\mathbb R^{d_\theta}$ an unpenalised intercept, $\|v\|_W^2=v^\top Wv$, and $\lambda_B\mathcal J(\omega)$ a regulariser.
After optimising over $m$, the population data-fit term corresponds to
$
\tr\!\left(
    W\Cov_q[h_{B_\omega}(\theta,X)]
\right).
$
Thus, \eqref{eq:stein-regression} seeks a connection whose corrected score is as nearly constant as possible under the current particle law.
For affine fields, the objective reduces to regularised least squares; more general parameterisations can be used whenever their divergence is tractable.

\proselabel{Groupwise fitting for GLMMs.}
For generalised linear mixed models (GLMMs), we can exploit the groupwise decomposition of the latent variables and complete-data score by fitting a separate affine connection within each group.
This replaces \eqref{eq:stein-regression} by a collection of small regularised least-squares problems.
Since separate fitting ignores empirical covariance between groups, we select the shrinkage using the variance of the \emph{total} corrected score on held-out particles.
The precise parameterisation and regression objective in this case are given in \Cref{app:groupwise-fitting}.

\subsection{Cross-Fitting and Variance Screening}
\label{sec:screening}

To reduce overfitting, for each evaluation fold $I_f$ we can use disjoint training and validation sets $T_f$ and $V_f$, also disjoint from $I_f$.
In this case, the connection is fitted on $T_f$, its shrinkage selected on $V_f$, and the resulting field applied to particles in $I_f$.
We select the shrinkage using the corrected-score variance in \eqref{eq:stein-regression}, which vanishes for any posterior connection; see \Cref{prop:pointwise}.
For a probability law $\nu$, write
\begin{equation}
    \mathcal R_{\theta,\nu}^{W}(B)
    =
    \tr\bigl(
        W\Cov_\nu[h_B(\theta,X)]
    \bigr).
    \label{eq:pairwise-risk}
\end{equation}
Then, given a fitted connection $\widehat B_{k,f}$, we consider
$
B_{k,f}^{(\gamma)}
=
\gamma\widehat B_{k,f}
$
over a grid $\Gamma$ containing $0$, with $\gamma$ selected by minimising the empirical version of \eqref{eq:pairwise-risk} on $V_f$.
The choice $\gamma=0$ provides a natural fallback to the product update.

\subsection{General-Purpose Algorithm}

Combining 
\Cref{sec:particle-iteration,sec:connection-constructions,sec:screening}, we arrive at a practical, general-purpose algorithm which we term \ConnPGD{}.
This procedure accommodates both exact analytic connections and data-driven approximations, and recovers \sPGD{} when every evaluation fold selects zero shrinkage.
The complete procedure is summarised in \Cref{alg:connpgd}.

\begin{algorithm}[ht!]
\caption{Posterior-connection particle gradient descent (\ConnPGD{}) 
}
\label{alg:connpgd}
\KwIn{Parameter $\theta_0$, particles $X_0^{1:N}$, step sizes $\eta_k$, numbers $L_k$ of posterior-inference steps, evaluation folds $I_1,\ldots,I_F$, shrinkage grid $\Gamma\ni0$}
\For{$k=0,\ldots,K-1$}{
    \For{evaluation fold $f=1,\ldots,F$}{
        Choose disjoint training and validation sets $T_f,V_f$ which are also disjoint from $I_f$\;
        Construct $\widehat B_{k,f}$ analytically or fit it on $T_f$, for example using \eqref{eq:stein-regression}\;
        If $\widehat B_{k,f}$ is fitted or approximate, select $\widehat\gamma_{k,f}\in\Gamma$ by minimising the empirical version of \eqref{eq:pairwise-risk} on $V_f$ and set $\widetilde B_{k,f}=\widehat\gamma_{k,f}\widehat B_{k,f}$; otherwise set $\widetilde B_{k,f}=\widehat B_{k,f}$\;
        For each $i\in I_f$, set $h_k^i=h_{\widetilde B_{k,f}}(\theta_k,X_k^i)$ and $B_k^i=\widetilde B_{k,f}(X_k^i)$\;
    }
    Set $\widehat s_k=N^{-1}\sum_{i=1}^Nh_k^i$, $\Delta\theta_k=\eta_kM^{-1}\widehat s_k$, and $\theta_{k+1}=\theta_k+\Delta\theta_k$\;
    Transport $X_{k+1/2}^i=X_k^i+B_k^i\Delta\theta_k$, or apply the finite transport map when available\;
    Apply $L_k$ inference steps targeting $\pi_{\theta_{k+1}}$ to obtain $X_{k+1}^{1:N}$\;
}
\KwOut{$\theta_K$ and particles $X_K^{1:N}$}
\end{algorithm}

\section{Convergence with Posterior Connections}
\label{sec:approx}

We now quantify how posterior connections affect the convergence of the population and particle dynamics.
We first analyse exact posterior connections, before studying approximate connections and finite-particle error.
Our analysis builds on functional-inequality and coupling techniques used to study particle methods for marginal-likelihood and related stochastic optimisation problems \citep{kuntz2023particle,caprio2025error,akyildiz2025interacting,zhang2026particle}.

\subsection{Exact Posterior Connections}
\label{sec:exact-convergence}
For our first result, we combine a Polyak--\L{}ojasiewicz (P\L{}) condition for the marginal objective with a logarithmic Sobolev inequality (LSI) for the posterior.
Closely related functional-inequality conditions have been used to obtain exponential convergence guarantees for the product-geometry \PGD{} flow and related EM dynamics \citep{caprio2025error,caprio2025fast}.
Here we impose the two inequalities separately; this allows the posterior-connection dynamics to expose distinct rates for marginal optimisation and posterior relaxation.

\begin{assumption}
\label[assumption]{cond:pl-lsi}
There exist constants $m,\lambda>0$ such that, throughout the parameter region under consideration, and for every finite-entropy density $q$, 
\begin{align}
    \tfrac12\|\nabla f(\theta)\|_{M^{-1}}^2
    \geq
    m\{f(\theta)-f^\star\}, 
    \qquad 
    \tfrac12 I_A(q\|\pi_\theta)
    \geq
    \lambda\KL(q\|\pi_\theta).
    \label{eq:pl-lsi}
\end{align}
\end{assumption}

The two inequalities control, respectively, marginal optimisation and relaxation towards the current posterior.
Combined with the exact decoupling identities in \Cref{thm:decoupling}, they immediately give the following result.

\begin{corollary}
\label[corollary]{cor:exact-rate}
Suppose that \Cref{cond:pl-lsi} holds, that $B$ is a posterior connection, and that the connected flow exists globally with finite initial free energy.
Then
\begin{align}
    f(\theta_t)-f^\star
    \leq
    e^{-2mt}\{f(\theta_0)-f^\star\}
    , 
    \qquad \KL(q_t\|\pi_{\theta_t})
    \leq
    e^{-2\lambda t}
    \KL(q_0\|\pi_{\theta_0}). \label{eq:exact-marginal-rate} 
\end{align}
Consequently,
$
\mathcal E(\theta_t,q_t)
\leq
e^{-2\min\{m,\lambda\}t}
\mathcal E(\theta_0,q_0)
$, 
where
$\mathcal E(\theta,q) = \Fcal(\theta,q) - f^{\star}$.
\end{corollary}

\begin{figure}[t!]
  \centering
  \includegraphics[width=\linewidth]{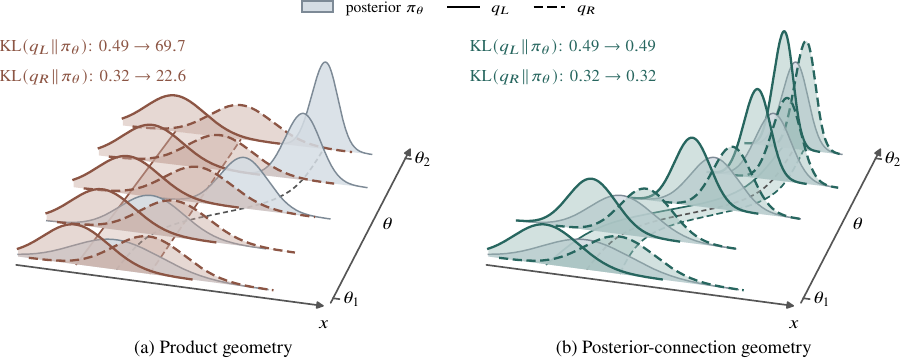}
  \caption{(a) Product geometry and (b) posterior-connection geometry when $\theta$ moves from $\theta_1$ to $\theta_2$ with no inference step ($\tau=0$).
  The posterior $\pi_\theta=N(m_\theta,\sigma_\theta^2)$ (grey) shifts and narrows, and two Gaussian laws $q_L$ and $q_R$ are given at $\theta_1$.
  (a) In product geometry, $q_L$ and $q_R$ stay fixed, so their divergence from the posterior grows.
  (b) Under the posterior connection in \eqref{eq:main-gaussian-canonical}, they are transported with the posterior by $x\mapsto m_\theta+(\sigma_\theta/\sigma_{\theta_1})(x-m_{\theta_1})$, so $\KL(q_L\|\pi_\theta)$ and $\KL(q_R\|\pi_\theta)$ are unchanged.
  }
  \label{fig:transport-kl}
\end{figure}

Thus, for a posterior connection, the marginal objective gap decays at least as fast as $e^{-2mt}$ and the posterior KL divergence at least as fast as $e^{-2\lambda t}$.
This decoupling is stronger than the combined free-energy rate suggests.
Indeed, if the Langevin component is multiplied by any $\tau\geq0$, the parameter trajectory remains
$
\dot\theta_t=-M^{-1}\nabla f(\theta_t),
$
while
$
\frac{\dd}{\dd t}\KL(q_t\|\pi_{\theta_t})
=
-\tau I_A(q_t\|\pi_{\theta_t}).
$
Thus, parameter learning does not require fast posterior equilibration, and remains exact even when $\tau=0$; see \Cref{fig:transport-kl}.
This contrasts with multiscale approaches in which accurate parameter dynamics are obtained by making posterior sampling sufficiently fast relative to learning \citep{akyildiz2026multiscale}.
Formal statements and corresponding non-convex stationarity bounds
are given in \Cref{app:exact-convergence-proofs}.

The parameter convergence rates of the connected and product flows can differ by an arbitrarily large factor, as the following example shows.
\begin{example}
\label[example]{ex:quadratic}
Consider the quadratic potentials $\smash{U(\theta,x)=\tfrac{\mu}{2}\theta^2+\tfrac12(x-c\theta)^2}$, with $\mu>0$, $M=\mu$ and $A=1$.
Then $f(\theta)-f^\star=\tfrac{\mu}{2}\theta^2$ and $\pi_\theta=N(c\theta,1)$, so the marginal P\L{} and posterior LSI constants both equal one. %, the value of $c$.
The posterior connection $B^\star=c$ gives $\dot\theta_t=-\theta_t$, regardless of the posterior relaxation rate.
For the product flow, by contrast, $|\theta_t|$ decays at a long-time exponential rate that behaves like $\mu/c^2$ as $c^2/\mu\to\infty$.
Even when $q_0=\pi_{\theta_0}$, moving the parameter pulls the posterior away from $q_t$, and the resulting lag slows the parameter update.
Further details are given in \Cref{app:exact-convergence-proofs}.
\end{example}

\subsection{Approximate Connections and Population Convergence}
\label{sec:approx-decoupling}

We next quantify how errors in the connection perturb the results above.
Define the corrected-score bias
$
\smash{
    \delta_B(\theta,q)
    =
    \E_q[h_B(\theta,X)]
    -
    \bars_\theta.
}
$
Let $\mathcal C_\theta$ denote the class of posterior connections associated with $\pi_\theta$ at parameter value $\theta$.
To quantify the discrepancy between a candidate connection $B_\theta$ and this class, fix any $\widetilde B_\theta\in\mathcal C_\theta$ and define
$
\smash{
\Gamma_{B\mid\widetilde B}(\theta,q)
    =
    \E_q[
        (B_\theta-\widetilde B_\theta)^\top
        A^{-1}
        (B_\theta-\widetilde B_\theta)
    ],
}
$
and
$
\smash{
    \eps_{\rm comp}(B;\theta,q)^2
    =
    \inf_{\widetilde B\in\mathcal C_\theta}
    \lambda_{\max}(
        M^{-1/2}
        \Gamma_{B\mid\widetilde B}(\theta,q)
        M^{-1/2}
    ).
}
$
Thus, $\eps_{\rm comp}$ measures the distance from $B$ to the class of posterior connections in the geometry induced by the matrices $A$ and $M$.
We then have the following result for the corrected-score bias.

\begin{proposition}
\label[proposition]{prop:error-representation}
Suppose that the corrected-score expectation and relative Fisher information are finite.
Then, for every admissible posterior connection $\widetilde B$, it holds that
\begin{equation}
    \delta_B(\theta,q)=-\E_q[(B_\theta-\widetilde B_\theta)^\top\xi_{\theta,q}], \qquad \|\delta_B(\theta,q)\|_{M^{-1}}^2
    \leq
    \eps_{\rm comp}(B;\theta,q)^2
    I_A(q\|\pi_\theta).
    \label{eq:error-bound}
\end{equation}
\end{proposition}

This bound shows that connection error affects the parameter direction only through its interaction with posterior disequilibrium.
In particular, the bias vanishes if $B$ is a posterior connection \emph{or} if $q=\pi_\theta$.
Suppose we now write
$
K_t=\KL(q_t\|\pi_{\theta_t}),
$
$
I_t=I_A(q_t\|\pi_{\theta_t}),
$
and
$
\delta_t=\delta_B(\theta_t,q_t).
$
By \eqref{eq:dissipation} and \eqref{eq:simplified-param-ode}, the connected dynamics then satisfy
\begin{align}
    \dot\theta_t
    =
    -M^{-1}\nabla f(\theta_t)
    +
    M^{-1}\delta_t,
    \qquad 
    \dot K_t=
    -I_t
    -
    \delta_t^\top\dot\theta_t.
    \label{eq:approx-parameter-kl-flow}
\end{align}
The same bias $\delta_t$ thus perturbs both marginal optimisation and posterior tracking.
The corresponding identity for the evolution of the marginal objective, together with an integrated bound on the deviation from the exact marginal-gradient direction, is given in \Cref{app:approx-decoupling-proofs}.
We now use the above control of the corrected-score bias to obtain our main population convergence result.

\begin{theorem}
\label[theorem]{thm:approx-rate}
Suppose that \Cref{cond:pl-lsi} holds and that the connected flow exists globally with finite initial free energy.
Further, suppose that
$
\eps_{\rm comp}(B;\theta_t,q_t)
\leq
\bar\eps<\infty
$
for every $t\geq0$.
Then
\begin{equation}
    \mathcal E(\theta_t,q_t)
    \leq
    e^{-2\Lambda(\bar\eps)t}
    \mathcal E(\theta_0,q_0)
,\qquad
    \Lambda(\eps)
    =
    \frac{
        2m\lambda
    }{
        m+(1+\eps^2)\lambda
        +
        \sqrt{
            \{m+(1+\eps^2)\lambda\}^2
            -
            4m\lambda
        }
    }.
    \label{eq:approx-rate}
\end{equation}
\end{theorem}

Thus, any uniformly bounded posterior connection error preserves exponential convergence at the population level.
In particular, an approximate connection degrades the rate, but does not in itself introduce a limiting error.
For $\bar\eps=0$, we have 
$
\Lambda(0)=\min\{m,\lambda\},
$
recovering the exact joint rate.
In \Cref{app:population-convergence-proofs}, we expand on this result, providing a posterior-tracking bound, a dimensionless rate degradation factor, and an $O(T^{-1})$ non-convex stationarity guarantee.
In \Cref{app:pgd-transfer-proofs}, we show also that an extended LSI \citep{caprio2025error} gives exponential convergence of the connected flow, and obtain a sufficient condition based on joint strong convexity.

\subsection{Translation Connections and Finite-Particle Error}
\label{sec:translation-convergence}

We next consider a specific class of connections for which global well-posedness, contraction, and uniform finite-particle error can be established under explicit curvature conditions.
Let $\zeta:\R^{d_\theta}\to\R^{d_x}$ be twice continuously differentiable and globally Lipschitz, and set
\begin{equation*}
    B_\theta(x)
    =
    D\zeta(\theta),
    \qquad
    z=x-\zeta(\theta),
    \qquad
    V(\theta,z)
    =
    U(\theta,z+\zeta(\theta)).
\end{equation*}
This need not be a posterior connection: it simply removes a chosen approximation to the posterior's change in location.
Let
$
q^\zeta_\theta
=
(x\mapsto x-\zeta(\theta))_\#q
$
and define
\begin{equation*}
    d_\zeta((\theta,q),(\vartheta,\nu))^2
    =
    \|\theta-\vartheta\|_M^2
    +
    W_{2,A^{-1}}
    (q^\zeta_\theta,\nu^\zeta_\vartheta)^2,
\end{equation*}
where $W_{2,A^{-1}}$ denotes the $2$-Wasserstein distance associated with the quadratic cost $(x-y)^\top A^{-1}(x-y)$.
Finally, write $\mathsf D=\diag(M,A^{-1})$.

\begin{theorem}
\label[theorem]{thm:translation-contraction}
Suppose that $\Theta=\R^{d_\theta}$, that $V$ is twice continuously differentiable, and that, for some $0<\alpha\leq L<\infty$,
$
\smash{
    \alpha\mathsf D
    \preceq
    \nabla^2V(\theta,z)
    \preceq
    L\mathsf D
}
$
for every $(\theta,z)$.
Then the population dynamics have a unique global solution, and contract according to
\begin{equation}
    d_\zeta((\theta_t,q_t),(\vartheta_t,\nu_t))
    \leq
    e^{-\alpha t}
    d_\zeta((\theta_0,q_0),(\vartheta_0,\nu_0)).
    \label{eq:translated-contraction}
\end{equation}
Moreover, the free energy has a unique minimiser $(\theta^\star,\pi_{\theta^\star})$ and satisfies
$
\smash{
    \mathcal E(\theta_t,q_t)
    \leq
    e^{-2\alpha t}
    \mathcal E(\theta_0,q_0).
}
$
\end{theorem}

Strong-convexity or contractivity conditions of this kind are standard in non-asymptotic analyses of interacting particle methods for marginal-likelihood estimation  \citep{caprio2025error,akyildiz2025interacting}.
The important point here is that the curvature condition is imposed \emph{after} subtracting the chosen translation.
Thus, for instance, for the quadratic family in \Cref{sec:exact-convergence} taking $\zeta(\theta)=d\theta$ gives a contraction rate depending on the residual coupling $c-d$, rather than on the full coupling $c$.

The same transformed contraction also controls finite-particle error, using the synchronous-coupling strategy underlying related uniform particle bounds for \PGD{} and generalised particle optimisation \citep{caprio2025error,zhang2026particle}.
Let $(\theta_t^N,X_t^{1:N})$ denote the continuous-time particle system obtained by replacing the expectation in \eqref{eq:simplified-param-ode} with the empirical mean of the corrected scores, and evolving each particle according to \eqref{eq:theta-ode-x-sde}, with $\theta_t$ and $\dot\theta_t$ replaced by $\theta_t^N$ and $\dot\theta_t^N$, using independent Brownian motions.
We then have the following result.

\begin{theorem}
\label[theorem]{thm:uniform-particle-error}
Under the assumptions of \Cref{thm:translation-contraction}, initialise the particles independently from $q_0$ with the same deterministic parameter $\theta_0$.
Then
\begin{equation}
    (
        \E\|\theta_t^N-\theta^\star\|_M^2
    )^{1/2}
    \leq
    e^{-\alpha t}
    d_\zeta(
        (\theta_0,q_0),
        (\theta^\star,\pi_{\theta^\star})
    )
    +
    \tfrac1{\sqrt N}
    \textstyle \int_0^t
    e^{-\alpha(t-s)}
    \sqrt{\mathcal V_s}\,
    \dd s,
    \label{eq:uniform-particle-optimisation}
\end{equation}
where 
$
\mathcal V_t
=
\tr\{M^{-1}\Cov_{q_t}[h_B(\theta_t,X)]\}.
$
In particular, if $\mathcal V_t\leq\bar{\mathcal V}$ uniformly, the particle term is at most
$
\sqrt{\bar{\mathcal V}}
(1-e^{-\alpha t})/
(\alpha\sqrt N).
$
\end{theorem}

This has the same uniform $N^{-1/2}$ particle scaling as related strongly contractive \PGD{} and interacting-particle bounds \citep{caprio2025error,akyildiz2025interacting}, but with a constant determined by the \emph{corrected-score variance} $\mathcal{V}_t$ after removing the chosen posterior translation.
For an exact posterior connection, $\mathcal V_t=0$ and the particle system follows the exact marginal parameter flow for any number of particles.
In \Cref{app:translation-convergence-proofs}, we expand on this result, obtaining a joint coupling bound for the parameter and latent particles, together with explicit bounds on $\mathcal V_t$.

\section{Discrete-Time Posterior Transport}
\label{sec:discrete}

We now quantify the additional error introduced by the discrete updates used in \ConnPGD{}.
We first consider exact finite posterior transport, then the local error of the Euler transport, and finally a uniform finite-particle and discretisation bound.
The assumptions used below parallel those appearing in non-asymptotic analyses of \PGD{} and interacting Langevin methods \citep{caprio2025error,akyildiz2025interacting}.
Our focus here is on how posterior transport changes the resulting error decomposition.

\subsection{Exact and Approximate Posterior Transport}

Suppose that a diffeomorphism $\Phi_{\theta\to\theta'}$ transports one posterior exactly to another: $(\Phi_{\theta\to\theta'})_\#\pi_\theta=\pi_{\theta'}$.
Let $P_{\theta,k}$ denote the complete inference update at iteration $k$.
The corresponding ideal iteration is
\begin{equation*}
    \theta_{k+1}
    =
    \theta_k-\eta_kM^{-1}\nabla f(\theta_k),
    \qquad
    q_{k+1/2}
    =
    (\Phi_{\theta_k\to\theta_{k+1}})_\#q_k,
    \qquad
    q_{k+1}
    =
    q_{k+1/2}P_{\theta_{k+1},k}.
\end{equation*}
This is \ConnPGD{} with an exact posterior connection, with the Euler transport \eqref{eq:algorithm-euler-predictor} replaced by the exact finite map.
The following result, a discrete-time analogue of \Cref{cor:exact-rate}, shows that the marginal objective and the posterior discrepancy then contract separately, at rates set by the parameter step size and by the inference update, respectively.

\begin{theorem}
\label[theorem]{thm:exact-discrete}
Consider the iteration above with exact posterior maps.
Suppose that $[\theta_k,\theta_{k+1}]\subseteq\Theta$ for every $k$.
Suppose also $f$ is $L$-smooth in the metric induced by $M$, satisfies the P\L{} inequality \eqref{eq:pl-lsi}, and $0<\eta_k\leq L^{-1}$.
Suppose further that
$
\KL(\nu P_{\theta,k}\|\pi_\theta)
\leq
r_k\KL(\nu\|\pi_\theta)
$
for some $r_k\in[0,1)$ and every relevant $\theta,\nu$.
Then
\begin{align}
    f(\theta_k)-f^\star
    &\leq
    \left\{
        \textstyle \prod_{\ell=0}^{k-1}
        (1-m\eta_\ell)
    \right\}
    \{f(\theta_0)-f^\star\},
    ~~
    \KL(q_k\|\pi_{\theta_k})
    \leq
    \left\{
        \textstyle \prod_{\ell=0}^{k-1}
        r_\ell
    \right\}
    \KL(q_0\|\pi_{\theta_0}).
    \label{eq:discrete-f-kl-rate}
\end{align}
\end{theorem}

Thus, exact transport preserves the discrepancy from the posterior while the target changes, after which the inference update contracts it.
In particular, for constant $\eta$ and $r$, the free-energy gap contracts geometrically at rate
$
\max\{1-m\eta,r\}.
$
The corresponding joint-state bound is given in \Cref{app:discrete-proofs}.
In practice, of course, exact finite maps will rarely be available.
For a candidate connection $B_\theta$ and direction $a$, define the Euler transport
$
T_h^B(x)
=
x+hB_\theta(x)a.
$
The following result shows that the posterior connection error governing the continuous-time score bias also controls the leading one-step transport error.

\begin{proposition}
\label[proposition]{prop:tracking-order}
Fix a direction $a\in\R^{d_\theta}$ and let $\varphi\in C^2(\mathsf X)$ have bounded first and second derivatives.
Assume that $\E_{\pi_\theta}\|B_\theta(X)a\|^2<\infty$, that $t\mapsto\E_{\pi_{\theta+ta}}\varphi$ has a locally bounded second derivative near zero, and that the integrations by parts required for posterior connectivity are valid.
Then, as $h\to0$,
\begin{equation}
    |
        \textstyle \int_{\mathsf X}
        \varphi\,\dd
        \left\{
            (T_h^B)_\#\pi_\theta
            -
            \pi_{\theta+ha}
        \right\}
    |
    \leq
    |h|\,
    \eps_{\rm comp}(B;\theta,\pi_\theta)
    \|a\|_M
    \left\{
        \E_{\pi_\theta}
        [
            \nabla_x\varphi^\top
            A
            \nabla_x\varphi
        ]
    \right\}^{1/2}
    +
    O(h^2).
    \label{eq:tracking-defect-bound}
\end{equation}
In particular, if $B_\theta$ is a posterior connection, the discrepancy is $O(h^2)$.
\end{proposition}

Thus, an Euler step with an exact connection matches posterior motion to first order, while an approximate connection incurs an $O(h\eps_{\rm comp})$ leading error.
A sharper expansion identifying the first-order term explicitly is given in \Cref{app:discrete-proofs}.

\subsection{Finite-Particle and Discretisation Error}
\label{sec:fully-discrete-translation}

We finally return to the translation class of \Cref{sec:translation-convergence}, for which we can obtain an explicit end-to-end bound.
Let $\smash{\theta_k^{N,h}}$ denote the parameter after $k$ iterations of the sequential particle scheme in which each iteration takes a parameter step of size $h$, translates the particles exactly by $\smash{x\mapsto x+\zeta(\theta_{k+1}^{N,h})-\zeta(\theta_k^{N,h})}$, and then takes one ULA step of size $h$.
For affine $\zeta$, this is exactly \ConnPGD{} with the Euler transport; for nonlinear $\zeta$, the Euler transport differs from the exact translation by a second-order Taylor remainder; see \Cref{app:sequential-discretisation}.
We then have the following result.

\begin{theorem}
\label[theorem]{thm:fully-discrete-connection}
Suppose that the assumptions of \Cref{thm:translation-contraction} hold, that the particles are initialised as in \Cref{thm:uniform-particle-error}, that $\mathcal V_t\leq\bar{\mathcal V}$ uniformly, and that $0<h\leq L^{-1}$.
Then, for every $k\geq0$,
\begin{equation}
    \left(
        \E
        \|\theta_k^{N,h}-\theta^\star\|_M^2
    \right)^{1/2}
    \leq
    e^{-\alpha kh}D_0
    +
    \frac{
        \sqrt{\bar{\mathcal V}}
    }{
        \alpha\sqrt N
    }
    (1-e^{-\alpha kh})
    +
    \mathfrak d_{1/2}(h),
    \label{eq:fully-discrete-error}
\end{equation}
where $D_0=d_\zeta((\theta_0,q_0),(\theta^\star,\pi_{\theta^\star}))$, and the discretisation error $\mathfrak d_{1/2}(h)=O(h^{1/2})$ is given explicitly in \Cref{app:sequential-discretisation}, cf. \eqref{eq:explicit-discretisation-half}.
\end{theorem}

This bound separates optimisation, finite-particle, and time-discretisation errors into the schematic form:
$
e^{-\alpha kh}
+
O(N^{-1/2})
+
O(h^{1/2}).
$
This is the same basic error structure obtained for strongly regular PGD-type particle schemes \citep{caprio2025error}; related interacting Langevin analyses likewise obtain uniform-in-time discretisation control under strong regularity \citep{akyildiz2025interacting}.
In our case, the curvature and particle constants are evaluated \emph{after} removing the chosen posterior translation.
Under the additional third-derivative condition stated in \Cref{app:sequential-discretisation}, the discretisation term improves to $O(h)$, paralleling stronger-regularity discretisation refinements for interacting Langevin schemes \citep{akyildiz2025interacting}.
For a posterior connection, $\bar{\mathcal{V}}=0$, and the parameter update is exact gradient descent on $f$ for any particle configuration (cf. \Cref{thm:decoupling}).
The particle and discretisation errors then disappear from the parameter update altogether.

\begin{corollary}
\label[corollary]{cor:exact-translation-discrete}
Suppose that the assumptions of \Cref{thm:translation-contraction} hold, that the translation field $B_\theta=D\zeta(\theta)$ is a posterior connection, and that $0<h\leq L^{-1}$.
Then, for every $N\geq1$, 
and every $k\geq0$,
\begin{equation}
    \|\theta_k^{N,h}-\theta^\star\|_M
    \leq
    (1-\alpha h)^k\|\theta_0-\theta^\star\|_M.
    \label{eq:exact-translation-discrete-parameter}
\end{equation}
\end{corollary}

Using these results, we can compare the iteration complexity of \ConnPGD{} and \sPGD{}.
Fix a target accuracy $\varepsilon>0$, and set $\kappa=L/\alpha$.
In \Cref{thm:fully-discrete-connection}, choosing $N=O(\bar{\mathcal V}\alpha^{-2}\varepsilon^{-2})$, $h=O(\kappa^{-2}d_x^{-1}\varepsilon^{2})$ and $k=O(\kappa^2d_x\alpha^{-1}\varepsilon^{-2}\log\varepsilon^{-1})$ makes each term in \eqref{eq:fully-discrete-error} of order $\varepsilon$.
Thus, in particular, $(\E\|\theta_k^{N,h}-\theta^\star\|_M^2)^{1/2}=O(\varepsilon)$.
For \sPGD{}, which corresponds to $\zeta\equiv0$, the constants are those of the joint potential.
In particular, $\alpha_U\mathsf D\preceq\nabla^2U\preceq L_U\mathsf D$, with $\kappa_U=L_U/\alpha_U$.
Meanwhile, $\bar{\mathcal V}$ bounds the variance of the complete-data score.
For \ConnPGD{}, the constants are those of the translated potential $V$, and $\bar{\mathcal{V}}$ bounds the variance of the corrected score.

For a posterior connection, the parameter update for \ConnPGD{} is exact gradient descent on $f$ for any particle configuration.
Recall that the negative log marginal likelihood $f$ inherits the bounds on $U$, namely $\alpha_fM\preceq\nabla^2f\preceq L_fM$ with $\alpha_U\leq\alpha_f\leq L_f\leq L_U$ \citep{brascamp1976extensions}.
Thus, using also \Cref{cor:exact-translation-discrete}, and writing $\kappa_f=L_f/\alpha_f$ and $\Delta_0=\|\theta_0-\theta^\star\|_M$, for any $N\geq1$ and parameter step size $L_f^{-1}$, we have $\|\theta_k^{N,h}-\theta^\star\|_M\leq\varepsilon$ as soon as $k\geq\kappa_f\log(\Delta_0/\varepsilon)$.
We thus have
\begin{equation*}
    \begin{alignedat}{3}
        &\text{\sPGD{}:}\qquad
        & N&=O(\varepsilon^{-2}),\qquad
        & k&=O(\kappa_U^2\varepsilon^{-2}\log\varepsilon^{-1}),\\
        &\text{\ConnPGD{}, posterior connection:}\qquad
        & N&=O(1),\qquad
        & k&=O(\kappa_f\log\varepsilon^{-1}),
    \end{alignedat}
\end{equation*}
where the condition numbers $\kappa_f$ and $\kappa_U$ satisfy $\kappa_f\leq\kappa_U$.
In fact, we may have $\kappa_f\ll \kappa_U$ when the posterior depends strongly on the parameter.
In \Cref{ex:quadratic}, for instance,  $\smash{\kappa_f=1}$ for every $c$, while $\smash{\kappa_U=\tfrac1{16}(\sqrt{\tau+4}+\sqrt\tau)^4\sim\tau^2}$ with $\tau=c^2/\mu$.
The iteration count of (simultaneous) \PGD{} similarly depends on $\kappa_U$, even for a quadratic potential.
In this case, the means of the parameter and the particles under \PGD{} follow gradient descent on $U$.
Thus, by Jensen's inequality, a generic initialisation requires at least $(\kappa_U-1)\log(\Delta_0/\varepsilon)$ iterations for every $h\leq L_U^{-1}$.
By contrast, \ConnPGD{} with a posterior connection requires only $O(\kappa_f\log\varepsilon^{-1})$ iterations.

\section{Why Product Preconditioning Can Be Insufficient}
\label{sec:conditioning}
A natural question is whether the benefit of a connection could instead be obtained by separately preconditioning the parameter and latent components.
Locally, this is not always possible: separate preconditioning can rescale the two components, but it cannot remove a strong coupling between them.
To see this, consider a symmetric positive-definite matrix $H$, partitioned into a parameter block $H_{11}$ and a latent block $H_{22}$:
\begin{equation*}
    H
    =
    \begin{pmatrix}
        H_{11} & H_{12}\\
        H_{21} & H_{22}
    \end{pmatrix}.
\end{equation*}
In the example below, $H$ is the Hessian of the free energy in joint coordinates for the parameter and the latent law.
%
%Thus, $H_{11}$ and $H_{22}$ are the parameter and latent blocks, and $H_{12}=H_{21}^\top$ couples them.
%
Define also $
\smash{
\rho(H)
    =
    \|
        H_{11}^{-1/2}
        H_{12}
        H_{22}^{-1/2}
    \|_{\mathrm{op}}
    <1.
}
$
This measures the \emph{coupling} between the parameter and latent blocks after accounting for their scales, and is invariant under invertible changes of coordinates performed separately within each block.
A product metric acts on the two blocks separately and corresponds locally to a positive-definite preconditioner $G=\diag(G_1,G_2)$.
The following standard two-block result characterises the best conditioning obtainable by separate block preconditioning; see, e.g., \citet[Sec.~3.1]{axelsson2001optimizing}.

\begin{theorem}
\label[theorem]{thm:product-lower-bound}
For every positive-definite block-diagonal matrix $G=\diag(G_1,G_2)$, it holds that
\begin{equation*}
    \operatorname{cond}
    \big(
        G^{-1/2}HG^{-1/2}
    \big)
    \geq
    \frac{1+\rho(H)}{1-\rho(H)},
\end{equation*}
with equality attained at $G=\diag(H_{11},H_{22})$. 
Thus, whitening the two diagonal blocks is optimal among product preconditioners, and even the optimal product condition number diverges as $\rho(H)\uparrow1$.
\end{theorem}

\begin{figure}[t!]
  \centering
  \includegraphics[width=\linewidth]{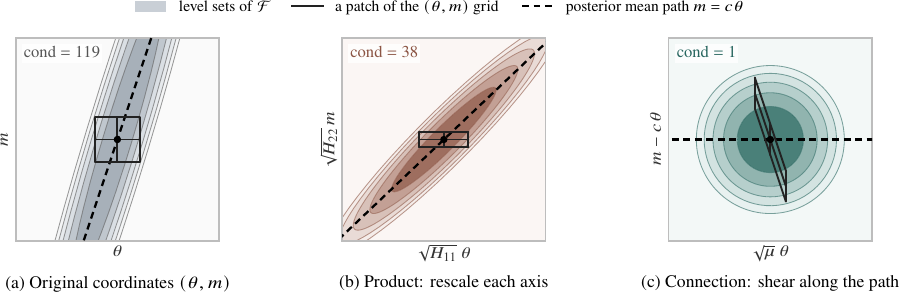}
  \caption{Level sets of $\Fcal(\theta,m)=\mu\theta^2/2+(m-c\theta)^2/2$, with $(c,\mu) = (3,1)$, drawn in the coordinates in which each metric is Euclidean.
(a) Original coordinates.
(b) The best product metric only rescales each axis, so the tilt along the posterior mean path remains.
(c) The connection metric measures the mean relative to the posterior mean, shearing the plane and removing the tilt.}
  \label{fig:rescale-vs-shear}
\end{figure}

To illustrate this result, we now return to the quadratic model introduced in \Cref{sec:exact-convergence}, where all of these quantities can be computed explicitly.
\begin{example}
\label[example]{ex:quadratic-conditioning}
Consider again \Cref{ex:quadratic}, with the latent distribution restricted to $q=N(m,1)$.
Then, up to an additive constant,
\begin{equation*}
    \Fcal(\theta,m)
    =
    \frac{\mu}{2}\theta^2
    +
    \frac12(m-c\theta)^2,
    \qquad
    H_c
    =
    \begin{pmatrix}
        c^2+\mu & -c\\
        -c & 1
    \end{pmatrix}.
\end{equation*}
The posterior connection is $B=c$, and with $M=\mu$ and $A=1$ the connection metric is $\mu\,\dd\theta^2+(\dd m-c\,\dd\theta)^2$, whose matrix is exactly the free-energy Hessian $H_c$.
The Hessian preconditioned by this metric is therefore $H_c^{-1/2}H_cH_c^{-1/2}=I$, with condition number one.
In contrast, \Cref{thm:product-lower-bound} gives
\begin{equation*}
    \inf_{G\text{ block diagonal}}
    \operatorname{cond}
    \left(
        G^{-1/2}H_cG^{-1/2}
    \right)
    =
    \frac{
        1+|c|/\sqrt{c^2+\mu}
    }{
        1-|c|/\sqrt{c^2+\mu}
    }
    \sim
    \frac{4c^2}{\mu}
    \qquad
    (|c|\to\infty).
\end{equation*}
For $c=3$ and $\mu=1$, the two condition numbers are $38$ and $1$; see \Cref{fig:rescale-vs-shear}.
As the posterior becomes more sensitive to the parameter, even the optimally preconditioned product geometry becomes arbitrarily ill conditioned.
Meanwhile, the posterior connection removes the coupling entirely.
\end{example}

This phenomenon is not specific to the Gaussian example; see \Cref{sec:local-schur} for further details.

\subsection{A Linear Inverse Problem}
\label{sec:linear-inverse-problem}
The same comparison can be made for the PDE-constrained inverse problem of \citet{glyndavies2025statistical}.
In that case, a statistical finite element discretisation of a linear elliptic PDE gives the model
\begin{alignat}{2}
    y&=Ox+r,
    \qquad
    &&r\sim N(0,R),
     \label{eq:statfem-model-0} \\ 
    Kx&=\theta+e,
    \qquad
    &&\theta\sim N(\theta_0,\Sigma), 
    \qquad e\sim N(0,Q),
    \label{eq:statfem-model}
\end{alignat}
where $x\in\R^{d}$ and $\theta\in\R^{d}$ are the finite element coefficients of the solution and of the unknown forcing, $K$ is the stiffness matrix, and $O\in\R^{d_y\times d}$ is the observation operator.
The parameter is now estimated via marginal maximum a posteriori (MAP) estimation, so that $\rho_\theta$ includes the prior.
For this model, the posterior is given by $\pi_\theta=N(m_\theta,C)$ with $m_\theta=C(K^\top Q^{-1}\theta+O^\top R^{-1}y)$ and $C=(K^\top Q^{-1}K+O^\top R^{-1}O)^{-1}$.
Restricting the latent distribution to $q=N(m,C)$, the free energy is quadratic with Hessian
\begin{equation*}
    H
    =
    \begin{pmatrix}
        Q^{-1}+\Sigma^{-1} & -Q^{-1}K\\
        -K^\top Q^{-1} & C^{-1}
    \end{pmatrix}.
\end{equation*}
To improve conditioning, \citet{glyndavies2025statistical} propose to use the preconditioner $G^{-1}$, where $G=\diag(H_{11},H_{22})$ is the block diagonal of this Hessian.
By \Cref{thm:product-lower-bound}, this is the optimal product preconditioner. 
It can, however, be improved upon using a connection metric.

For this model, the canonical posterior connection is given by the constant matrix $B=\nabla m=CK^\top Q^{-1}$.
Let $A=C$, and let $S=H_{11}-H_{12}H_{22}^{-1}H_{21}=\nabla^2f$ denote the Hessian of the marginal objective.
With these choices, one can show that the Hessian preconditioned by the connection metric has the same eigenvalues as $\diag(M^{-1}S,\Id)$.
Moreover, if $M=H_{11}$, then the eigenvalues of $M^{-1}S=H_{11}^{-1}S$ lie in $[1-\rho(H)^2,1]$, and the lower bound is attained; see \Cref{sec:local-schur}.
We thus have
\begin{equation}
    \underbrace{\frac{1+\rho(H)}{1-\rho(H)}}_{\text{product, }G=\diag(H_{11},H_{22})}
    \;\;>\;\;
    \underbrace{\frac{1}{1-\rho(H)^2}}_{\text{connection, }M=H_{11}}
    \;\;>\;\;
    \underbrace{\vphantom{\frac{1}{1}}1}_{\text{connection, }M=S=\nabla^2f}.
    \label{eq:statfem-conditioning}
\end{equation}
Thus, with $M=H_{11}$ fixed, adding the connection divides the condition number by $(1+\rho(H))^2<4$.
Meanwhile, replacing $M=H_{11}$ by $M=S$ removes the ill-conditioning entirely.
%
%In fact, this Hessian can be computed in closed form,   $S=\Sigma^{-1}+J^\top(R+JQJ^\top)^{-1}J$ with $J=OK^{-1}$.
%
%

These condition numbers admit a particularly simple expression when the prior and model-error covariances are proportional.
Suppose that $\Sigma=\tau Q$ for $\tau>0$ and that $d_y<d$.
Then 
$
H_{11}^{-1}S=(1+\tau)^{-1}\Id+\tfrac{\tau}{1+\tau}QJ^\top(R+JQJ^\top)^{-1}J,
$
where $J=OK^{-1}$ and the second term has rank at most $d_y$.
The smallest eigenvalue of $H_{11}^{-1}S$, namely $1-\rho(H)^2$, is therefore $(1+\tau)^{-1}$, from which it follows that
$
\rho(H)^2={\tau}/({1+\tau}).
$
Substituting this expression back into \eqref{eq:statfem-conditioning}, the three condition numbers become
\begin{equation}
    \big(\sqrt{1+\tau}+\sqrt{\tau}\big)^2
    \sim
    4\tau,
    \qquad
    1+\tau,
    \qquad
    1.
    \label{eq:statfem-tau}
\end{equation}
These numbers are independent of the mesh size, the stiffness matrix, the observation operator, and the noise level.
The variance ratio $\tau$ thus plays the role of $c^2/\mu$ in \Cref{ex:quadratic-conditioning}: the weaker the prior relative to the model error, the smaller the marginal curvature relative to the curvature in unobserved forcing directions, and the worse the best product geometry becomes.
For example, standard deviations in the ratio $4:1$ give $\tau=16$, 
in which case the condition numbers in \eqref{eq:statfem-tau} become approximately $66$, $17$, and $1$.
For comparison, \citet[Table 2]{glyndavies2025statistical} report product condition numbers between $65.0$ and $65.6$ over their five meshes.
A condition number of 1 reflects that, in this linear-Gaussian setting, the connection metric with $M=\nabla^2f$ and $A=C$ equals the joint Hessian, which amounts to Newton preconditioning.
By contrast, by \Cref{thm:product-lower-bound}, no product metric can eliminate the coupling.

This example is largely illustrative, since the marginal MAP estimator can be obtained in closed form.
A more challenging setting is the diffusivity problem of \citet{glyndavies2025statistical}.
In this case, the second equation in \eqref{eq:statfem-model-0} - \eqref{eq:statfem-model} becomes $K_\theta x=b+e$, where $b$ is a known forcing, $K_\theta=\e^\theta K$, and the scalar log-diffusivity has prior $\theta\sim N(\theta_0,\sigma_0^2)$.
The posterior in this model remains Gaussian, $\pi_\theta=N(m_\theta,C_\theta)$, but now with $m_\theta=C_\theta(K_\theta^\top Q^{-1}b+O^\top R^{-1}y)$ and $C_\theta=(K_\theta^\top Q^{-1}K_\theta+O^\top R^{-1}O)^{-1}$.
Thus, both the mean and covariance depend nonlinearly on $\theta$, and the joint problem is no longer quadratic.
A posterior connection is now given by
$
    B_\theta(x)
    =
    \partial_\theta m_\theta+\tfrac12(\partial_\theta C_\theta)C_\theta^{-1}(x-m_\theta)
    =
    C_\theta K_\theta^\top Q^{-1}
    \big(
        b-K_\theta(x+m_\theta)
    \big)
$; see \eqref{eq:main-gaussian-canonical}, here with $A=C_\theta$.

The limitations of product preconditioning can also be quantified in this setting, albeit not quite so explicitly.
Let $\thetaopt$ be a local minimiser of the marginal objective $f$ that satisfies $f''(\thetaopt)>0$, and let $H$ be the Hessian of the free energy at $(\thetaopt,\pi_{\thetaopt})$ in the coordinates $(\theta,z)$, where $z=(m,V)$ parameterises $q=N(m,V)$.
Holding the latent law fixed gives the complete-data information $I_{\mathrm c}=H_{\theta\theta}=\E_{\pi_{\thetaopt}}[\partial_\theta^2U(\thetaopt,X)]$.
Meanwhile, minimising over $z$ to obtain the marginal objective $f$, and then differentiating along the minimising mean and covariance as in \Cref{sec:local-schur}, gives the observed information $I_{\mathrm o}=f''(\thetaopt)=H_{\theta\theta}-H_{\theta z}H_{zz}^{-1}H_{z\theta}$.
The squared coupling is then given by
\[
    \rho(H)^2
    =
    \frac{H_{\theta z}H_{zz}^{-1}H_{z\theta}}{H_{\theta\theta}}
    =
    1-\frac{I_{\mathrm o}}{I_{\mathrm c}}.
\]
This is the so-called \emph{fraction of missing information}, which gives the local convergence factor of EM for marginal MAP estimation \citep{dempster1977maximum,meng1991using}.
By \Cref{thm:product-lower-bound}, the optimal product condition number is at least $(1-\rho(H)^2)^{-1}=I_{\mathrm c}/I_{\mathrm o}$.
Meanwhile, as shown in \Cref{app:diffusivity-missing-information}, $I_{\mathrm c}-I_{\mathrm o}=\Var_{\pi_{\thetaopt}}(s_{\thetaopt})\geq 2(d-d_y)$.
The optimal product condition number is therefore at least $1+2(d-d_y)/I_{\mathrm o}$.
For fixed $d_y$, this lower bound grows at least linearly with $d$ under mesh refinement, provided the observed information at the fitted optima remains uniformly bounded above.
By contrast, with the exact posterior connection above, \ConnPGD{} is unaffected by this coupling; we return to this example in \Cref{sec:diffusivity-estimation}.

\section{Numerical Experiments}
\label{sec:experiments}

We now present numerical experiments to illustrate the performance of \ConnPGD{} across a range of latent variable models.
We compare throughout to \sPGD{}, which corresponds to setting the connection to zero, and thus represents a natural baseline.
We also consider several other particle-based methods in \Cref{sec:cost-fidelity,sec:optimiser-sampler-sensitivity}.
Full experimental details and additional results are provided in \Cref{app:additional-experiments}.

\subsection{A Gaussian Illustration}
\label{sec:gaussian-illustration}
We begin by considering the Gaussian hierarchical model of \citet{kuntz2023particle}: $X_j\mid\theta\sim N(\theta,1)$ and $Y_j\mid X_j\sim N(X_j,1)$, independently for $j=1,\ldots,d$, with $d=100$.
In this case, the posterior is given by $\pi_\theta=N(m_\theta,I_d/2)$, with $m_\theta=(y+\theta\mathbf{1}_d)/2$.
The posterior connection is therefore $B^\star=\partial_\theta m_\theta=\mathbf{1}_d/2$, which shifts each particle by the parameter-induced change in the posterior mean.
Finally, the MMLE is given by $\smash{\thetaopt=\bar y=d^{-1}\sum_{j=1}^d y_j}$.
See \Cref{app:gaussian-illustration} for further details.

\subsubsection{Inference Lag}
We first investigate the inference lag associated with \sPGD{}, and show how this can be mitigated by \ConnPGD{}.
We generate data using $\theta=1$, and initialise all methods at $\theta_0=0$, with $N=32$ particles $X_0^1,\ldots,X_0^N\sim\pi_{\theta_0}$.
We then compare \sPGD{}, \ConnPGD{} with the exact connection, and \ConnPGD{} with a four-fold cross-fitted constant connection.
All methods use the parameter metric $M=d$, the latent mobility $A=0.05I_d$, and step size $h=0.5$ for both the parameter step and the ULA step.

\begin{figure}[!t]
    \centering
    \includegraphics[width=\linewidth]{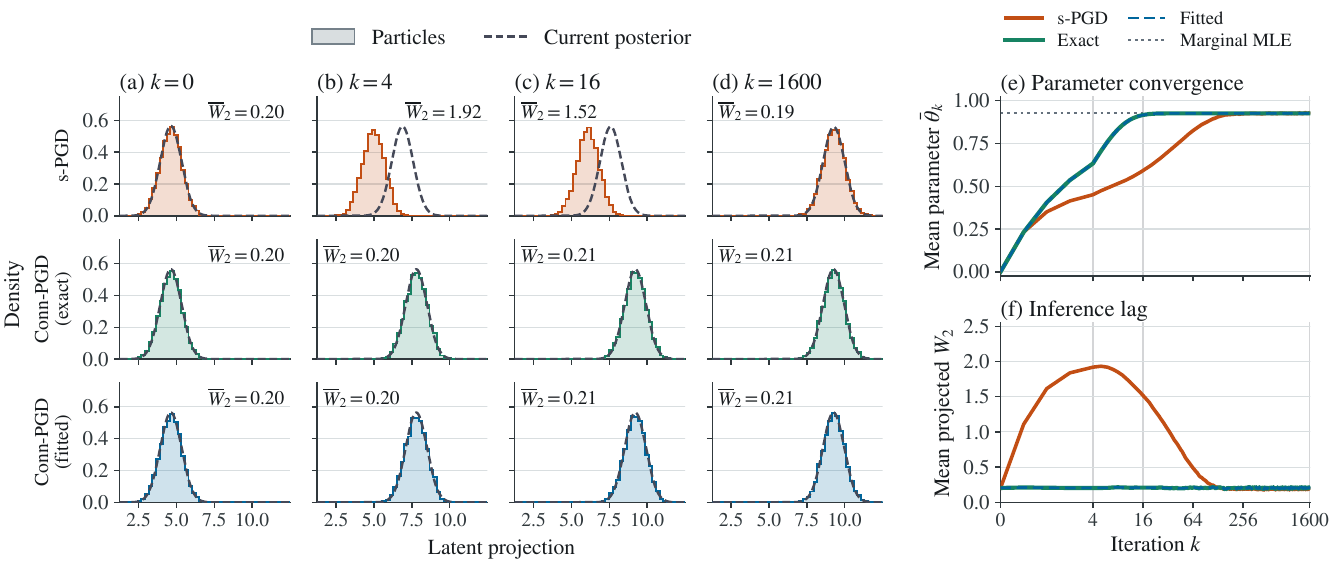}
    \caption{Posterior tracking in the Gaussian hierarchical model.
    Panels (a)--(d) show pooled particles and current posterior densities projected onto $\mathbf{1}_d/\sqrt d$.
    Panels (e) and (f) show the mean parameter and mean projected $W_2$ distance.}
    \label{fig:gaussian-illustration}
\end{figure}

The results are displayed in \Cref{fig:gaussian-illustration}.
Under \sPGD{} (orange), the particles trail behind the moving posterior: the $W_2$ distance to the current posterior rises from $0.20$ at initialisation to $1.92$ after four updates, and remains $0.27$ after $100$ updates.
Under \ConnPGD{} (green, blue), transport along the connection moves the particles with the posterior, so the $W_2$ distance stays close to its initial value of $0.20$.
This lag in the particle cloud also slows the convergence of \sPGD{} to the MMLE: after 16 updates the mean parameter is $0.917$ for both \ConnPGD{} variants and only $0.591$ for \sPGD{}, compared to an MMLE of $0.926$.
These \ConnPGD{} values are consistent with \Cref{cor:exact-translation-discrete}: for an exact posterior connection, the parameter update is simply gradient descent on the marginal objective.
In this case, each such step $\theta_{k+1}=\theta_k-hM^{-1}f'(\theta_k)=\theta_k-(h/2)(\theta_k-\thetaopt)$ multiplies the parameter error by $1-h/2=0.75$, predicting $\theta_{16}=\thetaopt(1-0.75^{16})\approx0.917$, as observed.

\subsubsection{Coupling}
We now consider the impact of the coupling on both \sPGD{} and \ConnPGD{}.
To isolate this effect, we vary the latent variance $\tau^2$ and the observation variance $\sigma^2$ while fixing $\tau^2+\sigma^2=2$, so that the marginal likelihood $f$ is unchanged.
In this case, writing $\rho^2=\sigma^2/2$, the posterior is given by $\pi_\theta=N(m_\theta,C)$, with $m_\theta=\rho^2\theta\mathbf{1}_d+(1-\rho^2)y$ and $C=(\tau^2\sigma^2/2)I_d$.
Meanwhile, the posterior connection is now $B^\star=\partial_\theta m_\theta=\rho^2\mathbf{1}_d$.
Thus, the stronger the coupling $\rho^2$, the further the posterior mean moves in response to a change in the parameter.
Finally, the observed information is given by $I_{\mathrm o}=d/2$, while the complete-data information is equal to $I_{\mathrm c}=d/\tau^2$.
The fraction of missing information is therefore $\rho^2=1-I_{\mathrm o}/I_{\mathrm c}=\sigma^2/2$.

We use the same data as the previous experiment, retaining also the step size $h=0.5$ and the particle count $N=32$.
For each configuration of $(\tau^2,\sigma^2)$, we initialise $\theta_0=0$ and draw the initial particles from the corresponding posterior.
We set $M=I_{\mathrm c}$ for \sPGD{} and $M=I_{\mathrm o}$ for \ConnPGD{}.
For these choices, the parameter updates reduce to $\theta_{k+1}=\theta_k+h(\bar x_k-\theta_k)$ for \sPGD{}, and $\theta_{k+1}=\theta_k+h(\thetaopt-\theta_k)$ for \ConnPGD{} with the exact posterior connection; see \Cref{app:gaussian-illustration}.
For both methods, we set the latent mobility to $A=0.1C$, where $C=(\tau^2\sigma^2/2)I_d$ is the posterior covariance.
In this case, each ULA step closes $5\%$ of the gap to the current posterior mean in expectation, at every coupling strength.
We then run both algorithms over a range of coupling strengths $\rho$, indexed by the best product condition number $\kappa=(1+\rho)/(1-\rho)$ of \Cref{thm:product-lower-bound}.

\begin{figure}[!t]
    \centering
    \includegraphics[width=\linewidth]{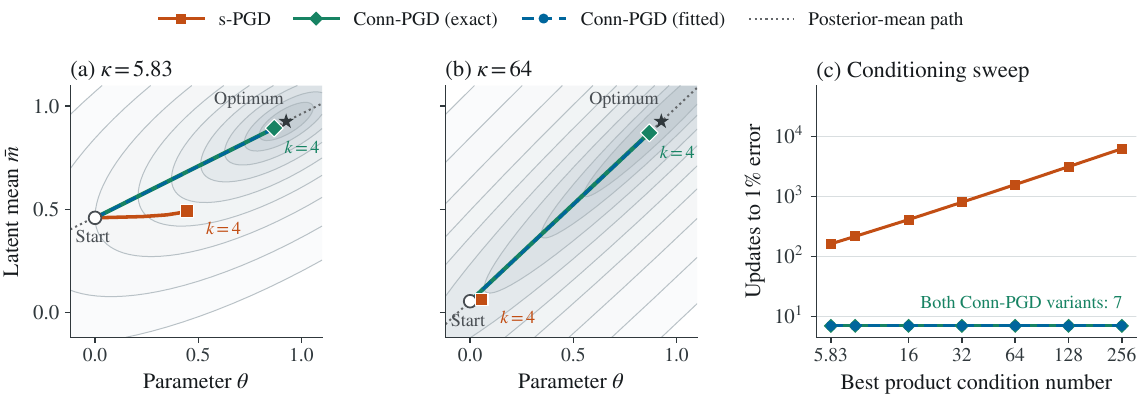}
    \caption{Effect of coupling strength in the Gaussian hierarchical model.
    Panels (a) and (b) show the first four mean updates on free-energy contours, with the posterior-mean path dotted.
    Panel (c) shows the number of updates required to reach $1\%$ of the initial error in the mean parameter, computed analytically for \sPGD{} and the exact connection, and from 128 runs for the fitted connection.}
    \label{fig:gaussian-conditioning}
\end{figure}

The results are shown in \Cref{fig:gaussian-conditioning}. 
Under \sPGD{}, stronger coupling slows convergence in two ways.
First, the \sPGD{} step is too short even at posterior equilibrium.
To see this, observe that the expected direction of each \sPGD{} step at equilibrium is $\E[\bar x_k-\theta_k]=(1-\rho^2)(\bar y-\theta_k)=(1-\rho^2)(\thetaopt-\theta_k)$, using the fact that $m_{\theta_k}=\rho^2\theta_k\mathbf{1}_d+(1-\rho^2)y$.
This compares to a \ConnPGD{} step direction of $(\thetaopt - \theta_k)$.
Thus, each \sPGD{} step is only a fraction $1-\rho^2$ of the \ConnPGD{} step, and multiplies the parameter error by $1-h(1-\rho^2)$.
This factor approaches one as $\rho\to1$, since the particles then lie increasingly close to the current parameter, causing the step to vanish.
Second, away from equilibrium, inference lag further shortens the step.
Indeed, each parameter update shifts the posterior mean by $\rho^2(\theta_{k+1}-\theta_k)\mathbf{1}_d$, while each ULA step closes only $5\%$ of the expected gap.
Thus, as $\theta_k\uparrow \thetaopt$, the particles trail below the current posterior mean.
Since \sPGD{} moves $\theta_k$ towards $\bar x_k$, which now lies below its equilibrium value, each step is smaller than it would be at equilibrium.
This effect grows with $\rho^2$, as the posterior then moves further with each update.

Under \ConnPGD{} with the exact connection, meanwhile, the corrected score used in each update is equal to the marginal score.
Thus, for $h=0.5$, the parameter error halves at every update, regardless of the value of the coupling $\rho$.
\ConnPGD{} therefore needs only $\lceil\log_2 100\rceil=7$ updates to reduce the parameter error to $1\%$ of its initial value for every $\kappa$, with both the exact and the fitted connection, whereas \sPGD{} needs $162$ at $\kappa=5.83$, rising to $6{,}214$ at $\kappa=256$.

\FloatBarrier

\subsection{Diffusivity Estimation}
\label{sec:diffusivity-estimation}
We next return to the diffusivity problem in \Cref{sec:linear-inverse-problem}.
We discretise the Poisson equation on $(0,1)$, with forcing $20\sin(4\pi x)$, linear finite elements with $d=65$ interior degrees of freedom on the coarsest mesh, a squared-exponential model-error kernel with covariance prefactor $3$ and length scale $0.02$, and the prior $N(1.5,0.75^2)$.
We generate $d_y=32$ equispaced point observations at $\theta=0$ on the coarsest mesh, with noise standard deviation $0.005$, and use the same observations on each mesh.
We use $N=32$ particles, $A=C_\theta$, parameter step $\eta$ and inference step $\delta$, initialised at $\theta=1.5$ with all particles at zero.
At the coarse-mesh marginal optimum, $I_{\mathrm c}\approx1518.79$ and $I_{\mathrm o}\approx1246.25$, so that $\rho^2\approx0.179$ and the best local product condition number is approximately $2.47$.

\begin{figure}[b!]
    \centering
    \includegraphics[width=\linewidth]{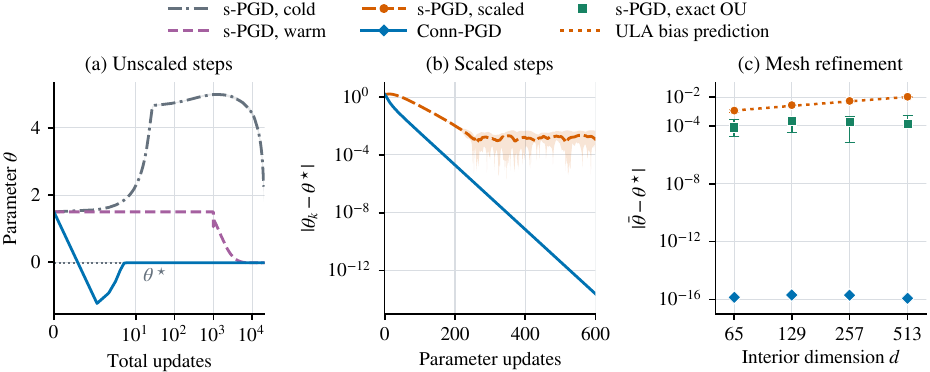}
\vspace{-5mm}
    \caption{Diffusivity estimation in the statistical finite element model adapted from \citet{glyndavies2025statistical}.
Panel (a) shows parameter trajectories with $M=1$ and $\eta=\delta=10^{-3}$, including $10^3$ preliminary particle updates with the parameter held fixed for the warm start.
Panel (b) shows parameter error $|\theta_k-\thetaopt|$ with $M=I_{\mathrm c}$ for \sPGD{} and $M=I_{\mathrm o}$ for \ConnPGD{}, both fixed at the optimum, and $\eta=\delta=0.05$.
In (a) and (b), lines are medians and bands are ranges over ten paired seeds.
Panel (c) shows the median absolute error of the time-averaged parameter over updates $2{,}001$--$8{,}000$ under mesh refinement, relative to the marginal optimum on each mesh.
The dotted line gives the leading-order bias magnitude predicted for \sPGD{} with unadjusted Langevin updates, green squares show \sPGD{} with an exact Gaussian transition, and bars give the range over five paired seeds.}
    \label{fig:statfem-diffusivity}
\vspace{-4mm}
\end{figure}

In \Cref{fig:statfem-diffusivity}(a), we use the unscaled metric $M=1$ and the step size $\eta=\delta=10^{-3}$ of \citet{glyndavies2025statistical}.
From a cold start, the median \sPGD{} trajectory first drifts to $\theta\approx5.00$, and none of the ten runs comes within $0.02$ of $\thetaopt$ in $20{,}000$ parameter updates.
With a warm start of $10^3$ particle updates, \sPGD{} still requires a median of $4{,}722.5$ further parameter updates to enter and remain within this tolerance through the end of the run.
On the other hand, \ConnPGD{} requires only $5$ parameter updates and no warm start, since its parameter update is gradient descent on $f$ regardless of the state of the particles.
In \Cref{fig:statfem-diffusivity}(b), we compare the methods using curvature-scaled parameter updates, with $M=I_{\mathrm c}$ for \sPGD{} and $M=I_{\mathrm o}$ for \ConnPGD{}.
Both step sizes are now increased to $\eta=\delta=0.05$.
With these choices, the median number of updates to enter and remain within the same tolerance is $181.5$ for \sPGD{} and $66$ for \ConnPGD{}.
With the same metric for both methods, the corresponding counts are $181.5$ and $81$ at $M=I_{\mathrm c}$, and $168.5$ and $66$ at $M=I_{\mathrm o}$.

The two schemes also differ in their long-run parameter error.
For a Gaussian target with $A=C_\theta$ and $0<\delta<2$, the unadjusted Langevin sampler has invariant law $N(m_\theta,C_\theta/(1-\delta/2))$.
The excess covariance relative to the true posterior $N(m_\theta,C_\theta)$ shifts the zero of the mean \sPGD{} score under the fixed-parameter invariant law below $\thetaopt$ by $\delta T_{\thetaopt}/(2I_{\mathrm o})+O(\delta^2)$ as $\delta\to0$ at fixed $d$, where $T_\theta=\tr(K_\theta^\top Q^{-1}K_\theta C_\theta)$.
In \Cref{fig:statfem-diffusivity}(c), consistent with this prediction, the median absolute error of the time-averaged \sPGD{} parameter increases from $0.00116$ at $d=65$ to $0.0105$ at $d=513$, while the best local product condition number increases from $2.47$ to $5.60$.
Using an exact Gaussian transition reduces the corresponding \sPGD{} errors to $7.91\times10^{-5}$ and $1.33\times10^{-4}$.
\ConnPGD{}, meanwhile, which uses the exact marginal score for any particle configuration, reaches the same tolerance in $66$ updates on every mesh, with absolute errors of the time-averaged parameter below $10^{-15}$.

\subsection{Performance Across Latent Variable Models}
\label{sec:broad-experiments}

We next compare \ConnPGD{} and \sPGD{} across a broader collection of latent variable models.
Our benchmark comprises 13 tasks, spanning Gaussian, logistic, factor, random-effects, regression, and neural models, with between one and five parameters, and between three and 1,320 latent coordinates.
Full details are provided in \Cref{tab:broad-models} in \Cref{app:broad-experiment-details}.
For each task, we fit the connection coefficients from the particles.
\ConnPGD{} and \sPGD{} use the same data, initial particles and parameter metric, and run for $K=500$ updates with $N=32$ particles and one unadjusted Langevin step at the new parameter per update.
We tune each method's parameter and latent step sizes on ten development runs, and evaluate on 20 separate paired runs.

\begin{figure}[t!]
    \centering
    \includegraphics[width=\linewidth]{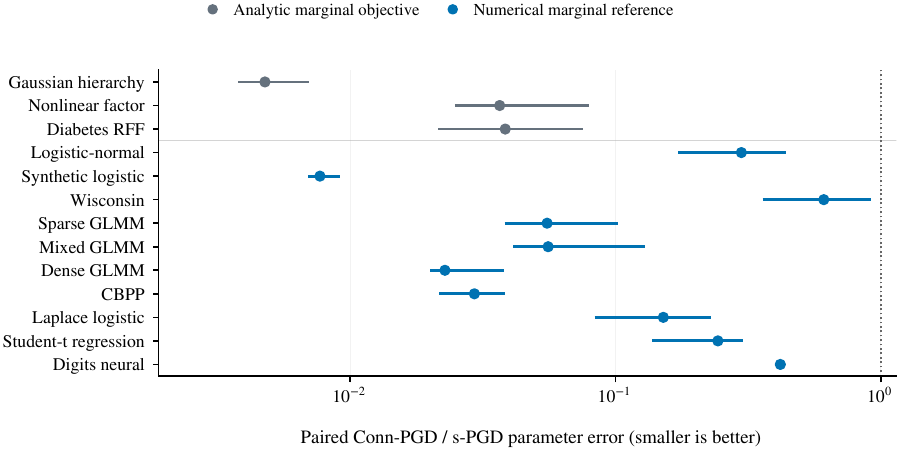}
    \caption{Comparison of \ConnPGD{} and \sPGD{} across 13 latent variable tasks.
Points show median paired error ratios and bars show pointwise $95\%$ paired-bootstrap intervals over 20 paired runs.
Values below one favour \ConnPGD{}.}
    \label{fig:restored-broad}
\end{figure}

The results are shown in \Cref{fig:restored-broad}; see also \Cref{tab:broad-absolute} in \Cref{app:broad-experiment-details}.
In all tasks, the median paired error ratio between \ConnPGD{} and \sPGD{} lies below one, as does the corresponding  pointwise $95\%$ interval.
\ConnPGD{} has lower error in all 20 paired runs on 11 out of 13 tasks, in 18 runs on logistic--normal, and in 14 runs on Wisconsin.
The smallest median paired ratios occur in the Gaussian hierarchy and synthetic logistic regression, at $0.00478$ and $0.00770$, respectively.
The median paired ratios range from $0.0228$ to $0.0558$ across the three synthetic GLMMs, with a ratio of $0.0294$ for CBPP.

\subsection{Accuracy at Matched Computational Cost}
\label{sec:cost-fidelity}

We next compare the computational efficiency of \ConnPGD{} with several other particle-based methods by evaluating their performance at matched computational cost.
We consider \sPGD{}, PGD, particle marginal gradient descent \citep[PMGD;][]{kuntz2023particle}, momentum particle descent \citep[MPD;][]{lim2024momentum}, stochastic optimisation using Langevin sampling \citep[SOUL;][]{debortoli2021efficient}, and the interacting particle Langevin algorithm \citep[IPLA;][]{akyildiz2025interacting}.

We focus on three examples from the benchmark above: the dense synthetic binomial random-intercept generalised linear mixed model (GLMM), the CBPP cattle-disease model, and a logistic--normal model.
We use $32$ particles for all particle-based methods (one persistent chain for SOUL), and the same initialisation, parameter scaling, and latent mobility for all methods.
Each method is tuned on development runs with a budget of one process CPU second, before being evaluated on 20 separate paired runs with these settings held fixed.
We compare parameter accuracy over ten seconds of process CPU time; this time accounts for initialisation, preconditioning, connection fitting, and posterior-inference updates.
Full experimental details are provided in \Cref{app:cost-experiment-details}.

\begin{figure}[t]
\vspace{-5mm}
    \centering
    \includegraphics[width=\linewidth]{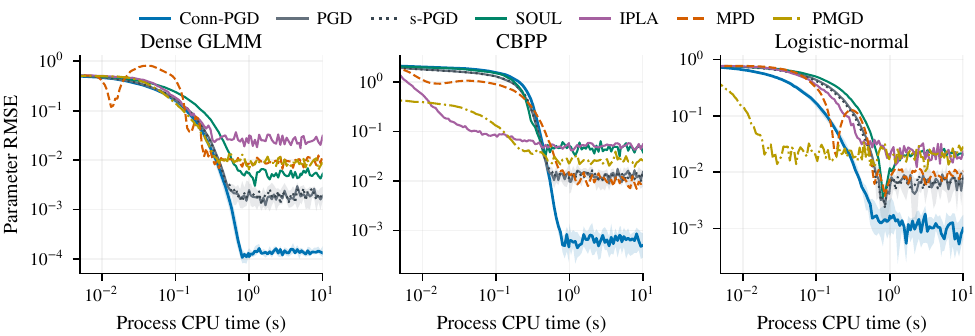}
    \caption{Parameter RMSE against process CPU time for the dense GLMM, CBPP, and logistic--normal models.
Particle methods use 32 particles, and SOUL uses one persistent chain.
Curves show medians over 20 paired runs, and shaded regions show interquartile ranges for cross-fitted \ConnPGD{} and \PGD{}.}
    \label{fig:competitive-wallclock}
\vspace{-5mm}
\end{figure}

The results are shown in \Cref{fig:competitive-wallclock}; see also \Cref{tab:ten-second-all} in \Cref{app:computational-cost-sensitivity}.
At one, five and ten process CPU seconds, \ConnPGD{} has the lowest median parameter RMSE among all of the considered methods, for all three of the considered models.
In fact, the same is true for the other models from the benchmark in \Cref{sec:broad-experiments}; see \Cref{fig:matched-cost-additional} and \Cref{tab:ten-second-all} in \Cref{app:computational-cost-sensitivity}.
Moreover, these results are generally robust to both the particular choice of fitting method (see \Cref{fig:fitting-robustness} in \Cref{app:fitting-robustness}) and the number of particles used (see \Cref{fig:particle-counts} in \Cref{app:particle-number}). 

\subsection{Comparison Across Optimisers, Samplers, and Problem Settings}
\label{sec:optimiser-sampler-sensitivity}

Finally, we compare \ConnPGD{} against a number of product-space alternatives that vary the optimiser and sampler \citep[see, e.g.,][]{zhang2026particle}, now in a more controlled setting.
In particular, we generate synthetic data from four observation models: binary logistic, Gaussian, negative-binomial and probit, each with 48 groups.
We then vary the CPU budget, particle count, latent condition number and number of observations per group.
We tune each method separately for each observation model and setting at the corresponding CPU budget; see \Cref{app:optimiser-sampler-models} for full details.

\begin{figure}[t!]
\vspace{-3mm}
    \centering
    \includegraphics[width=\linewidth]{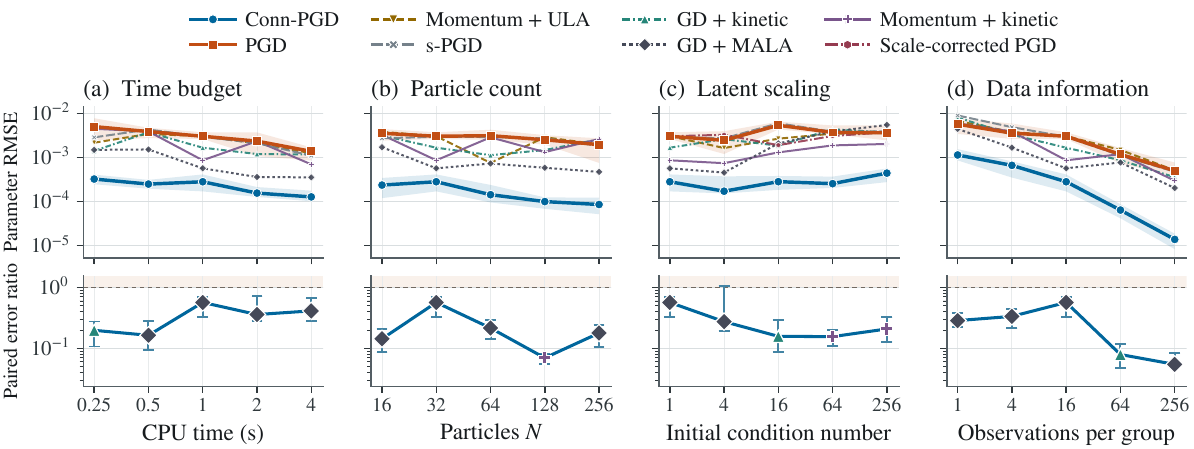}
    \caption{Comparison across different optimisers and samplers for a binary logistic random-effects model.
The upper panels show median parameter RMSE at matched process CPU time, with interquartile bands for \ConnPGD{} and \PGD{}.
The lower panels show median paired RMSE ratios to the product method selected on validation runs, with pointwise $95\%$ bootstrap intervals over 20 paired test runs.
Marker shape identifies the selected product method.}
    \label{fig:regime-logistic}
\vspace{-3mm}
\end{figure}

\Cref{fig:regime-logistic} shows the results for the logistic model.
The median paired RMSE ratio to the optimal product method is below one at all 20 plotted points for the logistic model, and at all 60 across the Gaussian, negative-binomial and probit models; see \Cref{fig:optimiser-sampler-models} in \Cref{app:optimiser-sampler-models}.
Meanwhile, the pointwise $95\%$ bootstrap intervals lie wholly below one at 19 of 20 and 58 of 60 configurations, respectively.
Thus, across all of the considered settings, \ConnPGD{} is preferable to every product-space competitor.

It is worth noting that, in principle, \ConnPGD{} could also be applied with alternative samplers or optimisers.
Indeed, the connection enters only through the corrected score and the transport step, so it can be combined with, e.g., momentum or kinetic Langevin updates.
In this sense, the comparison above was deliberately unfavourable to \ConnPGD{}: it uses only a gradient step and a single unadjusted Langevin step, while its competitor at each setting is the best of several product methods, including those using momentum, kinetic Langevin dynamics, or Metropolis-adjusted steps.
%
%We leave this extension to future work.

\section{Discussion}
\label{sec:discussion}

We have developed a geometric framework for parameter learning and posterior inference in maximum marginal likelihood estimation.
The resulting algorithm, \ConnPGD{}, uses posterior connections to correct the standard parameter update and to transport the latent particles with the moving latent posterior.
Whenever these connections are exact, the corrected score equals the marginal score at every latent state, and the latent distribution remains in the posterior family when initialised at posterior equilibrium.
Under a P\L{} condition on the marginal objective and an LSI for the posterior, exact posterior connections decouple the two convergence rates, so that the parameter converges at the marginal rate, regardless of the posterior relaxation rate.
More generally, the bias in the corrected score is controlled by the connection error multiplied by the posterior disequilibrium, which yields population convergence rates that degrade smoothly as the connection becomes less accurate.
Empirically, \ConnPGD{} achieves lower parameter error than existing particle methods at matched computational cost, across a range of models and problem settings.

There are, nonetheless, several remaining limitations.
First, our guarantees rely on assumptions that need not hold for general latent variable models.
For instance, our main population convergence bounds use marginal P\L{} and posterior logarithmic Sobolev inequalities, while our uniform finite-particle and discretisation results use two-sided curvature bounds on the translated potential.
Meanwhile, guarantees for fitted connections would require control of estimation error, particle dependence, and numerical approximation.
Finally, our framework is currently most effective when posterior motion can be represented accurately at modest computational cost, using analytic, local, or fitted connections.
A natural direction for future work is therefore the development of more scalable fitted connections for higher-dimensional parameter spaces.

\section*{Acknowledgements}
We thank Alex Glyn-Davies for kindly sharing their code for the statFEM example.

\begingroup
\interlinepenalty=10000
\bibliography{references}

@inproceedings{axelsson2001optimizing,
  author    = {Axelsson, Owe and Kaporin, Igor},
  title     = {Optimizing Two-Level Preconditionings for the Conjugate Gradient Method},
  booktitle = {Large-Scale Scientific Computing},
  editor    = {Margenov, Svetozar and Wa{\'s}niewski, Jerzy and Yalamov, Plamen},
  series    = {Lecture Notes in Computer Science},
  volume    = {2179},
  pages     = {3--21},
  publisher = {Springer},
  year      = {2001},
  doi       = {10.1007/3-540-45346-6_1}
}

@article{wei1990monte,
    author = {Wei, Greg C. G. and Tanner, Martin A.},
    title = {A {Monte Carlo} Implementation of the {EM} Algorithm and the Poor Man's Data Augmentation Algorithms},
    journal = {Journal of the American Statistical Association},
    year = {1990},
    volume = {85},
    number = {411},
    pages = {699--704},
    doi = {10.1080/01621459.1990.10474930}
}

@article{delyon1999convergence,
    author = {Delyon, Bernard and Lavielle, Marc and Moulines, Eric},
    title = {Convergence of a Stochastic Approximation Version of the {EM} Algorithm},
    journal = {The Annals of Statistics},
    year = {1999},
    volume = {27},
    number = {1},
    pages = {94--128},
    doi = {10.1214/aos/1018031103}
}

@article{akyildiz2025interacting,
  author  = {Akyildiz, {\"O}. Deniz and Crucinio, Francesca Romana and Girolami, Mark and Johnston, Tim and Sabanis, Sotirios},
  title   = {Interacting Particle {Langevin} Algorithm for Maximum Marginal Likelihood Estimation},
  journal = {ESAIM: Probability and Statistics},
  volume  = {29},
  pages   = {243--280},
  year    = {2025}
}

@article{akyildiz2026multiscale,
  author  = {Akyildiz, {\"O}. Deniz and Ottobre, Michela and Souttar, Iain},
  title   = {A Multiscale Perspective on Maximum Marginal Likelihood Estimation},
  journal = {Bernoulli},
  year    = {2026},
  note    = {To appear; arXiv:2406.04187}
}

@book{ambrosio2008gradient,
  author    = {Ambrosio, Luigi and Gigli, Nicola and Savar\'{e}, Giuseppe},
  title     = {Gradient Flows in Metric Spaces and in the Space of Probability Measures},
  edition   = {Second},
  publisher = {Birkh\"auser},
  year      = {2008}
}

@book{bakry2014analysis,
  author    = {Bakry, Dominique and Gentil, Ivan and Ledoux, Michel},
  title     = {Analysis and Geometry of Markov Diffusion Operators},
  series    = {Grundlehren der mathematischen Wissenschaften},
  volume    = {348},
  publisher = {Springer},
  year      = {2014}
}

@article{brascamp1976extensions,
  author  = {Brascamp, Herm Jan and Lieb, Elliott H.},
  title   = {On Extensions of the {Brunn}--{Minkowski} and {Pr{\'e}kopa}--{Leindler} Theorems, Including Inequalities for Log Concave Functions, and with an Application to the Diffusion Equation},
  journal = {Journal of Functional Analysis},
  volume  = {22},
  number  = {4},
  pages   = {366--389},
  year    = {1976}
}

@article{bates2015fitting,
  title={Fitting Linear Mixed-Effects Models Using {lme4}},
  author={Bates, Douglas and M{\"a}chler, Martin and Bolker, Ben and Walker, Steve},
  journal={Journal of Statistical Software},
  volume={67},
  number={1},
  pages={1--48},
  year={2015}
}

@article{cappe2009online,
  author  = {Capp\'{e}, Olivier and Moulines, Eric},
  title   = {On-Line Expectation--Maximization Algorithm for Latent Data Models},
  journal = {Journal of the Royal Statistical Society: Series B (Statistical Methodology)},
  volume  = {71},
  number  = {3},
  pages   = {593--613},
  year    = {2009}
}

@article{caprio2025error,
  author  = {Caprio, Rocco and Kuntz, Juan and Power, Samuel and Johansen, Adam M.},
  title   = {Error Bounds for Particle Gradient Descent, and Extensions of the Log-{Sobolev} and {Talagrand} Inequalities},
  journal = {Journal of Machine Learning Research},
  volume  = {26},
  number  = {103},
  pages   = {1--38},
  year    = {2025}
}

@article{caprio2025fast,
  author  = {Caprio, Rocco and Johansen, Adam M.},
  title   = {Fast Convergence of the Expectation-Maximization Algorithm under a Logarithmic {Sobolev} Inequality},
  journal = {Biometrika},
  volume  = {112},
  number  = {4},
  pages   = {asaf061},
  year    = {2025}
}

@article{cranganore2026counterdiabatic,
  author  = {Cranganore, Sandeep Suresh and Lehner, Sebastian and Brandstetter, Johannes and Welling, Max},
  title   = {Stochastic Counterdiabatic Driving via Biorthogonal {Liouvillian} Eigenmodes},
  journal = {arXiv preprint arXiv:2607.24393},
  year    = {2026}
}

@article{crucinio2025mirror,
  author  = {Crucinio, Francesca Romana},
  title   = {A Mirror Descent Approach to Maximum Likelihood Estimation in Latent Variable Models},
  journal = {Journal of Computational and Graphical Statistics},
  year    = {2026},
  doi     = {10.1080/10618600.2025.2587614},
  volume    = {35},
  number    = {3},
  pages     = {1026--1035}
}

@article{debortoli2021efficient,
  author  = {De Bortoli, Valentin and Durmus, Alain and Pereyra, Marcelo and Vidal, Ana F.},
  title   = {Efficient Stochastic Optimisation by Unadjusted {Langevin} {Monte Carlo}: Application to Maximum Marginal Likelihood and Empirical {Bayesian} Estimation},
  journal = {Statistics and Computing},
  volume  = {31},
  number  = {3},
  pages   = {29},
  year    = {2021}
}

@article{dellaportas2012control,
  author  = {Dellaportas, Petros and Kontoyiannis, Ioannis},
  title   = {Control Variates for Estimation Based on Reversible {Markov} Chain {Monte Carlo} Samplers},
  journal = {Journal of the Royal Statistical Society: Series B (Statistical Methodology)},
  volume  = {74},
  number  = {1},
  pages   = {133--161},
  year    = {2012}
}

@article{dempster1977maximum,
  author  = {Dempster, Arthur P. and Laird, Nan M. and Rubin, Donald B.},
  title   = {Maximum Likelihood from Incomplete Data via the {EM} Algorithm},
  journal = {Journal of the Royal Statistical Society: Series B (Methodological)},
  volume  = {39},
  number  = {1},
  pages   = {1--22},
  year    = {1977}
}

@article{efron2004least,
  title={Least Angle Regression},
  author={Efron, Bradley and Hastie, Trevor and Johnstone, Iain and Tibshirani, Robert},
  journal={The Annals of Statistics},
  volume={32},
  number={2},
  pages={407--499},
  year={2004}
}

@inproceedings{figurnov2018implicit,
  author  = {Figurnov, Mikhail and Mohamed, Shakir and Mnih, Andriy},
  title   = {Implicit Reparameterization Gradients},
  booktitle = {Advances in Neural Information Processing Systems},
  volume    = {31},
  year      = {2018}
}

@article{fort2003convergence,
  author  = {Fort, Gersende and Moulines, Eric},
  title   = {Convergence of the {Monte Carlo} Expectation Maximization for Curved Exponential Families},
  journal = {The Annals of Statistics},
  volume  = {31},
  number  = {4},
  pages   = {1220--1259},
  year    = {2003}
}

@inproceedings{jankowiak2018pathwise,
  author    = {Jankowiak, Martin and Obermeyer, Fritz},
  title     = {Pathwise Derivatives Beyond the Reparameterization Trick},
  booktitle = {Proceedings of the 35th International Conference on Machine Learning},
  volume    = {80},
  pages     = {2235--2244},
  year      = {2018},
  publisher = {PMLR}
}

@article{kuhn2004coupling,
  author  = {Kuhn, Estelle and Lavielle, Marc},
  title   = {Coupling a Stochastic Approximation Version of {EM} with an {MCMC} Procedure},
  journal = {ESAIM: Probability and Statistics},
  volume  = {8},
  pages   = {115--131},
  year    = {2004}
}

@inproceedings{kuntz2023particle,
  author    = {Kuntz, Juan and Lim, Jen Ning and Johansen, Adam M.},
  title     = {Particle Algorithms for Maximum Likelihood Training of Latent Variable Models},
  booktitle = {Proceedings of the 26th International Conference on Artificial Intelligence and Statistics},
  volume    = {206},
  pages     = {5134--5180},
  year      = {2023},
  publisher = {PMLR}
}

@inproceedings{lim2024momentum,
  author    = {Lim, Jen Ning and Kuntz, Juan and Power, Samuel and Johansen, Adam M.},
  title     = {Momentum Particle Maximum Likelihood},
  booktitle = {Proceedings of the 41st International Conference on Machine Learning},
  volume    = {235},
  pages     = {29816--29871},
  year      = {2024},
  publisher = {PMLR}
}

@inproceedings{liu2016stein,
  author    = {Liu, Qiang and Wang, Dilin},
  title     = {Stein Variational Gradient Descent: A General Purpose {Bayesian} Inference Algorithm},
  booktitle = {Advances in Neural Information Processing Systems},
  volume    = {29},
  year      = {2016}
}

@article{meng1991using,
  author  = {Meng, Xiao-Li and Rubin, Donald B.},
  title   = {Using {EM} to Obtain Asymptotic Variance--Covariance Matrices: The {SEM} Algorithm},
  journal = {Journal of the American Statistical Association},
  volume  = {86},
  number  = {416},
  pages   = {899--909},
  year    = {1991}
}

@incollection{neal1998view,
  author    = {Neal, Radford M. and Hinton, Geoffrey E.},
  title     = {A View of the {EM} Algorithm that Justifies Incremental, Sparse, and Other Variants},
  booktitle = {Learning in Graphical Models},
  editor    = {Jordan, Michael I.},
  pages     = {355--368},
  publisher = {Kluwer Academic Publishers},
  year      = {1998}
}

@article{oates2017control,
  author  = {Oates, Chris J. and Girolami, Mark and Chopin, Nicolas},
  title   = {Control Functionals for {Monte Carlo} Integration},
  journal = {Journal of the Royal Statistical Society: Series B (Statistical Methodology)},
  volume  = {79},
  number  = {3},
  pages   = {695--718},
  year    = {2017}
}

@article{otto2000generalization,
  title={Generalization of an Inequality by {Talagrand} and Links with the Logarithmic {Sobolev} Inequality},
  author={Otto, Felix and Villani, C{\'e}dric},
  journal={Journal of Functional Analysis},
  volume={173},
  number={2},
  pages={361--400},
  year={2000}
}

@article{otto2001geometry,
  author  = {Otto, Felix},
  title   = {The Geometry of Dissipative Evolution Equations: The Porous Medium Equation},
  journal = {Communications in Partial Differential Equations},
  volume  = {26},
  number  = {1--2},
  pages   = {101--174},
  year    = {2001}
}

@article{nusken2024stein,
  author  = {N{\"u}sken, Nikolas},
  title   = {Stein Transport for {Bayesian} Inference},
  journal = {arXiv preprint arXiv:2409.01464},
  year    = {2024}
}

@inproceedings{sharrock2024tuning,
  author    = {Sharrock, Louis and Dodd, Daniel and Nemeth, Christopher},
  title     = {Tuning-Free Maximum Likelihood Training of Latent Variable Models via Coin Betting},
  booktitle = {Proceedings of the 27th International Conference on Artificial Intelligence and Statistics},
  volume    = {238},
  pages     = {1810--1818},
  year      = {2024},
  publisher = {PMLR}
}

@article{south2023regularized,
  author  = {South, Leah F. and Oates, Chris J. and Mira, Antonietta and Drovandi, Christopher C.},
  title   = {Regularized Zero-Variance Control Variates},
  journal = {Bayesian Analysis},
  volume  = {18},
  number  = {3},
  pages   = {865--888},
  year    = {2023}
}

@article{vaikuntanathan2008escorted,
  author  = {Vaikuntanathan, Suriyanarayanan and Jarzynski, Christopher},
  title   = {Escorted Free Energy Simulations: Improving Convergence by Reducing Dissipation},
  journal = {Physical Review Letters},
  volume  = {100},
  pages   = {190601},
  year    = {2008},
  number    = {19}
}

@article{wolberg1990multisurface,
  title={Multisurface Method of Pattern Separation for Medical Diagnosis Applied to Breast Cytology},
  author={Wolberg, William H. and Mangasarian, Olvi L.},
  journal={Proceedings of the National Academy of Sciences},
  volume={87},
  number={23},
  pages={9193--9196},
  year={1990}
}

@book{bishop2006pattern,
    author = {Bishop, Christopher M.},
    title = {Pattern Recognition and Machine Learning},
    series = {Information Science and Statistics},
    publisher = {Springer},
    address = {New York},
    year = {2006}
}

@article{bollen2002latent,
    author = {Bollen, Kenneth A.},
    title = {Latent Variables in Psychology and the Social Sciences},
    journal = {Annual Review of Psychology},
    volume = {53},
    pages = {605--634},
    year = {2002},
    doi = {10.1146/annurev.psych.53.100901.135239}
}

@article{reich2011dynamical,
  author = {Reich, Sebastian},
  title = {A dynamical systems framework for intermittent data assimilation},
  journal = {BIT Numerical Mathematics},
  volume = {51},
  number = {1},
  pages = {235--249},
  year = {2011},
  doi = {10.1007/s10543-010-0302-4}
}

@inproceedings{maurais2024sampling,
  author = {Maurais, Aimee and Marzouk, Youssef},
  title = {Sampling in Unit Time with Kernel {Fisher--Rao} Flow},
  booktitle = {Proceedings of the 41st International Conference on Machine Learning},
  volume = {235},
  pages = {35138--35162},
  publisher = {PMLR},
  year = {2024}
}

@article{patra2017shortcuts,
  author = {Patra, Ayoti and Jarzynski, Christopher},
  title = {Shortcuts to adiabaticity using flow fields},
  journal = {New Journal of Physics},
  volume = {19},
  pages = {125009},
  year = {2017},
  doi = {10.1088/1367-2630/aa924c},
  number    = {12}
}

@article{roberts1996exponential,
    author = {Roberts, Gareth O. and Tweedie, Richard L.},
    title = {Exponential Convergence of {Langevin} Distributions and Their Discrete Approximations},
    journal = {Bernoulli},
    volume = {2},
    number = {4},
    pages = {341--363},
    year = {1996},
    doi = {10.2307/3318418}
}

@incollection{neal2011mcmc,
    author = {Neal, Radford M.},
    title = {{MCMC} Using {Hamiltonian} Dynamics},
    booktitle = {Handbook of Markov Chain Monte Carlo},
    editor = {Brooks, Steve and Gelman, Andrew and Jones, Galin L. and Meng, Xiao-Li},
    pages = {113--162},
    publisher = {Chapman and Hall/CRC},
    year = {2011}
}

@article{christensen2012latent,
    author = {Christensen, William F. and Sain, Stephan R.},
    title = {Latent Variable Modeling for Integrating Output from Multiple Climate Models},
    journal = {Mathematical Geosciences},
    volume = {44},
    number = {4},
    pages = {395--410},
    year = {2012},
    doi = {10.1007/s11004-011-9321-1}
}

@article{zhang2026particle,
  author  = {Zhang, Jiechen Jackie and Akyildiz, {\"O}. Deniz},
  title   = {Particle-Based Generalised Stochastic Optimisation},
  journal = {arXiv preprint arXiv:2608.02844},
  year    = {2026}
}

@inproceedings{corderoencinar2025proximal,
  title     = {Proximal Interacting Particle {Langevin} Algorithms},
  author    = {Cordero Encinar, Paula and Crucinio, Francesca Romana and Akyildiz, {\"O}. Deniz},
  booktitle = {Proceedings of the 41st Conference on Uncertainty in Artificial Intelligence},
  volume    = {286},
  pages     = {1220--1265},
  year      = {2025},
  publisher = {PMLR}
}

@inproceedings{cuin2025jala,
  title     = {Learning Latent Variable Models via {Jarzynski}-adjusted {Langevin} Algorithm},
  author    = {Cuin, James and Carbone, Davide and Akyildiz, {\"O}. Deniz},
  booktitle = {Advances in Neural Information Processing Systems},
  volume    = {38},
  year      = {2025},
  doi       = {10.52202/085713-3563},
  pages     = {106837--106876}
}

@article{glyndavies2025statistical,
  title   = {Statistical Finite Elements via Interacting Particle {Langevin} Dynamics},
  author  = {Glyn-Davies, Alex and Duffin, Connor and Kazlauskaite, Ieva and Girolami, Mark and Akyildiz, {\"O}. Deniz},
  journal = {SIAM/ASA Journal on Uncertainty Quantification},
  volume  = {13},
  number  = {3},
  pages   = {1200--1227},
  year    = {2025},
  doi     = {10.1137/24M1693593}
}
\endgroup

\clearpage
\appendix

\AtEndEnvironment{proof}{\vspace{-0.9\baselineskip}}
\patchcmd{\section}{-0.24in}{-0.2in}{}{}
\patchcmd{\subsection}{-0.20in}{-0.10in}{}{}

\renewcommand{\proselabel}[1]{\par\addvspace{\medskipamount}\noindent\emph{#1}\ }

\section{Proofs for \texorpdfstring{\Cref{sec:geometry}}{Sec. 3}}
\label[appendix]{app:geometry-proofs}

\begin{proof}[Proof of \Cref{thm:connected-flow}]
For a parameter velocity $a$ and a latent velocity $v$, the continuity equation and integration by parts yield $\smash{D\Fcal(\theta,q)[a,v]=-\E_q[s_\theta]^\top a+\E_q[\xi_{\theta,q}^\top v]}$.
The negative gradient $\smash{(\dot\theta,u)}$ thus satisfies $\smash{g^B_{(\theta,q)}((\dot\theta,u),(a,v))=\E_q[s_\theta]^\top a-\E_q[\xi_{\theta,q}^\top v]}$ for all admissible $(a,v)$.
Taking $a=0$ yields $\E_q[e^\top A^{-1}v]=0$ for every $v\in\mathsf T_{q,A}$, where $e=u-B_\theta\dot\theta+A\xi_{\theta,q}$.
Since $u-B_\theta\dot\theta$ and $A\xi_{\theta,q}$ lie in $\mathsf T_{q,A}$, we may take $v=e$, giving $\E_q[e^\top A^{-1}e]=0$.
It follows that, $q$-almost everywhere,
\begin{equation}
    u=B_\theta\dot\theta-A\xi_{\theta,q}.
    \label{eq:connected-velocity-proof}
\end{equation}
Substituting this into the continuity equation gives the latent equation in \eqref{eq:connected-theta-q}.
Suppose instead we take $v=B_\theta a$.
Then the latent term in the metric vanishes, leaving $\smash{\dot\theta^\top Ma=\E_q[s_\theta-B_\theta^\top\xi_{\theta,q}]^\top a}$.
Since $a$ is arbitrary, this gives the parameter equation $\smash{\dot\theta=M^{-1}\E_q[s_\theta-B_\theta^\top\xi_{\theta,q}]}$.
Finally, taking $(a,v)=(\dot\theta_t,u_t)$ and using \eqref{eq:connected-velocity-proof} gives
\begin{align*}
    \frac{\dd}{\dd t}\Fcal(\theta_t,q_t)
    &=-g^B_{(\theta_t,q_t)}((\dot\theta_t,u_t),(\dot\theta_t,u_t))
     =-\|\dot\theta_t\|_M^2-I_A(q_t\|\pi_{\theta_t}). \qedhere
\end{align*}
\end{proof}

\begin{proof}[Proof of \Cref{prop:pointwise}]
Since $\partial_{\theta_j}\log\pi_\theta=s_{\theta,j}-\bars_{\theta,j}$, dividing \eqref{eq:posterior-connection} by $\pi_\theta>0$ gives
$\smash{s_{\theta,j}-\bars_{\theta,j}=-\nabla_x\cdot B_{\theta,j}-B_{\theta,j}^\top\nabla_x\log\pi_\theta}$
for each $j$.
Since $\smash{r_\theta=\nabla_x\log\pi_\theta}$, rearrangement gives $s_{\theta,j}+B_{\theta,j}^\top r_\theta+\nabla_x\cdot B_{\theta,j}=\bars_{\theta,j}$, the $j$th component of the required identity.
Each of these steps is reversible, which establishes the equivalence.
\end{proof}

\begin{proof}[Proof of \Cref{thm:decoupling}]
By \Cref{prop:pointwise}, the corrected score equals the marginal score everywhere, so $\E_q[h_B(\theta,X)]=\bars_\theta$.
Substitution into \eqref{eq:simplified-param-ode} yields $\dot\theta_t=M^{-1}\bars_{\theta_t}=-M^{-1}\nabla f(\theta_t)$ and hence $\dd f(\theta_t)/\dd t=-\|\dot\theta_t\|_M^2$.
Subtracting this from \eqref{eq:dissipation} and using $\Fcal=f+\KL(q\|\pi_\theta)$ gives $\dd\KL(q_t\|\pi_{\theta_t})/\dd t=-I_A(q_t\|\pi_{\theta_t})$.
Thus, when $q_0=\pi_{\theta_0}$, non-negativity and monotonicity of relative entropy imply $q_t=\pi_{\theta_t}$.
\end{proof}

\subsection{Canonical Minimum-Energy Connection}
\label[subappendix]{app:canonical-connection}

We use the weak form of the posterior connection equation to construct the minimum-energy field of \Cref{thm:existence}.
Let $\smash{H^1(\pi_\theta)}$ be the completion of $\smash{\mathbb R+C_c^\infty(\mathsf X)}$ in the norm $\smash{\|\varphi\|_{H^1(\pi_\theta)}^2=\E_{\pi_\theta}[\varphi^2+\nabla_x\varphi^\top A\nabla_x\varphi]}$, and let $\smash{H_0^1(\pi_\theta)}$ be its mean-zero subspace.
Under \Cref{ass:regularity}, $\pi_\theta$ is bounded above and away from zero on compact sets, so elements of $H^1(\pi_\theta)$ admit weak gradients.
A field $v\in L^2(\pi_\theta;A^{-1})$ is a posterior connection in the weak sense in direction $j$ precisely when
\begin{equation}
    \E_{\pi_\theta}[v^\top\nabla_x\varphi]
    =\E_{\pi_\theta}[(s_{\theta,j}-\bars_{\theta,j})\varphi],
    \qquad \varphi\in H_0^1(\pi_\theta).
    \label{eq:weak-posterior-connection-field}
\end{equation}
Seeking $B^\star_{\theta,j}=A\nabla_x\psi_{\theta,j}$ with $\psi_{\theta,j}\in H_0^1(\pi_\theta)$ gives the weak form of the Poisson equation in \eqref{eq:poisson-connection}, namely, 
\begin{equation}
    \E_{\pi_\theta}[\nabla_x\psi_{\theta,j}^\top A\nabla_x\varphi]
    =\E_{\pi_\theta}[(s_{\theta,j}-\bars_{\theta,j})\varphi],
    \qquad \varphi\in H_0^1(\pi_\theta).
    \label{eq:poisson-connection-weak}
\end{equation}
The proof below gives a unique mean-zero solution and shows that $B^\star_{\theta,j}$ uniquely minimises energy among weak posterior connections, with
\begin{equation}
    \E_{\pi_\theta}[(B^\star_{\theta,j})^\top A^{-1}B^\star_{\theta,j}]
    \leq \lambda_P^{-1}\Var_{\pi_\theta}(s_{\theta,j}).
    \label{eq:energy-bound}
\end{equation}
If $\psi_{\theta,j}$ has a $C^2$ representative in $x$, both sides of \eqref{eq:poisson-connection} are continuous, so the $j$th posterior connection equation in \eqref{eq:posterior-connection} holds pointwise.

\begin{proof}[Proof of \Cref{thm:existence}]
Write $g_j=s_{\theta,j}-\bars_{\theta,j}$.
The bilinear form $\smash{\mathfrak a(\varphi,\psi)=\E_\pi[\nabla_x\varphi^\top A\nabla_x\psi]}$ is continuous and coercive on $H_0^1(\pi)$ by Poincar\'{e}, while
$
|\E_\pi[g_j\varphi]|\leq\lambda_P^{-1/2}\|g_j\|_{L^2(\pi)}\mathfrak a(\varphi,\varphi)^{1/2}
$
by Cauchy--Schwarz and Poincar\'e.
By Lax--Milgram, there is thus a unique $\psi_j\in H_0^1(\pi)$ which satisfies \eqref{eq:poisson-connection-weak}.
Testing with $\varphi=\psi_j$ and using the same inequalities yields
$
\smash{
 \mathfrak a(\psi_j,\psi_j)=\E_\pi[g_j\psi_j]
 \leq\lambda_P^{-1}\|g_j\|_{L^2(\pi)}^2,
}
$
proving \eqref{eq:energy-bound}.
For any other finite-energy posterior connection $v$, put $C=v-A\nabla_x\psi_j$.
Subtracting \eqref{eq:poisson-connection-weak} from \eqref{eq:weak-posterior-connection-field} gives $\E_\pi[C^\top\nabla_x\varphi]=0$ for every $\varphi\in H_0^1(\pi)$.
Taking $\varphi=\psi_j$ makes the cross term vanish, and hence
$
\smash{
\|v\|_{\pi,A^{-1}}^2
=\|A\nabla_x\psi_j\|_{\pi,A^{-1}}^2+\|C\|_{\pi,A^{-1}}^2.
}
$
Thus $\|v\|_{\pi,A^{-1}}\geq\|A\nabla_x\psi_j\|_{\pi,A^{-1}}$, with equality only if $C=0$ in $\smash{L^2(\pi;A^{-1})}$.
\end{proof}

\subsection{Transport-Map Connections as Posterior Connections}
\label[subappendix]{app:transport-map-posterior-connection}

\begin{proposition}
\label[proposition]{prop:transport-map-posterior-connection}
Suppose $\mu$ is a fixed reference law and $T_\theta$ is a sufficiently regular family of invertible maps with $(T_\theta)_\#\mu=\pi_\theta$.
Then $B_{\theta,j}(x)=(\partial_{\theta_j}T_\theta)(T_\theta^{-1}(x))$ is a posterior connection.
\end{proposition}
\begin{proof}
For $\varphi\in C_c^\infty(\mathsf X)$, the pushforward identity gives $\int\varphi(x)\pi_\theta(x)\,\dd x=\int \varphi(T_\theta(z))\mu(z)\,\mathrm{d}z$.
Differentiating both sides with respect to $\theta_j$, and then changing variables, yields
\begin{align*}
 \textstyle \int\varphi(x)\partial_{\theta_j}\pi_\theta(x)\,\dd x
 &=\textstyle\int \nabla_x\varphi(T_\theta(z))^\top\partial_{\theta_j}T_\theta(z) \mu(z)\,\mathrm{d}z=\int\nabla_x\varphi(x)^\top B_{\theta,j}(x)\pi_\theta(x)\,\dd x.
\end{align*}
Integration by parts gives $\int\varphi\{\partial_{\theta_j}\pi_\theta+\nabla_x\cdot(\pi_\theta B_{\theta,j})\}\,\dd x=0$. %
Thus $\partial_{\theta_j}\pi_\theta+\nabla_x\cdot(\pi_\theta B_{\theta,j})=0$ in the distributional sense; under the stated smoothness, it holds pointwise and yields \eqref{eq:posterior-connection}.
\end{proof}

\section{Additional Details for \texorpdfstring{\Cref{sec:method}}{Sec. 4}}
\label[appendix]{app:connection-constructions}

\subsection{Gaussian Connection Constructions}
\label[subappendix]{app:gaussian-connections}

Let $C_\theta=Q_\theta\Lambda_\theta Q_\theta^\top$ with $\Lambda_\theta=\diag(\lambda_{\theta,1},\ldots,\lambda_{\theta,d_x})$.
The symmetric solution of $S_{\theta,j}C_\theta+C_\theta S_{\theta,j}=\partial_{\theta_j}C_\theta$, introduced in \Cref{sec:connection-constructions}, can be obtained entrywise in this basis, viz.
\begin{equation*}
 (Q_\theta^\top S_{\theta,j}Q_\theta)_{ab}
 =\frac{(Q_\theta^\top(\partial_{\theta_j}C_\theta)Q_\theta)_{ab}}{\lambda_{\theta,a}+\lambda_{\theta,b}}.
\end{equation*}
Alternatively, if $C_\theta=L_\theta L_\theta^\top$ for a differentiable invertible factor, we can differentiate the representation $X=m_\theta+L_\theta Z$, $Z\sim N(0,I)$, at fixed $Z$ to obtain another posterior connection, namely, 
\begin{equation*}
 \widetilde B_{\theta,j}(x)
 =\partial_{\theta_j}m_\theta+(\partial_{\theta_j}L_\theta)L_\theta^{-1}(x-m_\theta).
\end{equation*}
This also gives the exact transport
$
 T_{\theta\to\theta'}(x)
 =m_{\theta'}+L_{\theta'}L_\theta^{-1}(x-m_\theta),
$
which can replace the Euler predictor in \eqref{eq:algorithm-euler-predictor} whenever the Gaussian posterior parameters are available.

\subsection{Gaussian Hierarchy Example}
\label[subappendix]{app:gaussian-hierarchy}

Consider $X_\ell\mid\theta\sim N(\theta,a)$ and $Y_\ell\mid X_\ell\sim N(X_\ell,b)$, $\ell=1,\ldots,n$, with variances $a,b>0$.
For observed $Y_\ell=y_\ell$,
$X_\ell\mid y_\ell,\theta\sim N((b\theta+ay_\ell)/(a+b),ab/(a+b))$.
The posterior covariance is independent of $\theta$ and every posterior-mean derivative is $b/(a+b)$.
The canonical connection is therefore given by $B_\theta^\star(x)=\frac{b}{a+b}\mathbf1_n$.
Substituting into the corrected score gives
\begin{equation*}
 h_{B^\star}(\theta,x)
 =\sum_{\ell=1}^n\left[\frac{x_\ell-\theta}{a}+\frac{b}{a+b}\left\{\frac{\theta-x_\ell}{a}+\frac{y_\ell-x_\ell}{b}\right\}\right]
 =\sum_{\ell=1}^n\frac{y_\ell-\theta}{a+b}.
\end{equation*}
Thus the latent dependence cancels exactly, and a displacement $\Delta\theta$ shifts both posterior means and connection-transported particles by $b\Delta\theta/(a+b)$.

\subsection{Groupwise Connection Fitting for GLMMs}
\label[subappendix]{app:groupwise-fitting}

For GLMMs with independent scalar latent group variables $x_g$, write $s_{\theta,j}(x)=\sum_{g=1}^G s_{g,j}(x)$ and $r_g(x)=\partial_{x_g}\log\rho_\theta(x)$.
For a chosen centre $c_\theta$, the affine field $B_{\theta,gj}(x)=a_{gj}+b_{gj}(x_g-c_\theta)$ contributes $(a_{gj},b_{gj})z_g(x)$ to the score correction, where $z_g(x)=(r_g(x),\,1+(x_g-c_\theta)r_g(x))^\top$.
Following \eqref{eq:stein-regression}, we can fit each $(g,j)$ on a training set $T$ by minimising
\begin{equation*}
    \frac1{|T|}\sum_{i\in T}\left[s_{g,j}(X^i)+(a_{gj},b_{gj})z_g(X^i)-m_{gj}\right]^2
    +\lambda_B\max\left\{\frac{\tr(G_g)}2,1\right\}(a_{gj}^2+b_{gj}^2),
\end{equation*}
where $m_{gj}$ is an unpenalised intercept and $G_g$ is the empirical covariance matrix of $z_g$ on $T$.
We then sum the fitted group contributions and select the shrinkage multiplier $\gamma$ using the held-out variance of the total corrected score as in \Cref{sec:screening}.

\section{Additional Results and Proofs for \texorpdfstring{\Cref{sec:approx}}{Sec. 5}}
\label[appendix]{app:approx-proofs}

\subsection{Exact Connections}
\label[subappendix]{app:exact-convergence-proofs}

In \Cref{sec:exact-convergence}, we derived decay rates for the marginal objective gap and the posterior tracking error under a posterior connection.
We now consider varying the speed of posterior relaxation by scaling the Langevin drift and diffusion covariance by $\tau\geq0$.
In this case, the relevant continuous-time dynamics are
\begin{equation}
    \dot\theta_t=M^{-1}\E_{q_t}[h_B(\theta_t,X)],
    \qquad
    \partial_tq_t
    =-\nabla_x\cdot(q_tB_{\theta_t}\dot\theta_t)
     +\tau\nabla_x\cdot(q_tA\xi_{\theta_t,q_t}).
    \label{eq:exact-timescale-theta-q}
\end{equation}
For a posterior connection, the following result shows that the parameter follows the same marginal gradient flow for every $\tau$, while $\tau$ scales the dissipation of relative entropy.

\begin{proposition}
\label[proposition]{cor:exact-timescale}
Fix $\tau\geq0$ and $T>0$, and let $(\theta_t,q_t)_{0\leq t\leq T}$ solve \eqref{eq:exact-timescale-theta-q} with a posterior connection $B$.
Then, for every $t\in[0,T]$,
\begin{equation}
    \dot\theta_t=-M^{-1}\nabla f(\theta_t),
    \qquad
    \frac{\dd}{\dd t}\KL(q_t\|\pi_{\theta_t})
    =-\tau I_A(q_t\|\pi_{\theta_t}).
    \label{eq:exact-timescale-decoupling}
\end{equation}
If $q_0=\pi_{\theta_0}$, then $q_t=\pi_{\theta_t}$ throughout $[0,T]$, including when $\tau=0$.
The time-averaged dissipation satisfies
\begin{equation}
    \frac1T\int_0^T
    \left\{\|\nabla f(\theta_t)\|_{M^{-1}}^2
          +\tau I_A(q_t\|\pi_{\theta_t})\right\}\,\dd t
    \leq \frac{\mathcal E(\theta_0,q_0)}{T}.
    \label{eq:exact-nonconvex-stationarity}
\end{equation}
\end{proposition}

\begin{proof}
By definition of the posterior connection, we have $h_B(\theta,x)=\bars_\theta=-\nabla f(\theta)$.
Thus \eqref{eq:exact-timescale-theta-q} yields the parameter equation in \eqref{eq:exact-timescale-decoupling}.
For fixed $\theta_0$, uniqueness of this ODE means the parameter path is independent of $\tau$ and the initial latent law.
Differentiating the relative entropy and integrating by parts gives
\begin{align*}
    \frac{\dd}{\dd t}\KL(q_t\|\pi_{\theta_t})
    &= -\tau I_A(q_t\|\pi_{\theta_t})
       +\bigl\{\bars_{\theta_t}-\E_{q_t}[h_B(\theta_t,X)]\bigr\}^\top\dot\theta_t 
       = -\tau I_A(q_t\|\pi_{\theta_t}).
\end{align*}
If $q_0=\pi_{\theta_0}$, the KL starts at zero and is non-negative and non-increasing, so $q_t=\pi_{\theta_t}$.
Adding $\dd f(\theta_t)/\dd t=-\|\nabla f(\theta_t)\|_{M^{-1}}^2$ to the entropy identity and integrating gives \eqref{eq:exact-nonconvex-stationarity}, since $\mathcal E(\theta_T,q_T)\geq0$.
\end{proof}

Under the marginal P\L{} inequality, we can obtain further an exponential convergence rate for the marginal objective that is independent of the speed of posterior relaxation.

\begin{corollary}
\label[corollary]{cor:exact-timescale-marginal}
Under the hypotheses of \Cref{cor:exact-timescale}, suppose also that the marginal P\L{} inequality in \eqref{eq:pl-lsi} holds with constant $m>0$ along the parameter path.
Then, for every $t\in[0,T]$,
\begin{equation*}
    f(\theta_t)-f^\star
    \leq e^{-2mt}\{f(\theta_0)-f^\star\},
\end{equation*}
independently of $\tau$ and of the initial latent law.
\end{corollary}

\begin{proof}
By \eqref{eq:exact-timescale-decoupling} and the marginal P\L{} inequality, $\dd f(\theta_t)/\dd t=-\|\nabla f(\theta_t)\|_{M^{-1}}^2\leq-2m\{f(\theta_t)-f^\star\}$.
The result follows by an application of Gronwall's inequality.
\end{proof}

Meanwhile, the posterior LSI gives a corresponding bound on the tracking error, with a decay rate proportional to $\tau$.

\begin{corollary}
\label[corollary]{cor:exact-timescale-tracking}
Under the hypotheses of \Cref{cor:exact-timescale}, suppose also that the posterior LSI in \eqref{eq:pl-lsi} holds with constant $\lambda>0$ along the parameter path.
Then, for every $t\in[0,T]$,
\begin{equation*}
    \KL(q_t\|\pi_{\theta_t})
    \leq e^{-2\tau\lambda t}\KL(q_0\|\pi_{\theta_0}).
\end{equation*}
\end{corollary}

\begin{proof}
Writing $K_t=\KL(q_t\|\pi_{\theta_t})$, the entropy identity in \eqref{eq:exact-timescale-decoupling} and the posterior LSI give $\dot K_t=-\tau I_A(q_t\|\pi_{\theta_t})\leq-2\tau\lambda K_t$.
Gronwall's inequality gives the result.
\end{proof}

\begin{proof}[Proof of \Cref{cor:exact-rate}]
Taking $\tau=1$ in \Cref{cor:exact-timescale-marginal,cor:exact-timescale-tracking} gives the two estimates in \eqref{eq:exact-marginal-rate}.
Adding them gives the free-energy bound with rate $2\min\{m,\lambda\}$.
\end{proof}

\subsubsection{A Quadratic Example}
\label[subsubappendix]{sec:quadratic-example}
For the quadratic model in \Cref{sec:exact-convergence}, we can compare the posterior-connection and product flows explicitly.
\begin{example}
Consider again \Cref{ex:quadratic}. 
In this case, the marginal P\L{} inequality holds with equality at $m=1$, and the unit-variance Gaussian LSI has sharp constant $\lambda=1$ \citep{bakry2014analysis}.
Indeed, for $q=N(c\theta+b,1)$ we have $\KL(q\|\pi_\theta)=b^2/2$ and $I_A(q\|\pi_\theta)=b^2$.

The scores are given by $s_\theta(x)=-\mu\theta+c(x-c\theta)$ and $r_\theta(x)=-(x-c\theta)$.
For the connection flow, the constant field $B^\star=c$ gives $h_{B^\star}(\theta,x)=-\mu\theta$ and is a posterior connection by \Cref{prop:pointwise}.
Writing $Z_t=X_t-c\theta_t$, the connected dynamics reduce to
\begin{equation*}
    \dot\theta_t=-\theta_t,
    \qquad
    \dd Z_t=-\tau Z_t\,\dd t+\sqrt{2\tau}\,\dd W_t.
\end{equation*}
Thus $\theta_t=e^{-t}\theta_0$ for every $c$ and every $\tau\geq0$.
If $Z_0\sim N(b,1)$, then $Z_t\sim N(e^{-\tau t}b,1)$, so at $\tau=1$ the free-energy gap satisfies $\mathcal E(\theta_t,q_t)=e^{-2t}\mathcal E(\theta_0,q_0)$.
The marginal objective gap decays at rate $2$ for every $\tau$, while the posterior KL divergence for this initial law decays at rate $2\tau$.

For the product flow, set $B=0$ and write $z_t=\E[Z_t]$.
In the same centred coordinates, the dynamics are given by
\[
    \dot\theta_t=-\theta_t+\frac{c}{\mu}z_t,
    \qquad
    \dd Z_t=(-\tau Z_t-c\dot\theta_t)\,\dd t+\sqrt{2\tau}\,\dd W_t.
\]
Taking expectations gives $\dot z_t=-\tau z_t-c\dot\theta_t$.
The latent SDE is linear and its variance $v_t$ satisfies $\dot v_t=-2\tau(v_t-1)$.
An initially Gaussian law with unit variance therefore remains Gaussian with unit variance.
Setting $u_t=\sqrt\mu\,\theta_t$ and $a=c/\sqrt\mu$ gives
\begin{equation*}
    \frac{\dd}{\dd t}\begin{pmatrix}u_t\\ z_t\end{pmatrix}
    =-H\begin{pmatrix}u_t\\ z_t\end{pmatrix},
    \qquad
    H=\begin{pmatrix}1&-a\\-a&\tau+a^2\end{pmatrix}.
\end{equation*}
The matrix $H$ has trace $1+\tau+a^2$ and determinant $\tau$.
Thus, for $\tau>0$, its smaller eigenvalue is given by
\begin{equation*}
    \lambda_{\rm prod}(a,\tau)
    =\frac{2\tau}{1+\tau+a^2+\sqrt{(1+\tau+a^2)^2-4\tau}}.
\end{equation*}
For the unit-variance Gaussian initialisation, we have $q_t=N(c\theta_t+z_t,1)$, which implies in turn that $\mathcal E(\theta_t,q_t)=(u_t^2+z_t^2)/2$.
Along a non-zero slow eigenmode, $(u_t,z_t)$ decays at rate $\lambda_{\rm prod}(a,\tau)$, so the free-energy gap decays at twice that rate.
For $\tau=1$, the product-flow rate thus satisfies $2\lambda_{\rm prod}(a,1)\sim 2\mu/c^2$ as $|c|/\sqrt\mu\to\infty$, while the posterior-connection flow rate remains $2$.
\end{example}

\subsection{Connection Error and Approximate Decoupling}
\label[subappendix]{app:approx-decoupling-proofs}

\begin{proof}[Proof of \Cref{prop:error-representation}]
Fix an admissible posterior connection $\widetilde B_\theta$ and write $E_\theta=B_\theta-\widetilde B_\theta$.
The weak posterior connection equation and positivity of $\pi_\theta$ give $h_{\widetilde B}(\theta,\cdot)=\bars_\theta$ almost everywhere.
Subtracting the corrected scores and using integration by parts under $q$ yields
\begin{align*}
    \delta_B(\theta,q)
    =
    \E_q[
        E_\theta^\top r_\theta
        +
        \nabla_x\cdot E_\theta
    ]
    =
    -
    \E_q[
        E_\theta^\top
        \{
            \nabla_x\log q-r_\theta
        \}
    ]
    =
    -
    \E_q[
        E_\theta^\top
        \xi_{\theta,q}
    ].
\end{align*}
For every $a\in\R^{d_\theta}$, Cauchy--Schwarz gives
\begin{align*}
    |a^\top\delta_B|^2
    &\leq
    \E_q[
        (E_\theta a)^\top
        A^{-1}
        (E_\theta a)
    ]
    \,
    \E_q[
        \xi_{\theta,q}^\top
        A
        \xi_{\theta,q}
    ]
    =
    a^\top
    \Gamma_{B\mid\widetilde B}(\theta,q)
    a
    \,
    I_A(q\|\pi_\theta).
\end{align*}
Taking the supremum over $a^\top Ma=1$ and then the infimum over admissible posterior connections proves \eqref{eq:error-bound}.
\end{proof}

Using \Cref{prop:error-representation}, along with the identities in \eqref{eq:approx-parameter-kl-flow}, we can quantify how the connection error affects marginal descent and posterior tracking.

\begin{proposition}
\label[proposition]{prop:approx-decoupling}
Fix $T>0$ and let $(\theta_t,q_t)_{0\leq t\leq T}$ follow the connected flow.
Write $\delta_t=\delta_B(\theta_t,q_t)$, $K_t=\KL(q_t\|\pi_{\theta_t})$, $I_t=I_A(q_t\|\pi_{\theta_t})$ and $\eps_t=\eps_{\rm comp}(B;\theta_t,q_t)$.
Then, for every $t\in[0,T]$, the marginal objective satisfies
\begin{equation}
    \frac{\dd}{\dd t}f(\theta_t)
    =
    -\|\nabla f(\theta_t)\|_{M^{-1}}^2
    +
    \nabla f(\theta_t)^\top M^{-1}\delta_t.
    \label{eq:approx-marginal-balance}
\end{equation}
Moreover, whenever $\eps_t<\infty$, the deviation of $\dot K_t$ from its posterior-connection flow value $-I_t$ satisfies
\begin{equation}
    |\dot K_t+I_t|
    \leq
    \eps_t
    \sqrt{I_t}
    \,
    \|\dot\theta_t\|_M.
    \label{eq:approx-kl-error}
\end{equation}
Finally, if $\eps_t\leq\bar\eps<\infty$ throughout $[0,T]$, the accumulated squared error in the parameter velocity satisfies
\begin{equation}
    \int_0^T
    \left\|
        \dot\theta_t
        +
        M^{-1}\nabla f(\theta_t)
    \right\|_M^2
    \,\dd t
    \leq
    \bar\eps^2
    \{
        \Fcal(\theta_0,q_0)
        -
        \Fcal(\theta_T,q_T)
    \}.
    \label{eq:integrated-direction-error}
\end{equation}
\end{proposition}

\begin{proof}
By \eqref{eq:simplified-param-ode} and the definition of $\delta_t$, $M\dot\theta_t+\nabla f(\theta_t)=\delta_t$, giving the parameter equation in \eqref{eq:approx-parameter-kl-flow} and, by the chain rule, \eqref{eq:approx-marginal-balance}.
Subtracting $\nabla f(\theta_t)^\top\dot\theta_t$ from the dissipation identity \eqref{eq:dissipation} gives $\dot K_t=-I_t-(M\dot\theta_t+\nabla f(\theta_t))^\top\dot\theta_t=-I_t-\delta_t^\top\dot\theta_t$.
By \Cref{prop:error-representation}, $\|\delta_t\|_{M^{-1}}\leq\eps_t\sqrt{I_t}$, which gives \eqref{eq:approx-kl-error} by duality.
For \eqref{eq:integrated-direction-error}, integrate $\|\dot\theta_t+M^{-1}\nabla f(\theta_t)\|_M^2=\|\delta_t\|_{M^{-1}}^2\leq\bar\eps^2 I_t$ and use \eqref{eq:dissipation}.
\end{proof}

\subsection{Population Convergence and Posterior Tracking}
\label[subappendix]{app:population-convergence-proofs}
\label[subappendix]{app:variance-tracking-proofs}
We now use the score-bias bound in \Cref{prop:error-representation} to prove the free-energy decay rate in \Cref{thm:approx-rate} and quantify how closely $q_t$ tracks $\pi_{\theta_t}$.
To do so, let us define the connection-metric dissipation
\begin{equation*}
    \mathcal I_B(\theta,q)
    =
    \|\E_q[h_B(\theta,X)]\|_{M^{-1}}^2
    +
    I_A(q\|\pi_\theta).
\end{equation*}
Along the connected flow, the dissipation identity in \Cref{thm:connected-flow} gives $\dot{\mathcal E}=-\mathcal I_B(\theta_t,q_t)$.
To prove exponential decay, it thus suffices to bound $\mathcal I_B$ below by a positive multiple of the free-energy gap.
\vspace{10mm}
\begin{proof}[Proof of \Cref{thm:approx-rate}]
Fix $(\theta,q)$ and abbreviate $g=\nabla f(\theta)$, $\delta=\delta_B(\theta,q)$, $y=I_A(q\|\pi_\theta)^{1/2}$, $z=\|\E_q[h_B(\theta,X)]\|_{M^{-1}}$.
By \Cref{prop:error-representation}, $\|\delta\|_{M^{-1}}\leq\eps y$ with $\smash{\eps=\eps_{\rm comp}(B;\theta,q)}$.
Thus, the triangle inequality gives $\smash{\|g\|_{M^{-1}}\leq z+\eps y}$.
Under \Cref{cond:pl-lsi}, $2\mathcal E(\theta,q) \leq {\|g\|_{M^{-1}}^2}/{m} + {y^2}/{\lambda} \leq {(z+\eps y)^2}/{m} + {y^2}/{\lambda}$.
Expanding the square and collecting terms gives
\[
    \frac{(z+\eps y)^2}{m}+\frac{y^2}{\lambda}
    =
    \begin{pmatrix}z & y\end{pmatrix}
    Q_\eps
    \begin{pmatrix}z\\y\end{pmatrix},
    \qquad
    Q_\eps=
    \begin{pmatrix}
        1/m & \eps/m\\
        \eps/m & \eps^2/m+1/\lambda
    \end{pmatrix}.
\]
Its largest eigenvalue is $\Lambda(\eps)^{-1}$, since its determinant is $1/(m\lambda)$ and its trace is $(1+\eps^2)/m+1/\lambda$.
Therefore
\begin{equation}
    \mathcal I_B(\theta,q)
    =
    z^2+y^2
    \geq
    2\Lambda(\eps)
    \mathcal E(\theta,q).
    \label{eq:sharp-rate-dissipation-proof}
\end{equation}
The right-hand quadratic bound increases with $\eps\geq0$ when $z,y\geq0$, so we may replace $\eps$ by $\bar\eps$ along the flow.
Together with $\dot{\mathcal E}=-\mathcal I_B$, \eqref{eq:sharp-rate-dissipation-proof} and Gronwall's inequality prove \eqref{eq:approx-rate}.
\end{proof}

To see how the connection error affects the convergence bound, we now compare $\Lambda(\eps)$ with its exact-connection value $\Lambda(0)=\min\{m,\lambda\}$.
\begin{lemma}
\label[lemma]{lem:population-rate-factor}
Fix $m,\lambda>0$, let $\Lambda$ be as in \eqref{eq:approx-rate}, and set $\smash{\kappa(u)=2/(2+u^2+u\sqrt{u^2+4})}$ for $u\geq0$.
Then $\Lambda(\eps)\geq\kappa(\eps)\min\{m,\lambda\}$ for every $\eps\geq0$, with equality when $m=\lambda$.
\end{lemma}

\begin{proof}
Let $P_\eps=\left(\begin{smallmatrix}1&\eps\\ \eps&1+\eps^2\end{smallmatrix}\right)$, whose largest eigenvalue is $\kappa(\eps)^{-1}$.
Comparing quadratic forms gives $\min\{m,\lambda\}Q_\eps\preceq P_\eps$, with equality when $m=\lambda$.
Taking largest eigenvalues and using $\lambda_{\max}(Q_\eps)=\Lambda(\eps)^{-1}$ proves the claim.
\end{proof}

The same quadratic-form estimate, integrated along the connected flow, gives a time-averaged stationarity bound.

\begin{corollary}
\label[corollary]{cor:population-stationarity}
Fix $T>0$ and let $(\theta_t,q_t)_{0\leq t\leq T}$ follow the connected flow.
Suppose that $\eps_{\rm comp}(B;\theta_t,q_t)\leq\bar\eps<\infty$ throughout $[0,T]$.
Then the time-averaged stationarity bound
\begin{equation}
    \frac1T
    \int_0^T
    \left\{
        \|\nabla f(\theta_t)\|_{M^{-1}}^2
        +
        I_A(q_t\|\pi_{\theta_t})
    \right\}
    \,\dd t
    \leq
    \frac{
        \mathcal E(\theta_0,q_0)
    }{
        \kappa(\bar\eps)T
    }
    \label{eq:nonconvex-stationarity}
\end{equation}
holds without either functional inequality in \eqref{eq:pl-lsi}.
\end{corollary}

\begin{proof}
Set $y_t=\sqrt{I_A(q_t\|\pi_{\theta_t})}$ and $z_t=\|\E_{q_t}[h_B(\theta_t,X)]\|_{M^{-1}}$.
By \Cref{prop:error-representation}, $\|\nabla f(\theta_t)\|_{M^{-1}}\leq z_t+\bar\eps y_t$, so the eigenvalue bound for $P_{\bar\eps}$ in the proof of \Cref{lem:population-rate-factor} gives
\[
    \|\nabla f(\theta_t)\|_{M^{-1}}^2+y_t^2
    \leq (z_t+\bar\eps y_t)^2+y_t^2
    \leq \kappa(\bar\eps)^{-1}(z_t^2+y_t^2).
\]
Since $z_t^2+y_t^2=\mathcal I_B(\theta_t,q_t)$, integrating the dissipation identity over $[0,T]$ and using $\mathcal E(\theta_T,q_T)\geq0$ gives \eqref{eq:nonconvex-stationarity}.
\end{proof}

We can also bound the posterior tracking error in terms of the initial relative entropy and the connection error accumulated as the parameter moves.

\begin{corollary}
\label[corollary]{cor:population-posterior-tracking}
Fix $T>0$ and let $(\theta_t,q_t)_{0\leq t\leq T}$ follow the connected flow.
Suppose that the posterior LSI in \eqref{eq:pl-lsi} holds with constant $\lambda>0$ along the parameter path, and write $\eps_t=\eps_{\rm comp}(B;\theta_t,q_t)$.
Then, for every $t\in[0,T]$ and $\gamma\in(0,1)$,
\begin{equation}
    \KL(q_t\|\pi_{\theta_t})
    \leq
    e^{-2(1-\gamma)\lambda t}
    \KL(q_0\|\pi_{\theta_0})
    +
    \frac{1}{4\gamma}
    \int_0^t
    e^{-2(1-\gamma)\lambda(t-s)}
    \eps_s^2
    \|\dot\theta_s\|_M^2
    \,\dd s.
    \label{eq:approx-tracking-bound}
\end{equation}
\end{corollary}

\begin{proof}
Set $K_t=\KL(q_t\|\pi_{\theta_t})$ and $I_t=I_A(q_t\|\pi_{\theta_t})$.
Equation \eqref{eq:approx-kl-error} and Young's inequality give $\dot K_t \leq -I_t + \eps_t\sqrt{I_t} \|\dot\theta_t\|_M \leq -(1-\gamma)I_t + \frac{\eps_t^2}{4\gamma} \|\dot\theta_t\|_M^2$.
Using $I_t\geq2\lambda K_t$ and multiplying by $e^{2(1-\gamma)\lambda t}$ gives \eqref{eq:approx-tracking-bound}.
If $\eps_s=0$ throughout $[0,t]$, the entropy identity gives the sharper decay rate $2\lambda$.
\end{proof}

\subsection{Transfer of PGD Guarantees}
\label[subappendix]{app:pgd-transfer-proofs}

We now use the extended logarithmic Sobolev inequality for product \PGD{} to obtain a convergence bound for the connected flow \citep[e.g.,][]{caprio2025error}.
Define
\begin{equation*}
    \mathcal I_0(\theta,q)
    =
    \|\E_q[s_\theta]\|_{M^{-1}}^2
    +
    I_A(q\|\pi_\theta),
    \qquad
    \beta_B(\theta,q)^2
    =
    \lambda_{\max}\!\left(
        M^{-1/2}
        \E_q[B_\theta^\top A^{-1}B_\theta]
        M^{-1/2}
    \right),
\end{equation*}
so that $\beta_B$ measures the size of the connection in the product geometry.
The extended logarithmic Sobolev inequality then takes the form
\begin{equation}
    \mathcal I_0(\theta,q)
    \geq
    2\lambda_0
    \mathcal E(\theta,q),
    \qquad
    \lambda_0>0.
    \label{eq:extended-lsi}
\end{equation}
Let $W_{2,A^{-1}}$ denote the weighted Wasserstein distance and define $d_0((\theta,q),(\vartheta,\nu))^2 = \|\theta-\vartheta\|_M^2 + W_{2,A^{-1}}(q,\nu)^2$.
Set $\mathcal Z_\star = \{(\theta,\pi_\theta):f(\theta)=f^\star\}$.

\begin{theorem}
\label[theorem]{thm:pgd-transfer}
Suppose that $\Theta=\R^{d_\theta}$, that $\Fcal$ is lower semicontinuous in $d_0$, and that the extended LSI \eqref{eq:extended-lsi} holds globally with constant $\lambda_0>0$.
Suppose also that the product flow exists globally from every finite-energy initial state and satisfies its energy identity.
Then every finite-energy state $(\theta,q)$ satisfies
\begin{equation}
    d_0((\theta,q),\mathcal Z_\star)^2
    \leq
    \frac{2}{\lambda_0}
    \mathcal E(\theta,q).
    \label{eq:extended-transport-bound}
\end{equation}
Moreover, if a global connected flow satisfies $\sup_{t\geq0}\beta_B(\theta_t,q_t)\leq\bar\beta<\infty$, then for every $t\geq0$,
\begin{align}
    \mathcal E(\theta_t,q_t)
    \leq
    e^{-2\lambda_0\kappa(\bar\beta)t}
    \mathcal E(\theta_0,q_0),
    \qquad
    d_0((\theta_t,q_t),\mathcal Z_\star)^2
    \leq
    \frac{2}{\lambda_0}
    e^{-2\lambda_0\kappa(\bar\beta)t}
    \mathcal E(\theta_0,q_0).
    \label{eq:pgd-transfer-energy-distance}
\end{align}
\end{theorem}

\begin{proof}
Let $(\vartheta_s,\nu_s)$ be the product flow started at $(\theta,q)$, and set $E_s=\mathcal E(\vartheta_s,\nu_s)$ and $J_s=\mathcal I_0(\vartheta_s,\nu_s)$.
Its squared speed in the metric $d_0$ is $J_s$, its energy identity is $\dot E_s=-J_s$, and \eqref{eq:extended-lsi} gives $J_s\geq2\lambda_0E_s$.
Consequently, $E_s\leq e^{-2\lambda_0s}E_0$, and, on any interval where $E_s>0$,
\begin{align*}
    \int_0^T\sqrt{J_s}\,\dd s
    &=
    \int_0^T
    \frac{-\dot E_s}{\sqrt{J_s}}
    \,\dd s
    \leq
    \frac1{\sqrt{2\lambda_0}}
    \int_0^T
    \frac{-\dot E_s}{\sqrt{E_s}}
    \,\dd s
    =
    \sqrt{\frac2{\lambda_0}}
    (\sqrt{E_0}-\sqrt{E_T}).
\end{align*}
If the energy reaches zero in finite time, the energy identity shows that the flow remains stationary afterwards.
The same estimate applied to tails establishes that the trajectory is Cauchy in $d_0$.
The space $\R^{d_\theta}\times\mathcal P_2(\mathsf X)$ is complete for $d_0$ \citep{ambrosio2008gradient}, so the trajectory has a limit.
Lower semicontinuity and $E_s\to0$ mean that this limit is in $\mathcal Z_\star$.
Its distance from the initial state is at most $\sqrt{2E_0/\lambda_0}$, which proves \eqref{eq:extended-transport-bound}.

Integration by parts in the corrected-score formula gives $\E_q[s_\theta] = \E_q[h_B(\theta,X)] + \E_q[ B_\theta^\top\xi_{\theta,q} ]$.
Moreover, $\smash{\|\E_q[ B_\theta^\top\xi_{\theta,q} ]\|_{M^{-1}} \leq \beta_B(\theta,q) I_A(q\|\pi_\theta)^{1/2}}$ by the same Cauchy--Schwarz argument as in \Cref{prop:error-representation}.
Writing $z=\|\E_qh_B\|_{M^{-1}}$ and $y=I_A^{1/2}$, we therefore have $\mathcal I_0 \leq (z+\beta_By)^2+y^2 \leq \kappa(\beta_B)^{-1} \mathcal I_B$.
The uniform bound on $\beta_B$ and \eqref{eq:extended-lsi} imply $\mathcal I_B \geq 2\lambda_0 \kappa(\bar\beta) \mathcal E$.
The connected-flow energy identity proves the first bound in \eqref{eq:pgd-transfer-energy-distance}, and \eqref{eq:extended-transport-bound} at time $t$ gives the second.
\end{proof}

We now use joint strong convexity of the potential to verify the extended LSI and transport bound in \Cref{thm:pgd-transfer}.

\begin{corollary}
\label[corollary]{cor:verifiable-rates}
Let $\Theta=\R^{d_\theta}$ and $\mathsf X=\R^{d_x}$.
Suppose that $U(\theta,x)=-\log\rho_\theta(x)$ is twice continuously differentiable and that, for some $\alpha>0$, $\nabla^2 U(\theta,x)\succeq\alpha\,\diag(M,A^{-1})$ for every $(\theta,x)$.
Then \eqref{eq:extended-lsi} and \eqref{eq:extended-transport-bound} hold with $\lambda_0=\alpha$, and $\mathcal Z_\star$ consists of a single state.
If a global connected flow satisfies $\sup_{t\geq0}\beta_B(\theta_t,q_t)\leq\bar\beta<\infty$, then \eqref{eq:pgd-transfer-energy-distance} holds with $\lambda_0=\alpha$.
\end{corollary}

\begin{proof}
Under the linear changes of variables $\widehat\theta=M^{1/2}\theta$ and $\widehat x=A^{-1/2}x$, the Hessian bound gives joint $\alpha$-strong convexity of the transformed potential.
Given two states $(\theta,q)$ and $(\vartheta,\nu)$, interpolate the parameters linearly and the latent laws along a constant-speed weighted Wasserstein geodesic.
Joint strong convexity of $U$ and displacement convexity of the entropy \citep{ambrosio2008gradient} then give
\[
    \Fcal(\theta_s,q_s)
    \leq (1-s)\Fcal(\theta,q)+s\Fcal(\vartheta,\nu)
    -\frac{\alpha}{2}s(1-s)d_0((\theta,q),(\vartheta,\nu))^2.
\]
This is the weighted form of the convexity argument for \PGD{} given in \citet{caprio2025error}.
The quadratic lower bound on $U$ implies a Gaussian upper bound on $Z_\theta$, so $f$ is coercive.
Since $f$ is continuous, it has a minimiser $\theta^\star$, and $(\theta^\star,\pi_{\theta^\star})$ minimises $\Fcal$.
The convexity inequality above gives uniqueness.

Write $D=d_0((\theta,q),(\theta^\star,\pi_{\theta^\star}))$.
Applying the convexity inequality along the geodesic from the minimiser to $(\theta,q)$ and letting $s\downarrow0$ gives $\mathcal E(\theta,q)\geq\alpha D^2/2$, which proves \eqref{eq:extended-transport-bound}.
Along the reverse geodesic, the first-variation formula and Cauchy--Schwarz in the product metric give
\[
    \mathcal E(\theta,q)
    \leq \sqrt{\mathcal I_0(\theta,q)}\,D-\frac{\alpha}{2}D^2
    \leq \frac{\mathcal I_0(\theta,q)}{2\alpha},
\]
which proves \eqref{eq:extended-lsi}.
Finally, the dissipation comparison in the proof of \Cref{thm:pgd-transfer} gives $\mathcal I_B\geq\kappa(\bar\beta)\mathcal I_0\geq2\alpha\kappa(\bar\beta)\mathcal E$ along the connected flow.
Integrating $\dot{\mathcal E}=-\mathcal I_B$ and applying \eqref{eq:extended-transport-bound} gives \eqref{eq:pgd-transfer-energy-distance}.
\end{proof}

We next use the posterior LSI to bound the score bias directly when the corrected score is Lipschitz in the latent variable.

\begin{corollary}
\label[corollary]{cor:lipschitz-score-rate}
Suppose that the posterior LSI in \eqref{eq:pl-lsi} holds with constant $\lambda>0$ and that, for some $L_h\geq0$ independent of $\theta$,
$
    \|h_B(\theta,x)-h_B(\theta,y)\|_{M^{-1}}
    \leq L_h\|x-y\|_{A^{-1}}
$
for all $x,y\in\mathsf X$.
Then the score bias satisfies
\begin{equation}
    \|\delta_B(\theta,q)\|_{M^{-1}}^2
    \leq \frac{2L_h^2}{\lambda}\KL(q\|\pi_\theta)
    \leq \frac{L_h^2}{\lambda^2}I_A(q\|\pi_\theta).
    \label{eq:entropy-score-bound}
\end{equation}
If the marginal P\L{} inequality in \eqref{eq:pl-lsi} also holds, then every global connected flow with finite initial free energy satisfies \eqref{eq:approx-rate} with $L_h/\lambda$ in place of $\bar\eps$.
\end{corollary}

\begin{proof}
Posterior integration by parts gives $\E_{\pi_\theta}[h_B(\theta,X)]=\bars_\theta$.
For any coupling of $X\sim q$ and $Y\sim\pi_\theta$, the Lipschitz assumption therefore gives
\[
    \|\delta_B(\theta,q)\|_{M^{-1}}
    =\|\E[h_B(\theta,X)-h_B(\theta,Y)]\|_{M^{-1}}
    \leq L_h\bigl(\E\|X-Y\|_{A^{-1}}^2\bigr)^{1/2}.
\]
Minimising over couplings gives $\|\delta_B(\theta,q)\|_{M^{-1}}\leq L_h W_{2,A^{-1}}(q,\pi_\theta)$.
By the Otto--Villani theorem \citep{otto2000generalization}, applied after the change of variables $x\mapsto A^{-1/2}x$, the posterior LSI implies $W_{2,A^{-1}}(q,\pi_\theta)^2\leq 2\KL(q\|\pi_\theta)/\lambda$.
This gives the first inequality in \eqref{eq:entropy-score-bound}; the posterior LSI gives the second.
Under the marginal P\L{} inequality, the proof of \Cref{thm:approx-rate} now applies with $\|\delta_B(\theta,q)\|_{M^{-1}}\leq(L_h/\lambda)\sqrt{I_A(q\|\pi_\theta)}$.
\end{proof}

\subsection{Contraction and Uniform Finite-Particle Bounds}
\label[subappendix]{app:translation-convergence-proofs}

\begin{proof}[Proof of \Cref{thm:translation-contraction}]
Let $Z_t=X_t-\zeta(\theta_t)$ and let $\mu_t$ denote its law.
The parameter path has finite variation, so $\dd Z_t = \dd X_t - D\zeta(\theta_t) \dot\theta_t\,\dd t$.
The connection term cancels and, since $\nabla_x\cdot B_\theta=0$, differentiation of $V$ gives $h_B(\theta, z+\zeta(\theta)) = -\nabla_\theta V(\theta,z)$ and $r_\theta(z+\zeta(\theta)) = -\nabla_zV(\theta,z)$.
Thus the transformed population equations are
\begin{equation}
    \dot\theta_t
    =
    -M^{-1}
    \E_{\mu_t}
    [
        \nabla_\theta V(\theta_t,Z)
    ],
    \qquad
    \dd Z_t
    =
    -A\nabla_zV(\theta_t,Z_t)\,\dd t
    +
    \sqrt{2A}\,\dd W_t.
    \label{eq:transformed-product-dynamics-proof}
\end{equation}
Translations preserve Lebesgue volume, so the transformed free energy is just $\Fcal(\theta,q)$.
Let $d_B$ be the distance induced by the connection metric and let $w_s$ be the residual latent velocity along an admissible curve.
Testing the continuity equation against functions of $x-\zeta(\theta_s)$ shows that $\mu_s=(x\mapsto x-\zeta(\theta_s))_\#q_s$ has velocity $\widetilde w_s(z)=w_s(z+\zeta(\theta_s))$, with $\|\widetilde w_s\|_{\mu_s,A^{-1}}=\|w_s\|_{q_s,A^{-1}}$.
Translation thus preserves curve lengths in both directions, so taking infima gives $d_B=d_\zeta$. 
This is attained in translated coordinates by the straight parameter segment and a constant-speed weighted Wasserstein geodesic.

The upper Hessian bound in \Cref{thm:translation-contraction} makes the transformed drift globally Lipschitz in its state variables and in the latent law for weighted $W_2$ distance.
Picard iteration and a second-moment Gronwall estimate therefore give a unique global strong population solution.
For the finite-particle system, the drift is the negative gradient of $N^{-1}\sum_iV(\theta,z_i)$ in the metric with squared norm $\|\theta\|_M^2+N^{-1}\sum_i\|z_i\|_{A^{-1}}^2$.
The same Hessian bound then makes this drift globally Lipschitz.

To prove contraction, synchronously couple two population solutions $(\theta_t,Z_t)$ and $(\vartheta_t,Y_t)$, starting from an optimal coupling of their initial latent laws.
Set $D_t = \|\theta_t-\vartheta_t\|_M^2 + \E \|Z_t-Y_t\|_{A^{-1}}^2$.
The Brownian terms cancel, and \eqref{eq:transformed-product-dynamics-proof} gives
\begin{align*}
    \frac12\dot D_t
    &=
    -
    \E \Big[
        \begin{pmatrix}
            \theta_t-\vartheta_t\\
            Z_t-Y_t
        \end{pmatrix}^{\!\top}
        \{
            \nabla V(\theta_t,Z_t)
            -
            \nabla V(\vartheta_t,Y_t)
        \}
    \Big]
    \leq
    -\alpha D_t.
\end{align*}
Hence $D_t\leq e^{-2\alpha t}D_0$, and taking the Wasserstein infimum proves \eqref{eq:translated-contraction}.
Applying the strong-convexity argument from \Cref{cor:verifiable-rates} to $V$ and the transformed product flow gives a unique free-energy minimiser and $\mathcal I_B\geq2\alpha\mathcal E$.
Since $\dot{\mathcal E}=-\mathcal I_B$, Gronwall's inequality gives $\mathcal E(\theta_t,q_t)\leq e^{-2\alpha t}\mathcal E(\theta_0,q_0)$.
The extension from smooth densities to arbitrary finite-energy initial laws follows by truncation, mollification, continuous dependence of the globally Lipschitz SDEs, and lower semicontinuity of the free energy \citep[e.g.,][]{ambrosio2008gradient}.
\end{proof}

The contraction argument also controls the joint error in the parameter and the translated particles when each particle is coupled to a copy of the population process.

\begin{proposition}
\label[proposition]{lem:translated-particle-coupling}
Under the hypotheses of \Cref{thm:uniform-particle-error}, let $\bar Z_t^i$ solve \eqref{eq:transformed-product-dynamics-proof} with the initial state and Brownian motion of particle $i$, for $i=1,\ldots,N$.
Then the processes $\bar Z^1,\ldots,\bar Z^N$ are independent, and for every $t\geq0$ we have
\begin{equation}
    \Big\{
        \E\|\theta_t^N-\theta_t\|_M^2
        +
        \frac1N
        \sum_{i=1}^N
        \E\|Z_t^{i,N}-\bar Z_t^i\|_{A^{-1}}^2
    \Big\}^{1/2}
    \leq
    \frac1{\sqrt N}
    \int_0^t
    e^{-\alpha(t-s)}
    \sqrt{\mathcal V_s}
    \,\dd s.
    \label{eq:uniform-particle-variance}
\end{equation}
\end{proposition}

\begin{proof}
The copies are independent since the population parameter path $\theta_t$ is deterministic.
Let
$
    \Delta\theta_t
    =
    \theta_t^N-\theta_t,
$
$
    \Delta Z_t^i
    =
    Z_t^{i,N}-\bar Z_t^i,
$
and
$
    D_t
    =
    \E\|\Delta\theta_t\|_M^2
    +
    \frac1N
    \sum_i
    \E\|\Delta Z_t^i\|_{A^{-1}}^2.
$
Split the parameter-drift error into a state-difference term and the independent empirical fluctuation $\smash{R_t = \frac1N \sum_{i=1}^N \{-\nabla_\theta V(\theta_t,\bar Z_t^i) + \E_{\mu_t} [\nabla_\theta V(\theta_t,Z)]\}}$.
Using independence, $\E\|R_t\|_{M^{-1}}^2 = \frac{\mathcal V_t}{N}$.
The same strong-monotonicity calculation as in the contraction proof gives 
\begin{equation*}
    \frac12\dot D_t \leq -\alpha D_t + \E[\Delta\theta_t^\top R_t] \leq -\alpha D_t + \sqrt{D_t} \frac{\sqrt{\mathcal V_t}}{\sqrt{N}}.
\end{equation*}
Since $D_0=0$, applying the differential inequality to $\sqrt{D_t+\epsilon}$ and letting $\epsilon\downarrow0$ yields \eqref{eq:uniform-particle-variance}.
\end{proof}

\begin{proof}[Proof of \Cref{thm:uniform-particle-error}]
The joint bound \eqref{eq:uniform-particle-variance} controls the root-mean-square distance between $\theta_t^N$ and $\theta_t$.
Applying \eqref{eq:translated-contraction} to the population solution and the stationary state $(\theta^\star,\pi_{\theta^\star})$ bounds $\|\theta_t-\theta^\star\|_M$, and the triangle inequality gives \eqref{eq:uniform-particle-optimisation}.
For $\mathcal V_s\leq\bar{\mathcal V}$, integrating the exponential kernel gives the stated uniform bound.
For a posterior connection, the corrected score is independent of the latent state, so $\mathcal V_s=0$ and the parameter coupling error vanishes for every $N$.
\end{proof}

To make the particle bound explicit, we now control the corrected-score variance by the mixed Hessian of $V$ and the variance of the initial latent law.

\begin{corollary}
\label[corollary]{cor:translated-particle-model-bound}
Under the hypotheses of \Cref{thm:uniform-particle-error}, suppose also that $\|M^{-1/2}\nabla^2_{\theta z}V(\theta,z)A^{1/2}\|_{\rm op}\leq L_{\theta z}$ for every $(\theta,z)$.
Set $\Sigma_0=\max\{\E\|Z_0-\E Z_0\|_{A^{-1}}^2,d_x/\alpha\}$.
Then, for every $t\geq0$, $\mathcal V_t\leq L_{\theta z}^2\Sigma_0$ and
\begin{equation}
    \left(
        \E
        \|\theta_t^N-\theta^\star\|_M^2
    \right)^{1/2}
    \leq
    e^{-\alpha t}
    d_\zeta(
        (\theta_0,q_0),
        (\theta^\star,\pi_{\theta^\star})
    )
    +
    \frac{
        L_{\theta z}
        \sqrt{\Sigma_0}
    }{
        \alpha\sqrt N
    }
    (1-e^{-\alpha t}).
    \label{eq:uniform-particle-model-bound}
\end{equation}
\end{corollary}

\begin{proof}
Let $Z_t$ and $Y_t$ be independent population latent variables driven by independent Brownian motions, but sharing the same deterministic parameter path.
We then have that $S_t:= \E \|Z_t-\E Z_t\|_{A^{-1}}^2 = \tfrac12 \E \|Z_t-Y_t\|_{A^{-1}}^2$.
Since $\nabla_{zz}^2V\succeq\alpha A^{-1}$, It\^o's formula applied to $\tfrac12\|Z_t-Y_t\|_{A^{-1}}^2$ gives $\dot S_t \leq -2\alpha S_t+2d_x$, and hence $\smash{S_t \leq e^{-2\alpha t}S_0 + \frac{d_x}{\alpha} (1-e^{-2\alpha t}) \leq \Sigma_0}$.
Since $h_B(\theta,z+\zeta(\theta))=-\nabla_\theta V(\theta,z)$, the mixed-Hessian bound then gives
$
    \mathcal V_t
    =
    \frac12
    \E
    \|
        \nabla_\theta V(\theta_t,Z_t)
        -
        \nabla_\theta V(\theta_t,Y_t)
    \|_{M^{-1}}^2
    \leq
    \frac12
    L_{\theta z}^2
    \E
    \|Z_t-Y_t\|_{A^{-1}}^2
    =
    L_{\theta z}^2
    S_t
    \leq
    L_{\theta z}^2
    \Sigma_0.
$
Substituting this bound into \eqref{eq:uniform-particle-optimisation} gives \eqref{eq:uniform-particle-model-bound}.
\end{proof}

We now show that a Poincar\'e inequality for the initial translated law gives a variance bound whose explicit dimension factor is the smaller of $d_\theta$ and $d_x$.

\begin{corollary}
\label[corollary]{cor:particle-variance-dimension}
Under the hypotheses of \Cref{cor:translated-particle-model-bound}, suppose also that the initial translated law $\mu_0=(x\mapsto x-\zeta(\theta_0))_\#q_0$ satisfies $\Var_{\mu_0}(\varphi)\leq C_{P,0}\E_{\mu_0}[\nabla\varphi^\top A\nabla\varphi]$ for smooth test functions $\varphi$.
Set $r_\star=\min\{d_\theta,d_x\}$ and $C_{P,\star}=\max\{C_{P,0},\alpha^{-1}\}$.
Then, for every $t\geq0$,
\begin{equation}
    \mathcal V_t
    \leq
    r_\star
    L_{\theta z}^2
    \Big\{
        e^{-2\alpha t}C_{P,0}
        +
        \frac{
            1-e^{-2\alpha t}
        }{\alpha}
    \Big\}
    \leq
    r_\star
    L_{\theta z}^2
    C_{P,\star}.
    \label{eq:dimension-sensitive-score-variance}
\end{equation}
Consequently, the particle term in \eqref{eq:uniform-particle-optimisation} is at most $L_{\theta z}\sqrt{r_\star C_{P,\star}}\,(1-e^{-\alpha t})/(\alpha\sqrt N)$.
\end{corollary}

\begin{proof}
Let $\mu_t$ be the translated population law and let $P_{s,t}$ denote the transition operator of the latent SDE along its deterministic parameter path.
The bound $\nabla_{zz}^2V\succeq\alpha A^{-1}$ implies contraction of the derivative flow in the $A^{-1}$ norm.
Differentiating $P_{s,t}\varphi$ with respect to its initial state and applying Jensen's inequality gives $\nabla(P_{s,t}\varphi)^\top A \nabla(P_{s,t}\varphi) \leq e^{-2\alpha(t-s)} P_{s,t} (\nabla\varphi^\top A \nabla\varphi)$.
The martingale $P_{s,t}\varphi(Z_s)$ and It\^o's isometry give $\Var_{\mu_t}(\varphi) = \Var_{\mu_0}(P_{0,t}\varphi) + 2 \int_0^t \E_{\mu_s} [\nabla(P_{s,t}\varphi)^\top A \nabla(P_{s,t}\varphi)] \,\dd s$.
Applying the initial Poincar\'e inequality and the derivative estimate gives
\begin{equation*}
    \Var_{\mu_t}(\varphi)
    \leq
    \left\{
        e^{-2\alpha t}C_{P,0}
        +
        \frac{
            1-e^{-2\alpha t}
        }{\alpha}
    \right\}
    \E_{\mu_t}
    [
        \nabla\varphi^\top
        A
        \nabla\varphi
    ].
\end{equation*}
The calculation extends from smooth bounded functions by approximation.
Apply this inequality to each component of $M^{-1/2} \nabla_\theta V(\theta_t,\cdot)$ and sum.
The sum of the derivative energies is $\E_{\mu_t} \| M^{-1/2} \nabla^2_{\theta z} V(\theta_t,Z) A^{1/2} \|_{\rm F}^2$.
A $d_\theta\times d_x$ matrix has at most $r_\star$ non-zero singular values, so this quantity is at most $r_\star L_{\theta z}^2$.
This proves \eqref{eq:dimension-sensitive-score-variance};  substitution into \eqref{eq:uniform-particle-optimisation} gives the stated particle bound.
For an (exact) posterior connection, $-\nabla_\theta V(\theta,z)=h_B(\theta,z+\zeta(\theta))=\bars_\theta$ is independent of $z$.
Hence $\nabla^2_{\theta z}V=0$ and we may take $L_{\theta z}=0$.
\end{proof}

\section{Additional Results and Proofs for \texorpdfstring{\Cref{sec:discrete}}{Sec. 6}}
\label[appendix]{app:discrete-proofs}

\subsection{Exact Posterior Transport}

\begin{proof}[Proof of \Cref{thm:exact-discrete}]
Smoothness and the parameter update give $f(\theta_{k+1})\leq f(\theta_k)-\eta_k(1-L\eta_k/2)\|\nabla f(\theta_k)\|_{M^{-1}}^2$.
Since $L\eta_k\leq1$, the P\L{} inequality implies $f(\theta_{k+1})-f^\star \leq (1-m\eta_k) \{f(\theta_k)-f^\star\}$.
Iteration proves the first result in \eqref{eq:discrete-f-kl-rate}.
For the transport step, invariance of relative entropy under a common invertible map gives
\begin{equation*}
    \KL(
        q_{k+1/2}
        \|
        \pi_{\theta_{k+1}}
    )
    =
    \KL(
        (\Phi_{\theta_k\to\theta_{k+1}})_\#q_k
        \|
        (\Phi_{\theta_k\to\theta_{k+1}})_\#
        \pi_{\theta_k}
    )
    =
    \KL(
        q_k
        \|
        \pi_{\theta_k}
    ).
\end{equation*}
Applying the contraction assumption to the subsequent inference update and iterating gives the second result in \eqref{eq:discrete-f-kl-rate}.
\end{proof}

Adding the marginal and posterior bounds in \Cref{thm:exact-discrete} gives a bound on the free-energy gap for varying step sizes and contraction factors.

\begin{corollary}
\label[corollary]{cor:exact-discrete-free-energy}
Under the hypotheses of \Cref{thm:exact-discrete}, for every $k\geq0$ we have
\begin{equation}
    \mathcal E(\theta_k,q_k)
    \leq
    \left\{
        \textstyle \prod_{\ell=0}^{k-1}
        (1-m\eta_\ell)
    \right\}
    \{f(\theta_0)-f^\star\}
    +
    \left\{
        \textstyle  \prod_{\ell=0}^{k-1}
        r_\ell
    \right\}
    \KL(q_0\|\pi_{\theta_0}).
    \label{eq:discrete-free-energy-rate}
\end{equation}
If $\eta_k\equiv\eta$ and $r_k\equiv r$, then
\begin{equation}
    \mathcal E(\theta_k,q_k)
    \leq
    \max\{1-m\eta,r\}^k
    \mathcal E(\theta_0,q_0).
    \label{eq:discrete-free-energy-geometric}
\end{equation}
\end{corollary}

\begin{proof}
Adding the two inequalities in \eqref{eq:discrete-f-kl-rate} gives \eqref{eq:discrete-free-energy-rate}.
For constant $\eta$ and $r$, bounding both products by $\max\{1-m\eta,r\}^k$ gives \eqref{eq:discrete-free-energy-geometric}.
\end{proof}

The transport inequality in \eqref{eq:extended-transport-bound} converts this free-energy bound into a bound on the distance to the set of minimisers.

\begin{corollary}
\label[corollary]{cor:exact-discrete-distance}
Under the hypotheses of \Cref{thm:exact-discrete}, suppose also that the transport bound \eqref{eq:extended-transport-bound} holds with constant $\lambda_0>0$.
Then, for every $k\geq0$,
\begin{equation*}
    d_0(
        (\theta_k,q_k),
        \mathcal Z_\star
    )^2
    \leq
    \frac2{\lambda_0}
    \left[
        \left\{
            \textstyle  \prod_{\ell=0}^{k-1}
            (1-m\eta_\ell)
        \right\}
        \{f(\theta_0)-f^\star\}
        +
        \left\{
            \textstyle \prod_{\ell=0}^{k-1}
            r_\ell
        \right\}
        \KL(q_0\|\pi_{\theta_0})
    \right].
\end{equation*}
\end{corollary}

\begin{proof}
Apply \eqref{eq:extended-transport-bound} to $(\theta_k,q_k)$ and substitute \eqref{eq:discrete-free-energy-rate}.
\end{proof}

\subsection{Euler Transport and Local Tracking}

To identify the leading error in a single Euler transport step, we compare the chosen field with a posterior connection.

\begin{lemma}
\label[lemma]{lem:euler-tracking-expansion}
Under the hypotheses of \Cref{prop:tracking-order}, let $\widetilde B_\theta$ be any admissible posterior connection.
Then, as $h\to0$,
\begin{equation}
    \int_{\mathsf X}
    \varphi
    \,\dd
    \left\{
        (T_h^B)_\#\pi_\theta
        -
        \pi_{\theta+ha}
    \right\}
    =
    h
    \int_{\mathsf X}
    \nabla_x\varphi^\top
    (B_\theta-\widetilde B_\theta)
    a
    \,\dd\pi_\theta
    +
    O(h^2).
    \label{eq:tracking-defect}
\end{equation}
If $B_\theta$ is a posterior connection, this reduces to
$
    \int_{\mathsf X}
    \varphi
    \,\dd
    \left\{
        (T_h^B)_\#\pi_\theta
        -
        \pi_{\theta+ha}
    \right\}
    =
    O(h^2).
$
\end{lemma}

\begin{proof}
Write $b(x)=B_\theta(x)a$ and let $X\sim\pi_\theta$.
Taylor's theorem, using $\E_{\pi_\theta}\|B_\theta(X)a\|^2<\infty$, gives $\E \varphi(X+hb(X)) = \E\varphi(X) + h \E[\nabla\varphi(X)^\top b(X)] + R_1(h)$, where $|R_1(h)| \leq \frac12 h^2 \|\nabla^2\varphi\|_\infty \E \|b(X)\|^2$.
Since $t\mapsto\E_{\pi_{\theta+ta}}\varphi$ has a locally bounded second derivative, the posterior expectation satisfies
\begin{equation*}
    \E_{\pi_{\theta+ha}}\varphi
    =
    \E_{\pi_\theta}\varphi
    +
    h
    \left.
        \frac{\dd}{\dd t}
        \E_{\pi_{\theta+ta}}\varphi
    \right|_{t=0}
    +
    R_2(h),
    \qquad
    R_2(h)=O(h^2).
\end{equation*}
The posterior-connection equation and integration by parts identify the first derivative as $\E_{\pi_\theta} [\nabla\varphi^\top \widetilde B_\theta a]$.
Subtracting proves \eqref{eq:tracking-defect}.
Taking $\widetilde B_\theta=B_\theta$ when $B_\theta$ is a posterior connection gives the second-order bound.
\end{proof}

\begin{proof}[Proof of \Cref{prop:tracking-order}]
For every admissible posterior connection $\widetilde B_\theta$, we have using Cauchy--Schwarz that
\begin{equation*}
    \left|
        \E_{\pi_\theta}
        [
            \nabla\varphi^\top
            (B_\theta-\widetilde B_\theta)a
        ]
    \right|^2
    \leq
    \E_{\pi_\theta}
    [
        \nabla\varphi^\top
        A
        \nabla\varphi
    ]
    \,
    a^\top
    \Gamma_{B\mid\widetilde B}
    (\theta,\pi_\theta)
    a.
\end{equation*}
Bounding the last quadratic form by $\|a\|_M^2\lambda_{\max}(M^{-1/2}\Gamma_{B\mid\widetilde B}M^{-1/2})$ and taking the infimum over $\widetilde B_\theta$ in \eqref{eq:tracking-defect} gives \eqref{eq:tracking-defect-bound}.
The $O(h^2)$ remainder comes from the two Taylor expansions and is independent of the comparator.
\end{proof}

For $B_\theta=0$, the leading discrepancy in \eqref{eq:tracking-defect} is $-h\,\left.\frac{\dd}{\dd s}\E_{\pi_{\theta+sa}}[\varphi]\right|_{s=0}$.
The expansion describes the error in a smooth test-function expectation after one transport step.

\subsection{Time-Discretisation Estimates for the Sequential Scheme}
\label[subappendix]{app:sequential-discretisation}

In \Cref{sec:fully-discrete-translation}, we bounded the parameter error of the sequential scheme.
Here we couple the particles to draws from the translated optimal posterior and obtain an explicit discretisation bound for the joint state.
For the translation class, set $Z_k^{i,N,h} = X_k^{i,N,h} - \zeta(\theta_k^{N,h})$.
A parameter step of size $h$, followed by the exact finite translation and one ULA step of size $h$, is equivalent to the update scheme
\begin{align}
    \theta_{k+1}^{N,h}
    &=
    \theta_k^{N,h}
    -
    \frac hN
    \sum_{i=1}^N
    M^{-1}
    \nabla_\theta
    V(
        \theta_k^{N,h},
        Z_k^{i,N,h}
    ),
    \label{eq:sequential-translated-theta}\\
    Z_{k+1}^{i,N,h}
    &=
    Z_k^{i,N,h}
    -
    hA
    \nabla_z
    V(
        \theta_{k+1}^{N,h},
        Z_k^{i,N,h}
    )
    +
    \sqrt{2hA}\,
    \varepsilon_k^i,
    \label{eq:sequential-translated-latent}
\end{align}
where the $\varepsilon_k^i \sim N(0,I_{d_x})$ are independent.
For affine $\zeta$, the finite translation is exactly the Euler connection transport.
For nonlinear $\zeta$, replacing it by Euler transport introduces the additional Taylor remainder $D\zeta(\theta_k)\Delta\theta_k - \{\zeta(\theta_{k+1}) - \zeta(\theta_k) \}$.

Let $L_{\theta z}$ be any constant satisfying $\|M^{-1/2}\nabla_{\theta z}^2V(\theta,z)A^{1/2}\|_{\mathrm{op}}\leq L_{\theta z}$ uniformly, and let $(\theta^\dagger,z^\dagger)$ denote the unique minimiser of $V$.
Define
\begin{equation*}
    \begin{gathered}
        Q_0
        =
        \frac L\alpha
        \max\left\{
            \|\theta_0-\theta^\dagger\|_M^2
            +
            \E
            \|Z_0-z^\dagger\|_{A^{-1}}^2,
            \frac{
                2d_x
            }{
                \alpha
                \kappa(L_{\theta z}/L)
            }
        \right\},
        \qquad 
        D_0
        =
        d_\zeta(
            (\theta_0,q_0),
            (\theta^\star,\pi_{\theta^\star})
        ).
    \end{gathered}
\end{equation*}
Let $\bar{\mathcal V}$ be a uniform upper bound on $\mathcal V_t$.
For $0<h\leq L^{-1}$, set
\begin{equation}
    \mathfrak d_{1/2}(h)
    =
    \frac{
        2L\sqrt{2d_x}
    }{
        3\alpha
    }
    \sqrt h
    +
    \frac{
        L(L/2+L_{\theta z})
        \sqrt{Q_0}
    }{
        \alpha
    }
    h.
    \label{eq:explicit-discretisation-half}
\end{equation}
The next result extends the parameter estimate to the translated latent variables, with the same optimisation, particle and discretisation terms.

\begin{proposition}
\label[proposition]{prop:sequential-joint-coupling}
Under the hypotheses of \Cref{thm:fully-discrete-connection}, fix $k\geq0$.
Then the sequential iterates can be coupled to independent draws $Z_k^{\star,1},\ldots,Z_k^{\star,N}$ from the translated optimal posterior such that
\begin{equation}
    \Big\{
        \E
        \|\theta_k^{N,h}-\theta^\star\|_M^2
        +
        \frac1N
        \sum_i
        \E
        \|Z_k^{i,N,h}-Z_k^{\star,i}\|_{A^{-1}}^2
    \Big\}^{1/2}
    \leq
    e^{-\alpha kh}D_0
    +
    \frac{
        \sqrt{\bar{\mathcal V}}
    }{
        \alpha\sqrt N
    }
    (1-e^{-\alpha kh})
    +
    \mathfrak d_{1/2}(h).
    \label{eq:fully-discrete-joint-error}
\end{equation}
\end{proposition}

\begin{proof}
We combine contraction of the Euler map with a local discretisation estimate for the sequential update, following the approach used for \PGD{} and interacting Langevin schemes \citep{caprio2025error,akyildiz2025interacting}.
For a particle state, introduce the rescaled variables $Y=(u,v_1,\ldots,v_N)=(M^{1/2}\theta,N^{-1/2}A^{-1/2}z_1,\ldots,N^{-1/2}A^{-1/2}z_N)$, and define
\begin{equation*}
    F_N(Y)
    =
    \frac1N
    \sum_{i=1}^N
    V(
        M^{-1/2}u,
        \sqrt N A^{1/2}v_i
    ).
\end{equation*}
Then $\alpha I \preceq \nabla^2F_N \preceq LI$, its mixed derivative between $u$ and the stacked latent variables has operator norm at most $L_{\theta z}$, and the transformed particle SDE is $\dd Y_t = -\nabla F_N(Y_t)\,\dd t + \mathsf S_N\,\dd W_t$ with $\mathsf S_N = \diag(0_{d_\theta\times d_\theta}, \sqrt{2/N}\,I_{Nd_x})$.
In particular, $\tr(\mathsf S_N\mathsf S_N^\top) = 2d_x$.

Let $y^\dagger$ be the minimiser of $F_N$.
Write the simultaneous deterministic Euler map as $T_h(y)=y-h\nabla F_N(y)$ and the deterministic sequential map in \eqref{eq:sequential-translated-theta}--\eqref{eq:sequential-translated-latent} as $\Psi_h$.
The Hessian bounds and $h\leq L^{-1}$ give
\begin{equation}
    \|T_h(y)-T_h(y')\|
    \leq
    (1-\alpha h)
    \|y-y'\|.
    \label{eq:euler-map-contraction-proof}
\end{equation}
Only the latent drift differs between $\Psi_h$ and $T_h$.
Writing $R_h=\Psi_h-T_h$, the mixed-Hessian bound gives
\begin{equation}
    \|R_h(y)\|
    \leq
    h^2
    L_{\theta z}
    \|\nabla_uF_N(y)\|
    \leq
    h^2
    LL_{\theta z}
    \|y-y^\dagger\|.
    \label{eq:sequential-remainder-proof}
\end{equation}
To control moments without a stronger step-size restriction, use descent of $F_N$ under the two successive block updates.
Writing $y=(u,v)$, $g_u=\nabla_uF_N(y)$, and $g_v^+ = \nabla_vF_N(u-hg_u,v)$, smoothness gives $F_N(\Psi_h(y)) \leq F_N(y) - h(1-Lh/2) \{\|g_u\|^2 + \|g_v^+\|^2 \}$.

Since $\|\nabla_vF_N(y)-g_v^+\| \leq hL_{\theta z}\|g_u\|$, the quadratic-form inequality defining $\kappa$ implies $\|g_u\|^2+\|g_v^+\|^2 \geq \kappa(hL_{\theta z}) \|\nabla F_N(y)\|^2$.
Set $\kappa_\star = \kappa(L_{\theta z}/L)$.
For $h\leq L^{-1}$, monotonicity of $\kappa$ and the P\L{} inequality for $F_N$ yield $F_N(\Psi_h(y)) - F_N(y^\dagger) \leq (1-\alpha h\kappa_\star) \{F_N(y)-F_N(y^\dagger) \}$.
The Gaussian increment has mean zero and conditional second moment $2d_xh$, so its expected contribution to the potential is at most $Ld_xh$.
Consequently, $\E \{F_N(Y_{k+1}^h) - F_N(y^\dagger) \} \leq (1-\alpha h\kappa_\star) \E \{F_N(Y_k^h) - F_N(y^\dagger) \} + Ld_xh$.
The Hessian bounds then give $\sup_k \E\|Y_k^h-y^\dagger\|^2 \leq Q_0$.

The continuous process similarly satisfies $\frac{\dd}{\dd t} \E \|Y_t-y^\dagger\|^2 \leq -2\alpha \E \|Y_t-y^\dagger\|^2 + 2d_x$, so its second moments are also bounded by $Q_0$.
Couple $Y_k^h$ and $Y_{kh}$ using the same initial condition and Brownian increments.
The exact SDE step can be written $Y_{(k+1)h} = T_h(Y_{kh}) + \mathsf S_N (W_{(k+1)h}-W_{kh}) + J_k$, where $J_k = - \int_{kh}^{(k+1)h} \{\nabla F_N(Y_s) - \nabla F_N(Y_{kh}) \} \,\dd s$.
The moment bound gives, for $0\leq s\leq h$, $(\E \|Y_{kh+s}-Y_{kh}\|^2)^{1/2} \leq L\sqrt{Q_0}\,s + \sqrt{2d_xs}$.
Hence
\begin{equation}
    (
        \E
        \|J_k\|^2
    )^{1/2}
    \leq
    \frac12
    L^2\sqrt{Q_0}\,h^2
    +
    \frac23
    L\sqrt{2d_x}\,h^{3/2}.
    \label{eq:local-rms-error-proof}
\end{equation}
Set $E_k = (\E\|Y_k^h-Y_{kh}\|^2)^{1/2}$.
Combining \eqref{eq:euler-map-contraction-proof}--\eqref{eq:local-rms-error-proof} gives $E_{k+1} \leq (1-\alpha h)E_k + L(L/2+L_{\theta z}) \sqrt{Q_0}\,h^2 + \frac23 L\sqrt{2d_x}\,h^{3/2}$.
Since $E_0=0$, summing the geometric series gives $E_k\leq\mathfrak d_{1/2}(h)$ uniformly in $k$ and $N$.

It remains to compare the continuous particles with the optimum.
Couple each initial population latent variable optimally with a draw from the translated optimal posterior, independently across particles, and use the same Brownian motion within each pair.
Population contraction gives a root-mean-square joint error at most $e^{-\alpha kh}D_0$.
By \eqref{eq:uniform-particle-variance}, the interacting particles differ from independent population copies by at most $\sqrt{\bar{\mathcal V}} (1-e^{-\alpha kh})/ (\alpha\sqrt N)$.
The triangle inequality for the three couplings gives \eqref{eq:fully-discrete-joint-error}.
\end{proof}

\begin{proof}[Proof of \Cref{thm:fully-discrete-connection}]
Dropping the non-negative latent term from the left-hand side of \eqref{eq:fully-discrete-joint-error} gives \eqref{eq:fully-discrete-error}.
\end{proof}

Finally, a bound on the derivative of the weighted latent Laplacian of $V$ improves the discretisation term from $O(\sqrt h)$ to $O(h)$.

\begin{corollary}
\label[corollary]{cor:first-order-discretisation}
Under the hypotheses of \Cref{prop:sequential-joint-coupling}, suppose also that $V\in C^3$ and that $H_\Delta=\sup_{\theta,z}\|\nabla_{(\theta,z)}\tr(A\nabla^2_{zz}V(\theta,z))\|_{\mathsf D^{-1}}<\infty$, where $\mathsf D=\diag(M,A^{-1})$.
Set $C_\Delta=(L^2/2+LL_{\theta z})\sqrt{Q_0}+H_\Delta/2$.
Then the joint bound \eqref{eq:fully-discrete-joint-error} and the parameter bound \eqref{eq:fully-discrete-error} hold for every $k\geq0$ with $\mathfrak d_{1/2}(h)$ replaced by
\begin{equation*}
    \mathfrak d_1(h)
    =
    h
    \left\{
        \frac{C_\Delta^2}{\alpha^2}
        +
        \frac{2L^2d_x}{\alpha}
        +
        \frac{
            2L^4Q_0h
        }{
            3\alpha
        }
    \right\}^{1/2}.
\end{equation*}
\end{corollary}

\begin{proof}
Use the notation and moment bounds from the proof of \Cref{prop:sequential-joint-coupling}.
Set $b_N=-\nabla F_N$ and let $\mathscr L_N$ denote the generator of the rescaled particle SDE.
The Hessian bound gives $\|Db_N\|_{\rm op}\leq L$.
Moreover, $\mathscr L_Nb_N = (Db_N)b_N + \frac1N \sum_{i=1}^N \Delta_{v_i}b_N$.
For the parameter component, the second term is the average of $-M^{-1/2} \nabla_\theta \tr(A\nabla_{zz}^2V)$ over the particles.
For latent component $i$, it is $-N^{-1/2} A^{1/2} \nabla_z \tr(A\nabla_{zz}^2V)$.
Jensen's inequality and the condition on the third derivative therefore bound the norm of this entire vector by $H_\Delta$, independently of $N$.
Hence $(\E \| \mathscr L_Nb_N(Y_t) \|^2)^{1/2} \leq L^2\sqrt{Q_0} + H_\Delta$.

Let $\mathcal G_{kh}$ denote the history of the coupled systems up to time $kh$.
It\^o's formula applied to $b_N$, followed by conditional expectation, gives
\begin{equation}
    (
        \E
        \|
            \E[
                J_k
                \mid
                \mathcal G_{kh}
            ]
        \|^2
    )^{1/2}
    \leq
    \frac12
    (
        L^2\sqrt{Q_0}
        +
        H_\Delta
    )
    h^2.
    \label{eq:local-mean-error-proof}
\end{equation}
Furthermore, $\E \| J_k - \E[J_k \mid \mathcal G_{kh}] \|^2 \leq \E\|J_k\|^2 \leq 2L^2d_xh^3 + \frac23 L^4Q_0h^4$.
The measurable part of the one-step error is orthogonal in expectation to this centred remainder.
Writing $a=1-\alpha h$ and using $(ax+b)^2 \leq ax^2+b^2/(1-a)$ for $x,b\geq0$, together with \eqref{eq:euler-map-contraction-proof}, \eqref{eq:sequential-remainder-proof}, and \eqref{eq:local-mean-error-proof}, gives $E_{k+1}^2 \leq (1-\alpha h) E_k^2 + \frac{C_\Delta^2}{\alpha} h^3 + 2L^2d_xh^3 + \frac23 L^4Q_0h^4$.
Summing the geometric series gives $E_k\leq\mathfrak d_1(h)$.
Combining this estimate with the population and particle couplings gives the stated bound.
\end{proof}

\begin{proof}[Proof of \Cref{cor:exact-translation-discrete}]
For a posterior connection, $-\nabla_\theta V(\theta,z) = h_B(\theta, z+\zeta(\theta)) = \bars_\theta$ for every $z$.
Thus $\nabla_\theta V(\theta,z) = \nabla f(\theta)$ independently of $z$, so the empirical parameter step is exact gradient descent.
Differentiating and using the Hessian bound in \Cref{thm:translation-contraction} gives $\alpha M \preceq \nabla^2f \preceq LM$.
The map $\theta \mapsto \theta-hM^{-1}\nabla f(\theta)$ is therefore $(1-\alpha h)$-Lipschitz in the $M$ norm for $0<h\leq L^{-1}$.
Applying this contraction against its fixed point $\theta^\star$ proves \eqref{eq:exact-translation-discrete-parameter}.
\end{proof}

\section{Additional Details for \texorpdfstring{\Cref{sec:conditioning}}{Sec. 7}}
\label[appendix]{app:conditioning-proof}

\subsection{Local Schur-Complement Interpretation}
\label[subappendix]{sec:local-schur}
The Gaussian example in \Cref{ex:quadratic-conditioning} is a special case of a more general local calculation.
Let $F(\theta,z)$ be twice continuously differentiable and suppose that, near the point of interest, there is a differentiable function $z_\star(\theta)$ satisfying
$
\nabla_zF(\theta,z_\star(\theta))
=
0
$
with
$
H_{zz}
=
\nabla_z^2F(
    \theta,
    z_\star(\theta)
)
\succ0.
$
Write
$
H_{\theta\theta},
H_{\theta z},
H_{z\theta},
H_{zz}
$
for the corresponding Hessian blocks.
The implicit-function theorem then gives the local response
\begin{equation*}
    B_{\mathrm{loc}}
    :=
    \frac{
        \dd z_\star(\theta)
    }{
        \dd\theta
    }
    =
    -H_{zz}^{-1}
    H_{z\theta},
\qquad
    S
    :=
    H_{\theta\theta}
    -
    H_{\theta z}
    H_{zz}^{-1}
    H_{z\theta}.
\end{equation*}
The matrix $S$ is the Hessian of the profiled objective
$
\theta
\mapsto
F(\theta,z_\star(\theta)).
$
Moreover, for parameter and latent directions $a$ and $v$,
\begin{equation*}
    \begin{pmatrix}
        a\\
        v
    \end{pmatrix}^{\!\top}
    H
    \begin{pmatrix}
        a\\
        v
    \end{pmatrix}
    =
    a^\top Sa
    +
    (v-B_{\mathrm{loc}}a)^\top
    H_{zz}
    (v-B_{\mathrm{loc}}a).
\end{equation*}
Thus, the local quadratic form separates into curvature along the profiled objective and residual latent motion after subtracting the response $B_{\mathrm{loc}}a$.
This is exactly the structure of the connection metric.
When $z$ parameterises a latent family containing the minimising posterior, the profiled objective coincides with $f$, and $B_{\mathrm{loc}}$ describes the local response of that posterior representation to changes in $\theta$.
This gives a finite-dimensional explanation of why a connection can remove parameter--latent coupling that cannot be removed by separate preconditioning.

\subsection{Missing Information in the Diffusivity Problem}
\label[subappendix]{app:diffusivity-missing-information}
\begin{proof}[Proof of the bound]
Differentiating $f'(\theta)=-\E_{\pi_\theta}[s_\theta]$ at $\theta=\thetaopt$ gives $I_{\mathrm c}-I_{\mathrm o}=\Var_{\pi_{\thetaopt}}(s_{\thetaopt})$.
At $\theta=\thetaopt$, write $P=K_\theta^\top Q^{-1}K_\theta$, $C=C_\theta$ and $D=C^{1/2}PC^{1/2}$.
Since $\partial_\theta K_\theta=K_\theta$, the score $s_\theta(x)$ is $-x^\top Px$ plus an affine function of $x$.
Writing $X=m_\theta+C^{1/2}Z$ with $Z\sim N(0,\Id)$, the quadratic term in $Z$ is $-Z^\top DZ$ and is uncorrelated with the linear term by Gaussian symmetry.
Diagonalising $D$ gives $\Var(Z^\top DZ)=2\tr(D^2)$, so $I_{\mathrm c}-I_{\mathrm o}\geq 2\tr(D^2)$.
Since $C^{-1}=P+O^\top R^{-1}O$, we have $D=\Id-C^{1/2}O^\top R^{-1}OC^{1/2}$.
The subtracted matrix has rank at most $d_y$, so $D$ has at least $d-d_y$ eigenvalues equal to one.
Hence $I_{\mathrm c}-I_{\mathrm o}\geq 2(d-d_y)$.
\end{proof}

\section{Additional Numerical Experiments and Details}
\label[appendix]{app:additional-experiments}
\label[appendix]{app:experimental-setup}

\makeatletter
\renewcommand{\proselabel}[1]{%
  \par
  \if@nobreak\else\addvspace{\medskipamount}\fi
  \noindent\emph{#1}\ }
\makeatother

We now provide full details of the experiments in \Cref{sec:experiments}, as well as several additional experiments.

\subsection{A Gaussian Illustration}
\label[subappendix]{app:gaussian-illustration}

\proselabel{Model.}
We consider $X_j\mid\theta\sim N(\theta,\tau^2)$ and $Y_j\mid X_j\sim N(X_j,\sigma^2)$ independently for $j=1,\ldots,d$.
The posterior-tracking experiment uses $\tau^2=\sigma^2=1$, and the coupling sweep uses $\tau^2+\sigma^2=2$.
The complete-data parameter score and the latent score are
\begin{equation*}
    s_\theta(x)=\sum_{j=1}^d\frac{x_j-\theta}{\tau^2},
    \qquad
    r_\theta(x)=\frac{\theta\mathbf{1}_d-x}{\tau^2}+\frac{y-x}{\sigma^2}.
\end{equation*}
Let $\rho^2=\sigma^2/(\tau^2+\sigma^2)$ and $c=\tau^2\sigma^2/(\tau^2+\sigma^2)=\rho^2\tau^2$.
The posterior is given by $\pi_\theta=N(m_\theta,C)$, with
\begin{equation*}
    m_\theta=\rho^2\theta\mathbf{1}_d+(1-\rho^2)y,
    \qquad
    C=cI_d,
\end{equation*}
so that $r_\theta(x)=-C^{-1}(x-m_\theta)$.
Integrating out $X_j$ gives $Y_j\mid\theta\sim N(\theta,\tau^2+\sigma^2)$.
Hence the marginal score is $\bars_\theta=d(\bar y-\theta)/(\tau^2+\sigma^2)$, and the MMLE is $\thetaopt=\bar y$.
The observed and complete-data information are
\begin{equation*}
    I_{\mathrm o}=\frac{d}{\tau^2+\sigma^2},
    \qquad
    I_{\mathrm c}=\frac{d}{\tau^2},
\end{equation*}
so that $1-I_{\mathrm o}/I_{\mathrm c}=\rho^2$ is the fraction of missing information.
For $\tau^2=\sigma^2=1$, we have $\rho^2=c=1/2$, $I_{\mathrm o}=d/2$ and $I_{\mathrm c}=d$.

\proselabel{Coupling.}
Restricting the latent law to $q=N(m,C)$, the free energy is, up to an additive constant, given by
\begin{equation*}
    \Fcal(\theta,m)
    =
    \frac{I_{\mathrm o}}{2}(\theta-\thetaopt)^2
    +
    \frac{1}{2c}\|m-m_\theta\|^2.
\end{equation*}
Since $\partial_\theta m_\theta=\rho^2\mathbf{1}_d$, its Hessian has blocks
\begin{equation*}
    H_{11}=I_{\mathrm o}+\frac{\rho^4d}{c}=I_{\mathrm c},
    \qquad
    H_{12}=-\frac{\rho^2}{c}\mathbf{1}_d^\top=-\frac{1}{\tau^2}\mathbf{1}_d^\top,
    \qquad
    H_{22}=c^{-1}I_d.
\end{equation*}
Thus $\rho(H)^2=H_{12}H_{22}^{-1}H_{21}/H_{11}=(dc/\tau^4)/(d/\tau^2)=\rho^2$, and \Cref{thm:product-lower-bound} gives the best product condition number $\kappa=(1+\rho)/(1-\rho)$.
In particular, $\kappa=3+2\sqrt2\approx5.83$ when $\tau^2=\sigma^2=1$.

\proselabel{Connections.}
The posterior connection is the constant field $B^\star=\partial_\theta m_\theta=\rho^2\mathbf{1}_d$, which has zero divergence.
The corrected score is therefore
\begin{equation*}
    h_{B^\star}(\theta,x)
    =
    s_\theta(x)+(B^\star)^\top r_\theta(x)
    =
    \sum_{j=1}^d\biggl[\frac{x_j-\theta}{\tau^2}+\rho^2\biggl(\frac{\theta-x_j}{\tau^2}+\frac{y_j-x_j}{\sigma^2}\biggr)\biggr]
    =
    \frac{d(\bar y-\theta)}{\tau^2+\sigma^2}
    =
    \bars_\theta,
\end{equation*}
since the coefficient of each $x_j$ is $\tau^{-2}-\rho^2(\tau^{-2}+\sigma^{-2})=0$.
For $\tau^2=\sigma^2=1$, this reduces to $h_{B^\star}(\theta,x)=d(\bar y-\theta)/2$.

\proselabel{Mean dynamics.}
All methods use step size $h$ for both the parameter update and the ULA step at the updated parameter, and latent mobility $A=\lambda C$.
Using the fact that $r_\theta(x)=-C^{-1}(x-m_\theta)$, each ULA step then contracts the particle mean towards the current posterior mean by the factor $1-\gamma$, with $\gamma=h\lambda$.
Write $e_k=\theta_k-\thetaopt$ and $\bar u_k=d^{-1}\mathbf{1}_d^\top(\bar X_k-m_{\theta_k})$ for the average lag of the particle mean $\bar X_k=N^{-1}\sum_iX_k^i$.
Since $s_\theta$ is affine,
\begin{equation*}
    \frac1N\sum_{i=1}^Ns_{\theta_k}(X_k^i)=I_{\mathrm c}\{\bar u_k-(1-\rho^2)e_k\}.
\end{equation*}
The \sPGD{} update with $M=I_{\mathrm c}$ moves the posterior mean by $\rho^2(\theta_{k+1}-\theta_k)\mathbf{1}_d$ but leaves the particles in place.
Since all updates are affine in the parameter and particles, with independent mean-zero innovations, the expectations of $(e_k,\bar u_k)$ satisfy
\begin{equation}
    \begin{pmatrix}\E e_{k+1}\\ \E\bar u_{k+1}\end{pmatrix}
    =
    \begin{pmatrix}
        1-h(1-\rho^2) & h\\
        (1-\gamma)h\rho^2(1-\rho^2) & (1-\gamma)(1-h\rho^2)
    \end{pmatrix}
    \begin{pmatrix}\E e_k\\ \E\bar u_k\end{pmatrix},
    \qquad
    \E\bar u_0=0,
    \label{eq:gaussian-pgd-mean}
\end{equation}
where $\E\bar u_0=0$ because the particles are initialised from $\pi_{\theta_0}$.
At equilibrium ($\bar u_k=0$), the parameter update is therefore shrunk by the factor $1-\rho^2$, and the parameter step itself creates the lag $-(1-\gamma)\rho^2(\theta_{k+1}-\theta_k)$.
The matrix in \eqref{eq:gaussian-pgd-mean} has determinant $(1-\gamma)(1-h)$.
Writing $\varepsilon=1-\rho^2$, its largest eigenvalue is
\begin{equation*}
    \lambda_{\max}=1-\frac{\gamma h\varepsilon}{1-(1-\gamma)(1-h)}+O(\varepsilon^2).
\end{equation*}
The number of updates needed to reduce the expected parameter error by a factor of $100$ thus grows like $\log(100)\{1-(1-\gamma)(1-h)\}/(\gamma h\varepsilon)$.
Since $\varepsilon=4\kappa/(1+\kappa)^2$, this grows linearly in $\kappa$ for large $\kappa$.
With the exact connection, transport moves every particle by $\rho^2(\theta_{k+1}-\theta_k)\mathbf{1}_d$, so the lag is unchanged by the parameter step and $\E\bar u_k=0$ for all $k$.
Since $h_{B^\star}=\bars_\theta$, the parameter update is
$e_{k+1}=(1-hI_{\mathrm o}/M)e_k$ for every particle configuration, as in \Cref{cor:exact-translation-discrete}.

\proselabel{Posterior tracking settings.}
We take $d=100$, generate $X_j\sim N(1,1)$ and $Y_j\mid X_j\sim N(X_j,1)$, giving $\thetaopt=\bar y=0.926$, and initialise all methods at $\theta_0=0$ with $N=32$ independent draws from $\pi_{\theta_0}$.
All methods use $h=0.5$, $M=d=I_{\mathrm c}$ and $A=0.05I_d=0.1C$, so that $\gamma=0.05$.
The fitted connection is a constant multiple of $\mathbf{1}_d$, fitted with four-fold cross-fitting and ridge $0.003$.
We report averages over $128$ paired runs.
With these values, \eqref{eq:gaussian-pgd-mean} has eigenvalues $0.976$ and $0.487$, compared with the contraction factor $1-hI_{\mathrm o}/M=1-h/2=0.75$ of the exact connection.
The expected parameter after $16$ updates is therefore $0.590$ for \sPGD{} and $\thetaopt(1-0.75^{16})=0.917$ with the exact connection.
For \sPGD{}, the projected $W_2$ distance (in the population limit) %
peaks at $1.93$ after five updates, and equals $1.91$ after four updates and $0.19$ after $100$ updates.
The corresponding mean projected $W_2$ distances measured in \Cref{fig:gaussian-illustration} are $1.92$ and $0.27$, the difference reflecting the finite-particle distance of $0.20$ already present at initialisation.

\proselabel{Coupling sweep settings.}
We vary $\sigma^2\in(0,2)$ with $\tau^2=2-\sigma^2$, so that $I_{\mathrm o}=d/2$ and $\rho^2=\sigma^2/2$.
We retain $h=0.5$ and $N=32$, and initialise the particles from $\pi_{\theta_0}$ with $\theta_0=0$.
We take $A=0.1C$, so that $\gamma=0.05$ for every $\rho$.
The parameter metric is $M=I_{\mathrm c}=d/\tau^2$ for \sPGD{} and $M=I_{\mathrm o}$ for both \ConnPGD{} variants.
With the exact connection, the expected parameter error is then $e_k=2^{-k}e_0$, which falls below $1\%$ of $\abs{e_0}$ after $\lceil\log_2100\rceil=7$ updates.
For \sPGD{} and the exact connection, the counts in \Cref{fig:gaussian-conditioning}(c) are the smallest $k$ such that the expected parameter error from \eqref{eq:gaussian-pgd-mean} stays below $0.01\abs{e_0}$ thereafter.
For the fitted connection, we apply the same rule to the parameter averaged over $128$ runs.
For \sPGD{}, this gives $162$ updates at $\kappa=5.83$ and $6{,}214$ at $\kappa=256$.
Meanwhile, the asymptotic expression above gives approximately $6{,}240$ at $\kappa=256$.
Panels (a) and (b) plot the first four updates of the expected dynamics on contours of $\Fcal(\theta,m)$, restricted to latent means $m=m_{\thetaopt}+\mu\mathbf{1}_d$ and plotted in the coordinates $(\theta,\bar m)$, where $\bar m=d^{-1}\mathbf{1}_d^\top m$.
The dotted curve is the posterior-mean path $\bar m=\bar m_\theta$.

\subsection{Diffusivity Estimation}
\label[subappendix]{app:diffusivity-setup}

\proselabel{Model and data.}
We use linear finite elements on $(0,1)$ with zero Dirichlet boundary conditions, eliminating both endpoints.
We assemble the load for the forcing $20\sin(4\pi x)$ by four-point Gauss--Legendre quadrature on each cell, and the model-error covariance $Q$ by the corresponding double quadrature against the hat functions, using a squared-exponential kernel with covariance prefactor $3$ and length scale $0.02$ and adding $10^{-10}I$ after assembly.
On the mesh with $d=65$ interior degrees of freedom, we generate $y=OK^{-1}b+r$ at $x_j=j/33$ for $j=1,\ldots,32$, with $r\sim N(0,0.005^2 I)$.
Thus the synthetic data use the mean forcing at $\theta=0$, while the fitted marginal model integrates over the forcing error with covariance $Q$.
We use the same observations on every mesh.

\proselabel{General settings.}
All methods are initialised at $\theta=1.5$, with $N=32$ particles at zero, and use latent mobility $A=C_\theta$.
The exact Gaussian control keeps the same \sPGD{} parameter update and conditional-mean retention $1-\delta$, and uses innovation covariance $\delta(2-\delta)C_\theta$ at the updated parameter, so the particle transition preserves the fixed-parameter posterior.

\proselabel{Step sizes.}
In \Cref{fig:statfem-diffusivity}(a), $M=1$ and $\eta=\delta=10^{-3}$, with $20{,}000$ parameter updates. 
For warm-start \sPGD{}, there are $1{,}000$ preliminary particle updates at fixed $\theta$.
Panels (b) and (c) use $\eta=\delta=0.05$, with $M=I_{\mathrm c}$ for \sPGD{} and $M=I_{\mathrm o}$ for \ConnPGD{}, evaluated at the marginal MAP on each mesh, and $600$ updates.

\proselabel{Evaluation.}
Panels (a) and (b) use ten paired seeds and report the first parameter update from which every subsequent iterate through the specified horizon lies within $0.02$ of $\thetaopt$.
Panel (c) uses five paired seeds at $d=65,129,257,513$ and reports the median and range of $|\bar\theta-\thetaopt|$, where $\bar\theta$ averages updates $2{,}001$--$8{,}000$ within each seed.

\subsection{Performance Across Latent Variable Models}
\label[subappendix]{app:broad-experiment-details}

\proselabel{Models and data.}
\Cref{tab:broad-models} summarises the 13 tasks reported in \Cref{fig:restored-broad}.
In the logistic regression rows, $X$ is the coefficient vector and $Y_i\mid X\sim\operatorname{Bernoulli}(s(a_i^\top X))$ for covariates $a_i$. 
Throughout, we take $s(u)=(1+e^{-u})^{-1}$.

\noindent\begin{minipage}{\linewidth}
\small
\setlength{\tabcolsep}{4pt}
\captionsetup{hypcap=false}
\captionof{table}{Models, fitted parameters and evaluation targets for the 13 tasks.}
\label{tab:broad-models}
\noindent
\begin{tabularx}{\linewidth}{@{}>{\raggedright\arraybackslash}p{.2\linewidth}>{\raggedright\arraybackslash}X>{\raggedright\arraybackslash}p{.2\linewidth}@{}}
\toprule
Task and parameter & Model & Evaluation target \\
\midrule
Gaussian hierarchy \newline $\theta$ &
$X_j\sim N(\theta,12^2)$ and $Y_j\mid X_j\sim N(X_j,1)$ for 100 coordinates.
See also \citet{lim2024momentum}. &
Analytic MLE \\
\addlinespace[14pt]
Nonlinear factor \newline $\theta$ &
$X_i\sim N(0,1)$ and $Y_i\mid X_i\sim N(e^\theta X_i,0.5^2)$ for 200 observations with log loading $\theta$. &
Analytic MLE \\
\addlinespace[14pt]
Diabetes RFF \newline $\log\tau,\log\sigma$ &
$X\sim N(0,\tau^2 I)$ and $Y_i\mid X\sim N(\phi_i^\top X,\sigma^2)$ with 128 fixed random Fourier features on the diabetes data of \citet{efron2004least}. &
MLE from the Gaussian marginal likelihood \\
\addlinespace[14pt]
Logistic--normal \newline $\theta$ &
$X_i\sim N(\theta,1.5^2)$ and $Y_i\mid X_i\sim\operatorname{Bernoulli}(s(X_i))$ for 200 observations generated at $\theta=0.7$. &
MLE by quadrature \\
\addlinespace[14pt]
Synthetic logistic \newline $\theta\in\mathbb R^3$ &
Logistic regression with $X\sim N(\theta,0.1^2 I_3)$ and 900 observations.
Adapted from \citet[Sec.~6.1]{akyildiz2025interacting}. &
MLE by tensor quadrature \\
\addlinespace[14pt]
Wisconsin \newline $\theta$ &
Logistic regression with $X\sim N(\theta\mathbf{1}_9,5I_9)$ on 546 training cases from the original Wisconsin breast cancer data \citep{wolberg1990multisurface,kuntz2023particle}. &
Marginal-score root by Sobol importance sampling \\
\addlinespace[14pt]
GLMMs \newline $\mu,\log\tau$ &
$X_g\sim N(\mu,\tau^2)$ and $Y_g\mid X_g\sim\operatorname{Binomial}(n_g,s(X_g))$ for 40 groups.
Sparse groups have 2--5 trials, dense groups 30--60, and the mixed design has 20 of each. &
MLE by groupwise quadrature \\
\addlinespace[14pt]
CBPP \newline $\beta_1,\ldots,\beta_4,\log\tau$ &
$X_g\sim N(0,\tau^2)$ and $Y_{gt}\mid X_g\sim\operatorname{Binomial}(n_{gt},s(\beta_t+X_g))$ for 15 herds and four periods in the \texttt{lme4} cattle-disease data \citep{bates2015fitting}. &
MLE by herdwise quadrature \\
\addlinespace[14pt]
Laplace logistic \newline $\theta$ &
Logistic regression with 900 observations and 50 independent $\operatorname{Laplace}(\theta,1)$ coefficients.
Adapted from \citet{corderoencinar2025proximal}.
Fitted with Moreau smoothing ($\lambda=0.05$). &
Marginal-score root by MALA \\
\addlinespace[14pt]
Student-$t$ regression \newline $\log\sigma^2,\log\alpha,\log\nu$ &
$X\sim N(0,\alpha^{-1}I_8)$ and $Y_i=a_i^\top X+\sigma T_i$ for 500 observations with independent $T_i\sim t_\nu$.
Adapted from \citet{cuin2025jala}.
We add $0.1\nu$ to the negative log marginal likelihood.
&
Penalised marginal-score root by MALA \\
\addlinespace[14pt]
Digits neural \newline Two log prior scales &
We train on a stratified sample of 240 images of digits 4 and 9.
Pixels are divided by 16 and standardised using training-set means and standard deviations, with unit scale assigned to constant pixels.
For a standardised image $a\in\mathbb{R}^{64}$, the class probabilities are $\operatorname{softmax}(W_2\tanh(W_1a))$, with $W_1\in\mathbb{R}^{20\times64}$ and $W_2\in\mathbb{R}^{2\times20}$.
The network has 20 tanh hidden units and 1,320 weights with layer-specific zero-mean Gaussian priors.
We assign independent $N(0,1)$ hyperpriors to the log prior standard deviations and use the marginal MAP objective.
&
Marginal MAP estimated by Hamiltonian Monte Carlo \\
\bottomrule
\end{tabularx}
\end{minipage}

\FloatBarrier

\proselabel{General settings.} 
For each task, we use the same setup for both algorithms, with $N=32$ particles and $K=500$ iterations per run.
We initialise the parameter vector at zero in the fitted coordinates and draw the initial particles from the corresponding latent prior.
Parameter updates are unconstrained and use the expected complete-data Fisher information at the initial parameter as the metric.
After each parameter update, we take one unadjusted Langevin (ULA) step at the new parameter value with identity latent mobility.

\proselabel{Step sizes.}
For each method, we tune the parameter and latent step sizes jointly, starting from $\eta\in\{0.01,0.03,0.1,0.3,1,3\}$ and $h\in h_0\{0.003,0.01,0.03,0.1,0.3,1\}$.
We set $h_0$ to the reciprocal of the estimated spectral norm of the latent Hessian at the initial parameter and a prior draw.
The score is the mean $\log_{10}$ parameter error over iterations $375$--$500$, with an error floor of $10^{-14}$ and a score of $10^{12}$ for numerical failures.
We rank pairs on two development runs and compare the five finalists on ten, testing outward extensions of the step-size grids by factors of three when a selected step reaches a grid boundary.
We check the selected pair on 20 additional development runs.
If any run fails, we test smaller steps and select the lowest-scoring pair that completes all 30 development runs.
We report the selected steps in \Cref{tab:iteration-matched-settings}.

\begin{table}[!htbp]
\centering
\small
\setlength{\tabcolsep}{3pt}
\caption{Settings for the iteration-matched comparison in \Cref{fig:restored-broad}.
The last two columns give the selected constant parameter and latent steps $(\eta,h)$ for each method.}
\label{tab:iteration-matched-settings}
\begin{tabular}{@{}lrr@{}}
\toprule
Task & \ConnPGD{} $(\eta,h)$ & \sPGD{} $(\eta,h)$ \\
\midrule
Gaussian hierarchy & $(0.1,0.9931)$ & $(0.03,0.9931)$ \\
Nonlinear factor & $(0.1,0.0006)$ & $(0.3,0.002)$ \\
Diabetes RFF & $(1,0.002127)$ & $(1,0.007089)$ \\
Logistic--normal & $(0.1,0.01448)$ & $(0.03,0.4344)$ \\
Synthetic logistic & $(0.3,0.001698)$ & $(0.3,0.005662)$ \\
Wisconsin & $(0.03,0.003545)$ & $(0.01,0.01063)$ \\
Sparse GLMM & $(0.3,0.04532)$ & $(0.3,0.0136)$ \\
Mixed GLMM & $(0.1,0.06316)$ & $(0.03,0.01895)$ \\
Dense GLMM & $(0.03,0.06597)$ & $(0.03,0.01979)$ \\
CBPP & $(0.3,0.01334)$ & $(0.3,0.01334)$ \\
Laplace logistic & $(0.3,0.02247)$ & $(3,0.006742)$ \\
Student-$t$ regression & $(0.1,0.0002892)$ & $(0.1,0.0002892)$ \\
Digits neural & $(3,0.001626)$ & $(0.1,0.01463)$ \\
\bottomrule
\end{tabular}
\end{table}

\proselabel{Connection fitting.}
For all tasks, connection fits use four folds and ridge $\lambda_B=0.003$, scaled by $\max\{\tr(G)/r,1\}$, where $G$ is the empirical feature covariance and $r$ is the number of fitted coefficients.
We apply the screening rule in \Cref{sec:screening} with one shrinkage multiplier per fold.
We choose the basis fields to exploit model structure and keep the total number of fitted coefficients small.
The Gaussian hierarchy uses a constant field, the factor model uses an affine field, and the diabetes basis uses exact Gaussian posterior moments.
We use a response-specific cubic for logistic--normal, coordinate-affine fields for synthetic logistic and Wisconsin, and groupwise affine fields for the GLMMs and CBPP.
Laplace logistic and Student-$t$ regression each use 12 random projections.
For digits neural, we use prior scaling in directions that leave the likelihood unchanged and fit scales for two groups of input singular vectors and for the difference between the output logits.

\proselabel{Evaluation.}
We evaluate the selected settings on 20 fresh paired runs.
\Cref{tab:broad-absolute} contains the absolute errors underlying the results in \Cref{fig:restored-broad}.
This table also reports the number of wins for \ConnPGD{} in each task, i.e., the number of seeds for which the final parameter error for \ConnPGD{} is lower than that of \sPGD{}.

\begin{table}[!htbp]
\centering
\small
\setlength{\tabcolsep}{3pt}
\caption{Median final parameter error over 20 evaluation seeds, median paired ratio with 95\% paired-bootstrap interval, and the number of paired runs won by \ConnPGD{}.}
\label{tab:broad-absolute}
\begin{tabular}{@{}lccccc@{}}
\toprule
Task & \ConnPGD{} & \sPGD{} & Ratio & Interval & Wins \\
\midrule
Gaussian hierarchy & $9\times10^{-6}$ & $0.00225$ & $0.00478$ & [$0.00379$, $0.00703$] & 20 \\
Nonlinear factor & $0.000515$ & $0.0143$ & $0.0366$ & [$0.0248$, $0.0792$] & 20 \\
Diabetes RFF & $0.00348$ & $0.0829$ & $0.0384$ & [$0.0215$, $0.0754$] & 20 \\
Logistic--normal & $0.00222$ & $0.00847$ & $0.298$ & [$0.172$, $0.439$] & 18 \\
Synthetic logistic & $0.000317$ & $0.0401$ & $0.0077$ & [$0.00696$, $0.00915$] & 20 \\
Wisconsin & $0.00246$ & $0.0053$ & $0.61$ & [$0.359$, $0.917$] & 14 \\
Sparse GLMM & $0.00453$ & $0.0711$ & $0.0553$ & [$0.0383$, $0.102$] & 20 \\
Mixed GLMM & $0.00135$ & $0.0213$ & $0.0558$ & [$0.0413$, $0.13$] & 20 \\
Dense GLMM & $0.000224$ & $0.00802$ & $0.0228$ & [$0.0201$, $0.038$] & 20 \\
CBPP & $0.00177$ & $0.0582$ & $0.0294$ & [$0.0217$, $0.0384$] & 20 \\
Laplace logistic & $0.0198$ & $0.112$ & $0.152$ & [$0.0835$, $0.229$] & 20 \\
Student-$t$ regression & $0.000885$ & $0.00405$ & $0.243$ & [$0.137$, $0.302$] & 20 \\
Digits neural & $0.719$ & $1.72$ & $0.419$ & [$0.409$, $0.425$] & 20 \\
\bottomrule
\end{tabular}
\end{table}

\subsection{Accuracy at Matched Computational Cost}
\label[subappendix]{app:computational-cost-sensitivity}
\label[subappendix]{app:cost-experiment-details}

\begin{figure}[!htbp]
    \centering
    \includegraphics[width=\linewidth]{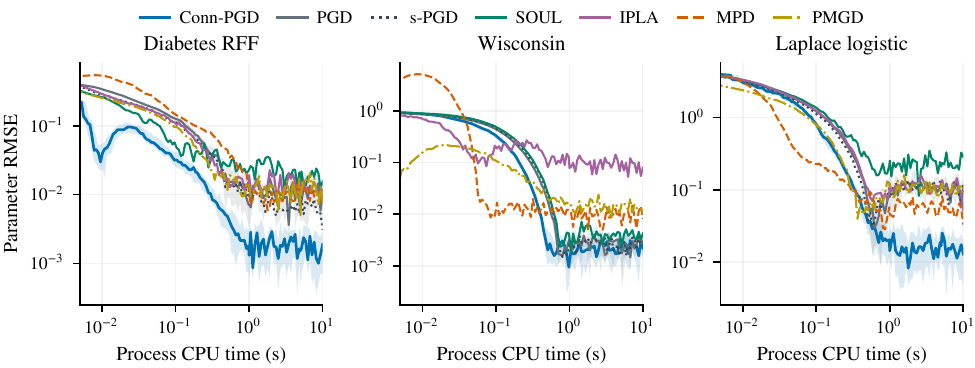}
    \caption{Parameter RMSE against process CPU time for diabetes RFF, Wisconsin and Laplace logistic.
Curves show medians over 20 paired runs, and shaded regions show interquartile ranges for cross-fitted \ConnPGD{} and \PGD{}.}
    \label{fig:matched-cost-additional}
\end{figure}

\proselabel{General settings.}
In \Cref{fig:competitive-wallclock}, we compare cross-fitted \ConnPGD{} with six baselines on the dense GLMM, CBPP and logistic--normal models.
We repeat the comparison on diabetes RFF, Wisconsin and Laplace logistic in \Cref{fig:matched-cost-additional}.
We use the initialisation, parameter scaling and latent mobility of \Cref{app:broad-experiment-details}.
Particle methods use 32 particles, and SOUL uses one persistent chain.
PMGD initialises its parameter by an empirical M-step on the common initial cloud.

\proselabel{Step sizes.}
We start from the parameter and latent step grids of \Cref{app:broad-experiment-details}, using the square roots of twice those steps for MPD to match the leading-order displacement.
All methods consider constant steps and decay by $(1+k/100)^{-0.6}$, applied to the latent step in PMGD and to the effective parameter step in MPD.
We test MPD frictions $0.5$ and $2$, and SOUL chain lengths $1$, $8$ and $32$.
For each method and model, we rank step sizes at one CPU second on two development runs, compare the other method hyperparameters at the best two of these, and compare the five finalists on ten runs.
The score is the time average of $\log_{10}$ parameter error over the final quarter of the run, with the same error floor, failure score and outward grid checks as in the iteration-matched comparison.
In model order in \Cref{tab:timed-method-settings}, the selected MPD frictions are $0.5, 2, 0.5, 2, 2, 2$ and the selected SOUL chain lengths per update are $1, 1, 1, 1, 8, 8$.

\proselabel{Connection fitting.}
\ConnPGD{} refits at each update using the basis fields and ridge coefficient of the iteration-matched comparison.
We use four folds for cross-fitting and select the shrinkage factor using the grid and variance criterion in \Cref{sec:screening}.

\proselabel{Evaluation.}
With the settings selected at one CPU second, we evaluate each method over ten process CPU seconds on 20 paired runs.
At each CPU budget, we score the last completed update by $\|\theta_k-\theta_{\rm ref}\|_2/\sqrt p$, where $p$ is the parameter dimension.
CPU time includes initialisation, Fisher preconditioning, connection fitting, transport and inference.

\begin{table}[p]
\centering
\footnotesize
\setlength{\tabcolsep}{3pt}
\caption{Settings for the six models in \Cref{fig:competitive-wallclock,fig:matched-cost-additional}, selected at a budget of one process CPU second.
Entries are $(\eta,h,a)$, with initial parameter step $\eta$, latent step $h$ and decay factor $(1+k/100)^{-a}$ at update $k$.
PMGD uses an empirical M-step and applies the decay to its latent step.}
\label{tab:timed-method-settings}
\begin{tabular}{@{}lccc@{}}
\toprule
Method & Dense GLMM & CBPP & Logistic--normal \\
\midrule
\ConnPGD{} & $(0.01,0.06597,0)$ & $(0.1,0.01334,0)$ & $(0.1,0.04344,0.6)$ \\
\PGD{} & $(0.001111,0.006597,0)$ & $(0.03,0.01334,0)$ & $(0.003333,0.1448,0)$ \\
\sPGD{} & $(0.001111,0.006597,0)$ & $(0.03,0.01334,0)$ & $(0.003333,0.1448,0)$ \\
MPD & $(0.2449,0.003829,0)$ & $(0.08165,0.009431,0.6)$ & $(0.009072,0.09321,0.6)$ \\
PMGD & $(\text{--},0.0001979,0)$ & $(\text{--},0.0004448,0)$ & $(\text{--},0.1448,0)$ \\
SOUL & $(0.0003704,0.01979,0)$ & $(0.03,0.04448,0)$ & $(0.0003704,0.4344,0)$ \\
IPLA & $(0.01,0.0001979,0)$ & $(0.1,0.0004448,0.6)$ & $(0.01,0.01448,0)$ \\
\midrule
Method & Diabetes RFF & Wisconsin & Laplace logistic \\
\midrule
\ConnPGD{} & $(1,0.002127,0)$ & $(0.01,0.003545,0)$ & $(1,0.02247,0.6)$ \\
\PGD{} & $(0.03,0.002127,0)$ & $(0.001111,0.01063,0)$ & $(0.03,0.02247,0)$ \\
\sPGD{} & $(0.1,0.002127,0.6)$ & $(0.001111,0.01063,0)$ & $(0.03,0.02247,0)$ \\
MPD & $(0.1414,0.003765,0.6)$ & $(0.4472,0.02663,0.6)$ & $(0.7746,0.0212,0.6)$ \\
PMGD & $(\text{--},0.002127,0)$ & $(\text{--},0.001063,0.6)$ & $(\text{--},0.02247,0)$ \\
SOUL & $(0.03,0.002127,0.6)$ & $(0.001111,0.01063,0)$ & $(0.03,0.002247,0)$ \\
IPLA & $(0.1,0.002127,0)$ & $(0.03,0.0001063,0.6)$ & $(0.03,0.02247,0)$ \\
\bottomrule
\end{tabular}
\end{table}

\begin{table}[p]
\centering
\small
\setlength{\tabcolsep}{3pt}
\caption{Median parameter RMSE and median number of completed updates at ten process CPU seconds for all six models, over 20 paired runs with the settings in \Cref{tab:timed-method-settings}.}
\label{tab:ten-second-all}
\begin{tabular}{@{}lrrrrrr@{}}
\toprule
& \multicolumn{2}{c}{Dense GLMM} & \multicolumn{2}{c}{CBPP} & \multicolumn{2}{c}{Logistic--normal} \\
\cmidrule(lr){2-3}\cmidrule(lr){4-5}\cmidrule(l){6-7}
Method & RMSE & Updates & RMSE & Updates & RMSE & Updates \\
\midrule
\ConnPGD{} & $1.32\times10^{-4}$ & 17247 & $5.05\times10^{-4}$ & 13264 & $1.01\times10^{-3}$ & 6771 \\
\PGD{} & $1.88\times10^{-3}$ & 152104 & $1.52\times10^{-2}$ & 46030 & $8.65\times10^{-3}$ & 69990 \\
\sPGD{} & $1.95\times10^{-3}$ & 151871 & $1.54\times10^{-2}$ & 43534 & $7.24\times10^{-3}$ & 73074 \\
MPD & $1.25\times10^{-2}$ & 118232 & $9.22\times10^{-3}$ & 41711 & $1.04\times10^{-2}$ & 46696 \\
PMGD & $9.07\times10^{-3}$ & 180574 & $2.58\times10^{-2}$ & 20976 & $2.85\times10^{-2}$ & 76856 \\
SOUL & $5.28\times10^{-3}$ & 300874 & $3.85\times10^{-2}$ & 55790 & $2.07\times10^{-2}$ & 448136 \\
IPLA & $3.11\times10^{-2}$ & 150258 & $5.51\times10^{-2}$ & 40876 & $2.33\times10^{-2}$ & 67416 \\
\midrule
& \multicolumn{2}{c}{Diabetes RFF} & \multicolumn{2}{c}{Wisconsin} & \multicolumn{2}{c}{Laplace logistic} \\
\cmidrule(lr){2-3}\cmidrule(lr){4-5}\cmidrule(l){6-7}
Method & RMSE & Updates & RMSE & Updates & RMSE & Updates \\
\midrule
\ConnPGD{} & $1.88\times10^{-3}$ & 5829 & $2.24\times10^{-3}$ & 10855 & $1.30\times10^{-2}$ & 3674 \\
\PGD{} & $1.01\times10^{-2}$ & 44071 & $3.06\times10^{-3}$ & 65151 & $1.05\times10^{-1}$ & 30760 \\
\sPGD{} & $3.08\times10^{-3}$ & 48505 & $2.57\times10^{-3}$ & 65084 & $1.26\times10^{-1}$ & 33000 \\
MPD & $1.21\times10^{-2}$ & 36481 & $8.10\times10^{-3}$ & 57418 & $3.32\times10^{-2}$ & 27873 \\
PMGD & $7.39\times10^{-3}$ & 44332 & $1.03\times10^{-2}$ & 66421 & $8.22\times10^{-2}$ & 25570 \\
SOUL & $1.55\times10^{-2}$ & 145023 & $4.24\times10^{-3}$ & 63060 & $2.86\times10^{-1}$ & 28558 \\
IPLA & $1.18\times10^{-2}$ & 43192 & $8.07\times10^{-2}$ & 61024 & $5.26\times10^{-2}$ & 30437 \\
\bottomrule
\end{tabular}
\end{table}

\subsection{Comparison Across Optimisers, Samplers, and Problem Settings}
\label[subappendix]{app:optimiser-sampler-models}

\proselabel{Model and data.}
For each of 48 groups, we draw a latent intercept $X_j\sim N(\beta_0+\beta_1 z_j,1.5^2)$ with $(\beta_0,\beta_1)=(-0.6,0.8)$.
The models share these draws and covariates $z_j$ obtained by permuting and standardising a uniform grid on $[-1,1]$.
Given $X_j=x$, we draw independent Bernoulli observations with logistic or probit link, Gaussian observations with mean $x$ and variance $4$, or negative-binomial observations with mean $e^x$ and size $2$.
For each observation count $m$, we retain the first $m$ observations per group and compute the MMLE $\widehat\beta_m$ by 128-node mode-centred Gauss--Hermite quadrature.

\proselabel{General settings.}
Following \citet{zhang2026particle}, we combine gradient descent or momentum for the parameter with overdamped or underdamped (kinetic) Langevin dynamics for the latent variables.
We initialise all methods at $\beta=0$, with particles drawn from the corresponding latent prior, and use parameter mobility $1.5^2(Z^\top Z)^{-1}$, where $Z$ has rows $(1,z_j)$.
We specify a common setting with 32 particles, one process CPU second, $\kappa=1$ and $m=16$.
We then vary the CPU budget, particle count, latent conditioning and observation count one at a time around this setting, over the values in \Cref{fig:regime-logistic}.
For the conditioning sweep we rescale the latent coordinates as $w_j=\sqrt{H_j\kappa^{u_j}}X_j$, where $H_j$ is the initial conditional negative log-density curvature at its mode and the $u_j$ are a fixed permutation of equally spaced values from zero to one.
This gives initial condition numbers $\kappa=1,4,16,64,256$ with the same data and marginal optimum.
The scale-corrected \PGD{} control uses latent mobility $1/H_j$ in the original coordinates.

\proselabel{Step sizes.}
We tune each method separately for each observation model and setting, at the CPU budget used for evaluation.
We use the step grids, decay schedule and development procedure of the matched-cost comparison, scaling the latent step grid by the inverse initial curvature in the coordinates used by each method.
For momentum methods we also test multiplying momentum by $0.45$ or $0.80$ at each half-step.

\proselabel{Connection fitting.}
For \ConnPGD{}, the fitted connection acts on a parameter increment $v=(v_0,v_1)^\top$ as $[B_\beta(x)v]_j=\{a_j+b_j(x_j-\mu_j)\}(v_0+z_jv_1)$, where $\mu_j=\beta_0+\beta_1z_j$.
We refit at every update using ridge $0.003$ and the four-fold rule in \Cref{sec:screening}.

\proselabel{Evaluation.}
Six separate validation runs select the product method at each setting using the same time-averaged score at that budget.
We evaluate the last completed iterate by $\|\beta_k-\widehat\beta_m\|_2/\sqrt{2}$ on 20 separate paired test runs.
CPU time includes initialising the particles, applying the Fisher scaling, fitting, transport and inference.

\begin{figure}[htbp]
    \centering
    \includegraphics[width=\linewidth]{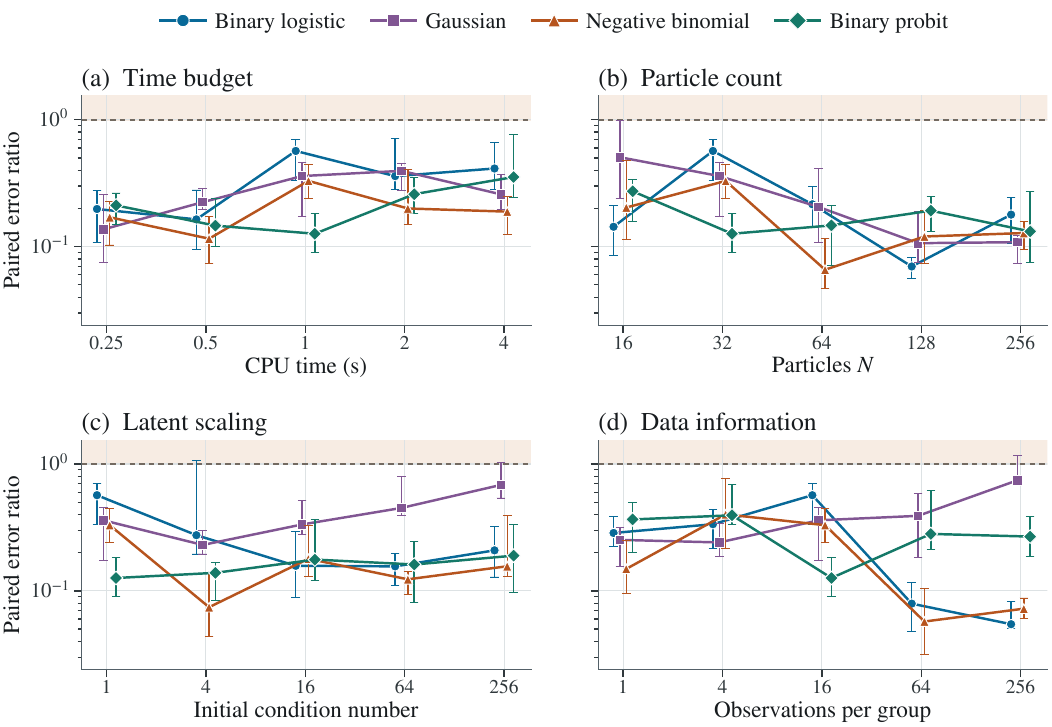}
    \caption{Median paired parameter-error ratios of \ConnPGD{} to the product competitor selected on validation seeds at each setting in each of the four observation models.
    Bars show pointwise $95\%$ bootstrap intervals over 20 paired test runs, and values below one favour \ConnPGD{}.}
    \label{fig:optimiser-sampler-models}
\end{figure}

\FloatBarrier

\subsection{Robustness of Connection Fitting}
\label[subappendix]{app:fitting-robustness}

\begin{figure}[ht!]
    \centering
    \includegraphics[width=\linewidth]{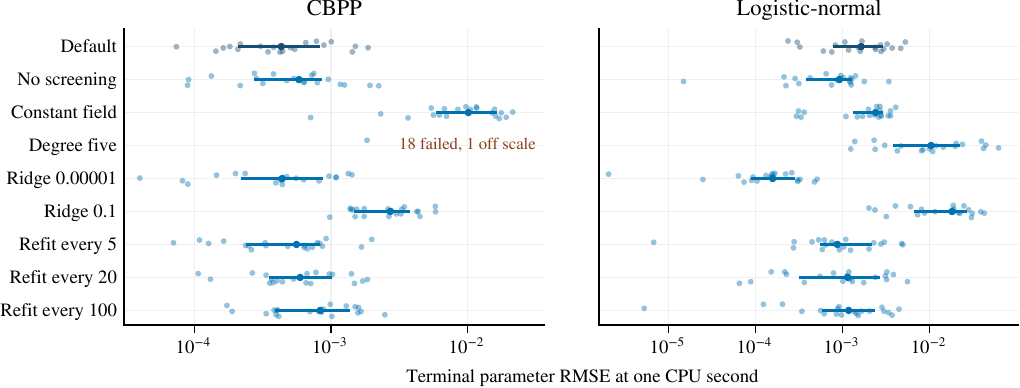}
    \caption{Sensitivity to connection fitting on CBPP (left) and logistic--normal (right).
Small points show individual runs, large points show medians and horizontal segments show interquartile ranges.
The figure also reports the counts of failed and off-scale runs.}
    \label{fig:fitting-robustness}
\end{figure}

\proselabel{General settings.}
In \Cref{fig:fitting-robustness}, we vary the fitting and screening procedure of \Cref{sec:screening} on CBPP and the logistic--normal model using the cross-fitted \ConnPGD{} settings in \Cref{tab:timed-method-settings}.

\proselabel{Connection fitting.}
At each refit we use four-fold cross-fitting with the screening rule of \Cref{sec:screening}.
We compare the default basis with a constant field and a degree-five field, all at ridge $0.003$.
We also test ridge values of $10^{-5}$ and $0.1$ with the default basis.
The delayed-refit variants hold the coefficients fixed for 5, 20 or 100 updates.
The unscreened variant uses shrinkage one.

\proselabel{Evaluation.}
We run each configuration 20 times for one CPU second with the same settings and report the parameter RMSE at the last completed update.

\proselabel{Results.}
The degree-five field fails numerically in 18 of 20 CBPP runs at the common step sizes, and one of the remaining runs has terminal RMSE above $10^5$.
All other configurations complete on both models.

\FloatBarrier

\subsection{Sensitivity to Particle Count}
\label[subappendix]{app:particle-number}

\proselabel{General settings.}
We compare cross-fitted \ConnPGD{} with \sPGD{} on the 13 benchmark tasks, using $N\in\{16,32,64,128,256\}$ particles and a budget of one process CPU second.
We use the initialisation, metrics and CPU-time accounting of \Cref{app:computational-cost-sensitivity}.

\proselabel{Step sizes.}
For each task and method, we use the steps selected at $N=32$ for every particle count, after checking their stability on development runs.

\proselabel{Evaluation.}
For each of 20 paired runs, we report the parameter error $\|\theta_k-\theta_{\rm ref}\|_2$ at the last completed update within the budget.

\begin{figure}[!htbp]
\vspace{-2mm}
    \centering
    \includegraphics[width=\linewidth]{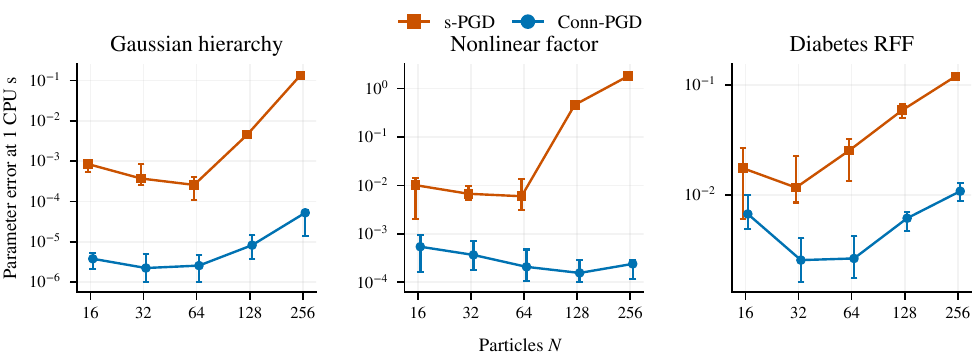}
    \caption{Parameter error after one process CPU second as a function of particle count for the three benchmark tasks with Gaussian marginal likelihoods.
    Points show medians and bars show interquartile ranges over 20 paired runs.}
    \label{fig:particle-counts}
\vspace{-5mm}
\end{figure}

\proselabel{Results.}
The results for three models are shown in \Cref{fig:particle-counts}.
Across all 13 tasks, the median paired error ratio favours \ConnPGD{} in 63 of 65 comparisons, with both exceptions at $N=16$.

\end{document}